\documentclass[11pt]{article}
\usepackage[a4paper,margin=2.4cm]{geometry}
\usepackage{amsmath,amssymb}
\numberwithin{equation}{section}
\usepackage{booktabs}
\usepackage{array}
\usepackage{longtable}
\usepackage{tikz}
\usepackage[backref=page]{hyperref}
\hypersetup{colorlinks=true,linkcolor=blue,citecolor=blue,urlcolor=blue}
\renewcommand*{\backref}[1]{}
\renewcommand*{\backrefalt}[4]{\ifcase #1 \or [Cited: p.~#2.]\else [Cited: p.~#2.]\fi}

\makeatletter\def\@biblabel#1{\hskip 0pt plus 1filll[#1]}\makeatother 
\usepackage{mathtools}

\usepackage{setspace}
\allowdisplaybreaks 
\newcommand{\IP}{\mathbb{P}}
\newcommand{\IC}{\mathbb{C}}
\newcommand{\IZ}{\mathbb{Z}}
\newcommand{\IF}{\mathbb{F}}
\newcommand{\sfq}{\mathsf{q}}
\newcommand{\sfp}{\mathsf{p}}
\newcommand{\Exp}{\operatorname{Exp}}
\newcommand{\Res}{\operatorname*{Res}}
\newcommand{\sgn}{\operatorname{sgn}}

\title{Revisiting supersymmetric localization\\ for refined Vafa--Witten invariants}
\author{Osama Khlaif$^{a}$, Boris Pioline$^{b}$ and Alessandro Tanzini$^{c,d,e}$\\[6pt]
{\small $^a$Philippe Meyer Institute, Physics Department,}\\
{\small \'Ecole Normale Sup\'erieure (ENS), Universit\'e PSL, 24 rue Lhomond, F-75231 Paris, France}\\[2pt]
{\small $^b$Laboratoire de Physique Th\'eorique et Hautes Energies (LPTHE),}\\
{\small UMR 7589 CNRS-Sorbonne Universit\'e, Campus Pierre et Marie Curie,}\\
{\small 4 place Jussieu, F-75005 Paris, France}\\[2pt]
{\small $^c$SISSA, Via Bonomea 265, 34136 Trieste, Italy}\\[2pt]
{\small $^d$INFN, Sezione di Trieste, Trieste, Italy}\\[2pt]
{\small $^e$Institute for Geometry and Physics, IGAP, via Beirut 2, 34136 Trieste, Italy}\\[6pt]
{\small \texttt{osama.khlaif@phys.ens.fr}, \texttt{pioline@lpthe.jussieu.fr}, \texttt{tanzini@sissa.it}}}
\date{}

\begin{document}
\maketitle

\begin{abstract}
We revisit the computation of refined Vafa--Witten invariants of toric surfaces by supersymmetric localization of the
five-dimensional $\mathcal N=1^*$ gauge theory on $S\times \mathbb{S}^1_{\boldsymbol\beta}$. We reformulate the residue prescription and sign rule for
gauge group $U(2)$  as a standard Jeffrey--Kirwan residue. For even first Chern class, the Jeffrey--Kirwan prescription includes, in addition to the residues at the origin, the residue of the zero-flux integrand at a mass-dependent pole. This term removes all dependence on the $\Omega$-background parameters, and recovers the generating function of refined, rational  invariants. We test the prescription on $\IP^2$, on
the Hirzebruch surfaces $\IF_0$ and $\IF_1$ and on the del Pezzo surface ${\rm dP}_2$, in various chambers. We generalize the Jeffrey--Kirwan prescription to $\mathcal N=1^*$ gauge theory with gauge group $U(3)$, and check that
it reproduces the known rank 3 refined Vafa--Witten invariants on $\IP^2$. For $c_1\equiv 0 \mod 3$, it is crucial to include residues at
the intersections of the mass-dependent pole and instanton poles. 
Along the way we derive a Zamolodchikov-type recursion for the
instanton partition function of the five-dimensional $\mathcal N=1^*$ theory with gauge group $U(3)$. Finally, we relate the residues
to the torus-fixed points of the moduli spaces of sheaves, and conversely, reconstruct the fixed points, including a non-isolated family on
$\IF_1$, from the residues alone.
\end{abstract}

\newpage
\tableofcontents

\section{Introduction and summary}\label{sec:intro}

This paper continues the study, initiated in~\cite{Khlaif:2026rnb}, of refined Vafa--Witten (VW) invariants of toric surfaces by
supersymmetric localization in five dimensions. Topologically twisted $\mathcal N=2$ super-Yang--Mills (SYM) theory computes the
Donaldson and Seiberg--Witten invariants~\cite{Witten:1988ze,Witten:1994cg,Moore:1997pc}, and twisted $\mathcal N=4$ SYM theory
with gauge group $U(N)$, the VW invariants, whose generating functions are predicted to be modular by S-duality~\cite{Vafa:1994tf}. For a Fano surface $S$, they are
Euler numbers of moduli spaces of semistable sheaves~\cite{Tanaka:2017jom,Tanaka:2017bcw}. They depend on the polarization $J$
through wall-crossing~\cite{Gottsche:1996aoa}, and their generating functions are mock
modular~\cite{Vafa:1994tf,Alexandrov:2019rth,Dabholkar:2020fde,Alexandrov:2020bwg,Alexandrov:2020dyy}. Their refinement, the
$\chi_y$-genus or more generally a K-theoretic invariant~\cite{Thomas:2018lvm}, is computed by five-dimensional $\mathcal N=1^*$
SYM theory on $S\times \mathbb{S}^1_{\boldsymbol\beta}$~\cite{Hollowood:2003vt}, whose four-dimensional limit is the $\mathcal N=2^*$ theory
of~\cite{Manschot:2021qqe}. The star refers to a hypermultiplet in the adjoint representation, with
mass $m_{\rm adj}$.

For a toric surface $S$, Nekrasov proposed to combine the instanton partition
functions~\cite{Nekrasov:2002qd,Flume:2002az,Bruzzo:2002xf} of the affine patches, as for the two fixed points of $S^4$~\cite{Pestun:2007rz},
and integrate their product over the Cartan torus with a sum over fluxes~\cite{nekrasov2006localizing}. This was made precise for $U(2)$ $\mathcal N=2$ SYM on toric surfaces,
where the contour selects the poles associated with (semi)stable
bundles~\cite{Bawane:2014uka,Bershtein:2015xfa,Bershtein:2016mxz,Bonelli:2020xps}. In five dimensions, localization has been
applied to geometrically engineered SCFTs~\cite{Seiberg:1996bd,Intriligator:1997pq} on various compact manifolds~\cite{Qiu:2016dyj}, including
$S^4\times \mathbb{S}^1_{\boldsymbol\beta}$~\cite{Kim:2012gu}, $\mathcal M_4\times \mathbb{S}^1_{\boldsymbol\beta}$~\cite{Hosseini:2018uzp}, and, more generally, on five-manifolds which are principal circle bundles over a four-manifold $\mathcal{M}_4$ by~\cite{Closset:2022vjj}. On $S\times \mathbb{S}^1_{\boldsymbol\beta}$, pure $\mathcal N=1$
SYM theory gives the K-theoretic Donaldson invariants~\cite{Nekrasov:1996cz,Nakajima:2005fg,Gottsche:2006bm,Kim:2025fpz}.

On the mathematical side, equivariant localization~\cite{AtiyahBott1984} computes the same invariants from the torus-fixed
points of the moduli spaces. For framed sheaves on $\IC^2$, it reproduces Nekrasov's partition
function~\cite{Nakajima:2003pg,Nakajima:2003uh}. On a toric surface, the equivariant torsion-free sheaves are classified by
Klyachko's filtrations~\cite{klyachko1990equivariant,klyachko1991vector}. Kool used this classification to compute the
Euler characteristics of the moduli spaces from their fixed loci~\cite{kool2011fixed,Kool2015}. More recently, van Bree~\cite{vanBree2023} tabulated the torus-fixed points of moduli spaces of sheaves of low rank and instanton number on $\IP^2$ and on Hirzebruch surfaces, and used them to  support the
conjecture that moduli spaces of sheaves on surfaces satisfy Virasoro constraints. \footnote{The
conjecture was since then proven by Bojko, Lim and Moreira~\cite{Bojko:2022kpw}.}
Independent methods include Yoshioka's computation of Betti numbers by counting points over finite
fields~\cite{Yoshioka1994,Yoshioka1995}, and wall-crossing combined with blow-up
formulae~\cite{Manschot:2010nc,Manschot:2011ym,Mozgovoy:2013zqx,Beaujard:2020sgs}. In particular, the refined VW invariants of rank 3
on $\IP^2$ were first obtained by Manschot~\cite{Manschot:2010nc,Manschot:2011ym}.

In~\cite{Khlaif:2026rnb}, we computed the partition function of 5D $\mathcal N=1^*$ SYM theory with gauge group $U(2)$ on
$S\times \mathbb{S}^1_{\boldsymbol\beta}$, for toric Fano surfaces $S$.
The path integral localizes to an integral over the Cartan torus of the product of the 5D Nekrasov partition
functions with adjoint matter~\cite{Iqbal:2008ra,Poghossian:2008ge} on each affine patch, summed over the fluxes
$\vec\sfp\in\IZ^{\chi(S)}$. The integrand has poles of order up to $\chi(S)-2$ at the identity of the Cartan torus. As in~\cite{Bonelli:2020xps}, the integral over the Cartan zero modes reduces the
integral over the Cartan torus to a sum of these residues, each weighted by the sign of the slope $J\cdot D_{\vec\sfp}$. Here $J$ is
the polarization and $D_{\vec\sfp}=\sum_\ell\sfp_\ell D_\ell$ is the divisor determined by the fluxes $\sfp_\ell$ through the toric
divisors $D_\ell$ (see~\eqref{signrule} below). The contributing
fluxes, up to sign flips, correspond to Klyachko's fixed points in the moduli space of semistable sheaves. A $\sfq$-deformation of
Zamolodchikov's recursion, based on the 5D version of the AGT correspondence~\cite{Alday_2010,AwataYamada2010}, and a generalization of the abstruse duality from~\cite{Bonelli:2020xps} are used to extract the residues of the instanton
factors. For $S=\IP^2$, $\IF_0$ and $\IF_1$, and for a first Chern class $c_1$ not divisible by 2 such that no strictly semistable sheaves exist, the sum of
residues is independent of the $\Omega$-background parameters $\epsilon_1,\epsilon_2$. It reproduces the $\chi_{y}$-genera of the
moduli spaces of stable sheaves, with $y=e^{-\boldsymbol\beta m_{\rm adj}}$, i.e., the refined VW
invariants~\cite{Yoshioka1994,Yoshioka1995,Beaujard:2020sgs}.

The case of even $c_1$ remained a puzzle. 
The sum of residues, with weight $\frac12$ for
strictly semistable fluxes as implied by the sign rule, depends on $(\epsilon_1,\epsilon_2)$ at every order in $\sfq$. This dependence drops out only in the
unrefined limit $y\to1$. Even then, agreement with the rational VW invariants requires 
adding  a `constant' term $-\frac14\bar\eta^{-2\chi}$ by hand, where $\bar\eta$ is the normalized Dedekind function defined in~\eqref{etabar} below. On $\IP^2$, this originates from the constant term $-\frac1{12}$ in the generating function of Hurwitz class
numbers, which is essential for its mock modularity. A similar discrepancy was found 
in the equivariant localization of 4D $\mathcal N=2$ theories with hypermultiplets~\cite{Dennemann:2026idg}. 

In this paper we resolve this puzzle, and extend the analysis to the del Pezzo surface ${\rm dP}_2$ and to the higher rank gauge group $U(3)$. Our main
results are the following:
\begin{itemize}
\item \emph{Jeffrey--Kirwan prescription.} We show that the sign rule of~\cite{Khlaif:2026rnb} originates from the Jeffrey--Kirwan (JK)
residue prescription~\cite{JK,Benini:2013xpa,Hori:2014tda}, with stability parameter 
$\xi$ determined by the flux (Subsection~\ref{sec:JK}). In the zero-slope sector, $\xi$ vanishes and must be replaced by a generic $\xi'$. In the zero-flux
sector, which exists only for even $c_1$, the JK residue then selects the pole of the one-loop factor at the adjoint-mass value $X=y$
of the Cartan variable. We show that the JK prescription discards all other mass poles, except those coming from fluxes with all entries
positive. Those need to be excluded by hand, as they would correspond to split Higgs pairs on the monopole branch, which is empty for
$J\cdot K<0$ (Subsection~\ref{sec:JKonly}). We do not yet have a 
first-principles derivation of this exclusion.

\item \emph{Even first Chern class.} At rank 2, the residue from the zero-flux sector
is proportional to the rank 2 Nekrasov partition function at the special Cartan
variable $X=y$. For $\IP^2$, it cancels out the dependence on 
the $\Omega$ background parameters $(\epsilon_1,\epsilon_2)$. The total,
along with the multi-cover term, reproduces Yoshioka's generating function of the Poincar\'e polynomials of $\mathcal M^J_{\IP^2}(2,0,n)$. It also reproduces
the refined version of the generating function of Hurwitz class numbers in~\cite{Bringmann:2010sd,Khlaif:2026rnb}. In the unrefined limit, the zero-flux residue reduces to the term $-\frac14\bar\eta^{-6}$ that was added by hand in~\cite{Khlaif:2026rnb}.

\item \emph{Other surfaces.} The same mechanism holds, to the orders that we have computed, for the Hirzebruch surfaces $\IF_0=\IP^1\times\IP^1$,
$\IF_1$ (the blow-up of $\IP^2$ at one point) and the del Pezzo surface ${\rm dP}_2$ (the blow-up of $\IF_1$ at one point), both for the canonical polarization $J\propto c_1(S)$ and in an adjacent chamber: the polarization of~\cite{Khlaif:2026rnb} for $\IF_0$ and
$\IF_1$, and the blow-up chamber $J\simeq H$, where the exceptional curves have small volume, for ${\rm dP}_2$. In all cases, including the zero-flux mass-pole residue when  $c_1$ is even, we reproduce the refined invariants computed in~\cite{Beaujard:2020sgs}.

\item \emph{Higher rank.} 
For $U(3)$ $\mathcal{N}=1^*$ SYM on $\IP^2$, we construct the integrand by combining rank 3 Nekrasov partition functions and show that the JK residue prescription again reproduces the rank 3 refined VW invariants computed in~\cite{Manschot:2010nc} through order $\sfq^4$. As we are not yet able to
predict {\it a priori} at what order in $\sfq$ each block needs to be expanded in order to collect the contributions from all semistable fixed points, we rely on Klyachko's classification of fixed points (revisited in Kool's work~\cite{Kool2015}) to determine
this order optimally. Moreover, we derive a Zamolodchikov-type recursion for the 5D
$\mathcal N=1^*$ $U(3)$ instanton partition function (Subsection~\ref{sec:BS}), whose residues are expressed through the instanton partition function at dual points, as at rank 2; this facilitates the extraction of the residues. 
As in the rank 2 case, contributions of non-stable fixed points cancel after summing over residues. 
When $c_1\equiv0 \mod 3$, the JK prescription for the zero-flux integrand includes not only the points where two mass hyperplanes meet, the analogue of the
rank 2 mass pole, but also the points where a mass hyperplane meets an instanton pole hyperplane
(Subsection~\ref{sec:r3c0}). With these mass--instanton points included, the total reproduces Manschot's rational
invariants~\cite{Manschot:2011ym} through $\sfq^5$. 

\item \emph{Residues and fixed points.} As anticipated in~\cite{Khlaif:2026rnb}, Weyl orbits of
flux vectors $\vec \sfp$ with non-vanishing residue correspond to the reflexive hulls\footnote{The reflexive hull of a torsion-free sheaf $F$ on a smooth surface is its double dual
$F^{\vee\vee}$, which is locally free. The natural map $F\to F^{\vee\vee}$ is injective, with a cokernel of finite length supported at
points; for torus-fixed sheaves, these are the point-like instantons at the fixed points of $S$.} of the torus-fixed sheaves in the
moduli space of semistable sheaves, while the terms of the instanton factors label the fixed sheaves with a given hull. We spell out this correspondence for $S=\IP^2$ at rank 2 and 3, and for $S=\IF_0$ and $\IF_1$ at rank 2,
and reproduce the tables of torus-fixed sheaves in~\cite{vanBree2023}. Conversely,
we can predict similar tables for higher Chern classes, see Appendices~\ref{app:P2fixed}--\ref{app:r3fixed}. 

\end{itemize}

We now comment on two complementary approaches to supersymmetric localization in 4D and 5D gauge theories. First, in the parallel work on higher rank Donaldson--Witten invariants on toric surfaces by Giulio Bonelli, Aleksei Bykov, Ekaterina Sysoeva and the third-named author~\cite{BonelliToAppear}, the JK prescription is derived from first principles, without assuming that the integrand factorizes into a product of Nekrasov functions, but rather using Klyachko's classification of toric sheaves by bi-filtrations, which are interpreted physically as describing the behavior of the gauge field along equivariant divisors and their intersections. 
A non-trivial test of the results is given by the consistency of the non-equivariant limit, which for rank two reproduces the results of~\cite{ellingsrud1998wall,Moore:1997pc} while providing a prediction for the rank three case on $\mathbb{P}^2$. Let us remark that the results in the non-equivariant limit can be applied also to non-toric surfaces, depending only on the intersection form and polarization~\cite[Section~5]{gottsche2008instanton}. 

Second, an alternative approach, which extends to any four-manifold, not necessarily toric, is to integrate over the Coulomb branch of the low-energy
effective theory on $S\times\mathbb{S}^1_{\boldsymbol\beta}$, following Moore and Witten~\cite{Moore:1997pc}. In a second parallel work by Elias Furrer and the first-named author~\cite{FK}, the $U$-plane integral is derived and evaluated for the 5D $\mathcal N=1^*$ rank one theory, extending the analysis of the
four-dimensional $\mathcal N=2^*$ theory~\cite{Manschot:2021qqe} and of pure 5D $\mathcal N=1$ SYM theory~\cite{Kim:2025fpz}; see
also~\cite{Closset:2022vjj} for related Coulomb branch computations of 5D partition functions. The $U$-plane integral depends on $S$
only through its intersection form and the polarization $J$, and therefore applies equally to non-toric surfaces. For rational
surfaces with $J\cdot K<0$, it reduces to a residue at a single point of the $U$-plane, and gives the generating functions of the
refined VW invariants in closed form, together with their non-holomorphic completions. For $\IP^2$, this provides the completion of
the refined class-number generating function of~\cite{Khlaif:2026rnb}. The constant term for even $c_1$, which arises here from the zero-flux
term, is part of the $U$-plane result without additional input, including its refinement. The results of~\cite{FK} for $\IP^2$, and
for $\IF_0$ and $\IF_1$ at the canonical polarization, agree with those obtained here, including the wall that separates the
polarization of~\cite{Khlaif:2026rnb} from $J=c_1(S)$ on $\IF_1$. For K3 surfaces, where the $U$-plane integral vanishes, the contributions of its
singularities reproduce the refined invariants of~\cite{Thomas:2018lvm}, with the instanton and monopole branches arising from
different singularities. While the $U$-plane integral gives closed-form, 
modular results to all orders in $\sfq$ for any four-manifold in principle, its extension
to higher rank is more challenging~\cite{Marino:1998bm,Furrer:2026aea}.

\medskip

The paper is organized as follows. Section~\ref{sec:summary} recalls the rank 2 residue prescription of~\cite{Khlaif:2026rnb} for an
arbitrary smooth toric surface, and recasts it as a JK residue, including the zero-flux term. Section~\ref{sec:P2} treats $\IP^2$,
Section~\ref{sec:Fn} the Hirzebruch surfaces $\IF_0$, $\IF_1$, and Section~\ref{sec:dP2} the del Pezzo surface ${\rm dP}_2$.
Section~\ref{sec:rank3} is devoted to rank 3 on $\IP^2$: the toric counts and refined invariants, the $U(3)$ JK prescription, the
zero-flux terms for $c_1=0$, and the recursion for the 5D $\mathcal N=1^*$ $U(3)$ instanton partition function.
Appendices~\ref{app:P2fixed},~\ref{app:Fnfixed} and~\ref{app:r3fixed} compare the
residues with the torus-fixed points of the moduli spaces of sheaves on $\IP^2$, on $\IF_0$ and $\IF_1$, and at rank 3 on $\IP^2$,
respectively.

\paragraph{Acknowledgements.}
We are grateful to  Dirk van Bree, Pierre Descombes, Elias Furrer, and Martijn Kool for useful discussions and correspondence.
A.T. is grateful to Giulio Bonelli, Aleksei Bykov, and Ekaterina Sysoeva for collaboration on the
related project~\cite{BonelliToAppear}. O.K. is grateful to E. Furrer for collaboration on the related project~\cite{FK}. The research of A.T. is partly supported by the INFN Iniziativa Specifica GAST, INdAM GNFM and  the EU project Caligola (HORIZON-
MSCA-2021-SE-01). Claude Code was used as an assistant for coding, computing and  preparing a preliminary version of this paper, under Anthropic's AI
for Science program. The authors assume responsibility for the results herein.

\section{The rank 2 residue prescription}\label{sec:summary}

In this section, we recall the residue prescription of~\cite{Khlaif:2026rnb} for the rank 2 VW invariants, and state it in a form that
applies to any smooth projective toric surface $S$. Two points go beyond~\cite{Khlaif:2026rnb}: the treatment of poles of arbitrary order,
which first occur for $\chi(S)\ge5$, and the Jeffrey--Kirwan form of the prescription, which includes a zero-flux term for even
$c_1$ (Subsection~\ref{sec:JK}). In this paper the prescription is applied to $S=\IP^2$, $\IF_0$, $\IF_1$ and ${\rm dP}_2$
(Sections~\ref{sec:P2}--\ref{sec:dP2}).

Throughout, $y\equiv y_{\rm adj}=e^{-\boldsymbol\beta m_{\rm adj}}$ is the fugacity of the adjoint mass, and the pair
$(y_1,y_2)=(e^{-\boldsymbol\beta\epsilon_1},e^{-\boldsymbol\beta\epsilon_2})$ gives the characters of the $\Omega$-background on the
first affine patch.  The latter carry an index and should not be confused with $y$. The Cartan variable of $U(2)$ is $X\equiv x^2=e^{-2\boldsymbol\beta a}$,
with $x_1=x_2^{-1}=x$. As in~\cite{Khlaif:2026rnb}, we denote by $\mathcal M^J_S(N,c_1,c_2)$ the moduli space of Gieseker semistable
sheaves on $S$ of rank $N$ and Chern classes $c_1,c_2$, with respect to the polarization $J$; on $\IP^2$, $c_1$ is written as an
integer multiple of the hyperplane class.

\subsection{Toric data}\label{sec:s1}

The fan of $S$ has rays $v_1,\dots,v_\chi\in\IZ^2$ in cyclic order, with $\chi=\chi(S)$ and $b_2(S)=\chi-2$. The ray $v_\ell$
corresponds to the toric divisor $D_\ell$, and $v_{\ell-1}+v_{\ell+1}=h_\ell v_\ell$ with $h_\ell=-D_\ell^2$. Adjacent divisors meet
once, $D_\ell\cdot D_{\ell+1}=1$, and all other pairs are disjoint. The two-dimensional cone spanned by $(v_\ell,v_{\ell+1})$ corresponds
to the fixed point $D_\ell\cap D_{\ell+1}$ of the torus action and to the affine chart $\IC^2_\ell$ around it, which we call the
$\ell$-th patch. Its local coordinates $z_1,z_2$ vanish on $D_\ell$ and $D_{\ell+1}$, respectively. Their characters
$(y_{1,\ell},y_{2,\ell})$, the \emph{patch characters}, satisfy the recursion~\cite[Section~2.1]{Khlaif:2026rnb}
\begin{equation}\label{patchrec}
y_{1,\ell+1}=y_{1,\ell}^{\,h_{\ell+1}}\,y_{2,\ell}~,\qquad y_{2,\ell+1}=y_{1,\ell}^{-1}~,\qquad (y_{1,1},y_{2,1})=(y_1,y_2)~.
\end{equation}
For $\IP^2$, where $h_\ell=-1$, this gives $(y_1,y_2)$, $(y_2/y_1,1/y_1)$ and $(1/y_2,y_1/y_2)$. The data for $\IF_n$ and ${\rm dP}_2$
are given in Sections~\ref{sec:Fn} and~\ref{sec:dP2}. A flux vector $\vec\sfp\in\IZ^\chi$ defines the divisor
$D_{\vec\sfp}\coloneqq\sum_\ell\sfp_\ell D_\ell$, whose self-intersection is
\begin{equation}
D_{\vec\sfp}^2\,=\,-\sum_\ell h_\ell\sfp_\ell^2\,+\,2\sum_\ell\sfp_\ell\sfp_{\ell+1}~,
\end{equation}
with indices understood mod $\chi$. We denote by $\zeta_{\vec\sfp}$ the number of vanishing entries of $\vec\sfp$, as
in~\cite{Khlaif:2026rnb}.

\subsection{The localization integral}\label{sec:s2}

Following~\cite[Equations~(3.9)--(3.10)]{Khlaif:2026rnb}, the path integral of 5D $\mathcal N=1^*$ $U(2)$ SYM theory on $S\times \mathbb{S}^1_{\boldsymbol\beta}$
localizes onto a sum over Cartan fluxes $\vec\sfp\in\IZ^\chi$ through the toric divisors, subject to
\begin{equation}\label{parity}
D_{\vec\sfp}\equiv c_1\mod 2H^2(S,\IZ)~,
\end{equation}
 and an integral over the Cartan zero mode $a$. The integrand is a product of Nekrasov partition functions, one
for each affine patch:
\begin{equation}
\mathcal Z[S]=\sum_{\vec\sfp\in\IZ^\chi}\int\! {\rm d}a\,\prod_{\ell=1}^\chi Z^{U(2)}_{\rm full}[\IC^2](a_\ell,\epsilon_{1,\ell},\epsilon_{2,\ell})~,
\qquad a_\ell=a+\tfrac12\sfp_\ell\,\epsilon_{1,\ell}+\tfrac12\sfp_{\ell+1}\,\epsilon_{2,\ell}~.
\end{equation}
In terms of characters, the Cartan variable of patch $\ell$ is $X_\ell=X\,y_{1,\ell}^{\sfp_\ell}y_{2,\ell}^{\sfp_{\ell+1}}$.

\subsection{The contour and the sign rule}\label{sec:s3}

The integral over $a$ is not yet defined, since the integrand has poles on the real axis. In~\cite[Equations~(3.11)--(3.17)]{Khlaif:2026rnb}, generalizing~\cite{Bonelli:2020xps}, the
Cartan zero modes $(\eta,\chi^+,h)$ are treated with the $Q$-exact deformation
$s\,Q\,{\rm Tr}[{\rm Im}\,\phi\,\chi^+\wedge\omega]$.
The resulting Gaussian integral localizes ${\rm Im}\,a$ at $-2\pi\vec\beta\cdot\vec\sfp/s$, and in the zero-coupling limit $g_{\rm YM}\to0$ the
integral becomes a sum of residues at $a=0,\frac{\pi\mathrm{i}}{\boldsymbol\beta}$, weighted by the sign of the slope of the flux:
\begin{equation}\label{signrule}
\mathcal Z[S]=\frac14\sum_{\vec\sfp\in\IZ^\chi}\sgn(\vec\beta\cdot\vec\sfp)\,\Res_{a=0,\frac{\pi\mathrm{i}}{\boldsymbol\beta}}Z^{U(2)}_{\rm full}[S]\big|_{\vec\sfp}~,
\qquad \beta_\ell=\frac1{2\pi}\int_S\omega\wedge w_\ell=J\cdot D_\ell~,
\end{equation}
with $\sgn(0)=0$, where $w_\ell$ is the two-form Poincar\'e dual to $D_\ell$ (normalized as in~\cite{Khlaif:2026rnb}). Here $J=[\omega]$ is the polarization, and $\vec\beta\cdot\vec\sfp=J\cdot D_{\vec\sfp}$ is the slope of the flux.
For example, for $\IP^2$ with $\omega=w_1+w_2+w_3$, the sign is $\sgn(|\vec\sfp|)$, with $|\vec\sfp|=\sfp_1+\sfp_2+\sfp_3$.

\subsection{The integrand}\label{sec:s4}

The integrand of~\eqref{signrule}, given in~\cite[Equations~(4.44)--(4.45)]{Khlaif:2026rnb}, is the product of a classical, a one-loop and an instanton factor:
\begin{equation}\label{Zfull}
Z^{U(2)}_{\rm full}[S]\big|_{\vec\sfp}=\sfq^{\Delta_{c_1,\vec\sfp}}\;
\Exp\!\big[(y-1)\chi_S(X)\big]\;\prod_{\ell=1}^\chi Z^{U(2)}_{\rm inst}[\IC^2_\ell](X_\ell)~,\qquad
\Delta_{c_1,\vec\sfp}=\tfrac14\big(c_1^2-D_{\vec\sfp}^2\big)~,
\end{equation}
where $\chi_S=\sum_\ell (X_\ell+X_\ell^{-1})/[(1-y_{1,\ell}^{-1})(1-y_{2,\ell}^{-1})]$. On $\IP^2$,
$\Delta_{c_1,\vec\sfp}=\frac14(c_1^2-|\vec\sfp|^2)$. Both the one-loop and the instanton factors can be written in a form that makes
the residues finite and algebraic.

\paragraph{One-loop factor.} We have $\chi_S=X\,A(\vec\sfp)+X^{-1}A(-\vec\sfp)$, where
\begin{equation}
A(\vec\sfp)\,\coloneqq\,\sum_\ell\frac{y_{1,\ell}^{\sfp_\ell}y_{2,\ell}^{\sfp_{\ell+1}}}{(1-y_{1,\ell}^{-1})(1-y_{2,\ell}^{-1})}
\,=\,\sum_i(-1)^i\,{\rm ch}_T H^i\big(S,\mathcal O(D_{\vec\sfp})\big)\,=\,\sum_M a_M(\vec\sfp)\,M~.
\end{equation}
Here and below, $M$ denotes a character of the torus $T=(\IC^\times)^2$ acting on $S$, i.e., a Laurent monomial $M=y_1^ay_2^b$ with
$(a,b)\in\IZ^2$, and $a_M(\vec\sfp)\in\IZ$ is its multiplicity in $A(\vec\sfp)$. The function $A(\vec\sfp)$ is, by the Atiyah--Bott formula, the equivariant Euler characteristic of the line bundle $\mathcal O(D_{\vec\sfp})$. It is therefore a
Laurent polynomial in $(y_1,y_2)$ with integer coefficients $a_M$: monomials from $H^0$ and $H^2$ count positively, those from
$H^1$ negatively. The plethystic exponential is then a finite product,
\begin{equation}\label{oneloop}
\Exp\big[(y-1)\chi_S\big]=\prod_M\Big(\frac{1-XM}{1-yXM}\Big)^{a_M(\vec\sfp)}\Big(\frac{1-M/X}{1-yM/X}\Big)^{a_M(-\vec\sfp)}~.
\end{equation}
On $\IP^2$, $H^1$ vanishes and all $a_M\in\{0,1\}$~\cite[Equation~(A.33)]{Khlaif:2026rnb}. On $\IF_n$ and ${\rm dP}_2$, coefficients $-1$,
from $H^1$, occur for fluxes with entries of both signs.

\paragraph{Instanton factor.} $Z^{U(2)}_{\rm inst}[\IC^2]$ is the sum over pairs of Young diagrams~\cite[Equations~(4.10)--(4.11)]{Khlaif:2026rnb} of
\begin{equation}
\sfq^{|\vec\lambda|}\,\prod_w\frac{1-y\,w}{1-w}~,
\end{equation}
 the product running over the tangent weights $w$ of the corresponding fixed point of the
instanton moduli space. As shown in~\cite[Equation~(4.31)]{Khlaif:2026rnb}, it factorizes as $Z^{U(2)}_{\rm inst}=\mathsf Z^2H(X)$, where
\begin{equation}
\mathsf Z\,\coloneqq\,\Exp\left[\frac{y\,\sfq\,(1\,-\,y\,y_1)\,(1\,-\,y\,y_2)}{(1\,-\,y_1)\,(1\,-\,y_2)\,(1\,-\,y^2\,\sfq)}\right] ~,
\end{equation}
does not depend on $X$, and $H$ obeys the
Zamolodchikov-type recursion~\cite[Equations~(4.33)--(4.35)]{Khlaif:2026rnb}
\begin{equation}\label{rec}
H(X)\,=\,1\,-\,\sum_{m,n\ge1}\frac{\sfq^{mn}\,T^{\rm adj}_{m,n}\,H(y_1^my_2^{-n})}{(y_1y_2)^{mn}\,(X^{-1}-y_1^my_2^n)(1-Xy_1^{-m}y_2^{-n})}~,
\end{equation}
\begin{equation}
T^{\rm adj}_{m,n}=\frac{1+y_1^my_2^n}{(y_1y_2)^{mn}}\underbrace{\prod_{i=-m+1}^{m}\,\prod_{j=-n+1}^n}_{(i,j)\neq(0,0),(m,n)}\,\frac{y_1^i\,y_2^j}{1\,-\,y_1^i\,y_2^j}\,\prod_{i=-m+1}^m\,\prod_{j=-n+1}^n\,\left(\,1\,-\,y_1^i\,y_2^j\,y\,\right)~.
\end{equation}
Thus, $H$ has only simple poles, at $X^{\pm1}=y_1^my_2^n$ with $m,n\ge1$, and all of its $X$-dependence sits in the explicit
prefactors of~\eqref{rec}. The residue at the pole $X=y_1^my_2^n$ involves $H$ at the \emph{dual point} $X=y_1^my_2^{-n}$, obtained by
reversing the sign of the $\epsilon_2$-component of the Cartan variable at the pole. This is the 5D version of the reflection
$a\to\hat a$ of the Zamolodchikov recursion~\cite{Bershtein:2015xfa,Bonelli:2020xps}. Since the dual points are generic, the
coefficients $H(y_1^my_2^{-n})$ are $\sfq$-series independent of $X$, obtained by evaluating~\eqref{rec} again at the dual points,
order by order in $\sfq$.

\subsection{Order of the pole at \texorpdfstring{$a=0$}{a=0}}\label{sec:s5}

We now determine the order of the pole of the integrand at $a=0,\frac{\pi\mathrm{i}}{\boldsymbol\beta}$, i.e., $X=1$, for generic $(y_1,y_2,y)$.
Poles can come from the instanton factors and from the one-loop factor. 

\paragraph{Instanton factors.} In patch $\ell$, a term of~\eqref{rec} is singular at $X=1$ only if
$X_\ell^{\pm1}=y_{1,\ell}^my_{2,\ell}^n$ there, i.e., $(m,n)=\pm(\sfp_\ell,\sfp_{\ell+1})$. Hence, the instanton factor of patch $\ell$ has a simple pole at $X=1$ if and only if $\sfp_\ell\sfp_{\ell+1}>0$, and this pole comes with a factor $\sfq^{|\sfp_\ell\sfp_{\ell+1}|}$.
Thus, each maximal string of $r$ cyclically consecutive non-zero entries of the same sign contributes $r-1$ instanton poles. For the case where all the entries are non-zero and of the same sign, we get $\chi$ instanton poles.

\paragraph{One-loop factor.} The one-loop factor~\eqref{oneloop} vanishes at $X=1$ to order
$\rho(\vec\sfp)\coloneqq a_1(\vec\sfp)+a_1(-\vec\sfp)$, where $a_1$ is the coefficient of the trivial character $M=1$ in~$A$; a negative $\rho$
means a pole. The coefficient $a_1(\vec\sfp)$ is the Euler characteristic of the weight-zero part of $H^*(S,\mathcal O(D_{\vec\sfp}))$,
which by the toric description of line-bundle cohomology~\cite[Section~9.1]{cox2024toric} only depends on the signs of the entries of
$\vec\sfp$. Let $k_\pm$ be the number of maximal cyclic strings of consecutive positive (negative) entries. Then:
\begin{itemize}
\item if all entries are non-zero and of the same sign, $\rho(\vec\sfp)=2$, from the constant section of $\mathcal O(\pm D_{\vec\sfp})$ and
its Serre dual, and all $\chi$ patches have an instanton pole;
\item otherwise, $a_1(\vec\sfp)=1-k_-$ and $a_1(-\vec\sfp)=1-k_+$, so $\rho(\vec\sfp)=2-k_+-k_-$, while the number of instanton poles is
$\chi-\zeta_{\vec\sfp}-k_+-k_-$.
\end{itemize}
For instance, for $\chi=5$ and $\vec\sfp=(1,2,0,-1,-1)$, $k_+=k_-=1$: the one-loop factor is regular and non-zero at $X=1$, and
patches 1 and 4 have a pole. For $\chi=4$ and $\vec\sfp=(1,-1,1,-1)$, $k_+=k_-=2$: the one-loop factor has a double pole and no patch
has one. In all cases, the strings cancel, and the integrand has, at $a=0$, a pole of order exactly
\begin{equation}\label{poleorder}
d(\vec\sfp)=\chi-2-\zeta_{\vec\sfp}\ \le\ \chi-2~,
\end{equation}
with equality if and only if no entry vanishes. Only fluxes with at least three non-zero entries contribute. The order $d$ is the
same for all sign flips of $\vec\sfp$, but its distribution between the one-loop and instanton factors is not. On $\IP^2$, every
contributing flux has $d=1$. On $\IF_n$, $d=2$ for fluxes without zero entries and $d=1$ for fluxes with one zero entry, the two
cases $\zeta_{\vec\sfp}=0,1$ of~\cite[Subsection~7.3]{Khlaif:2026rnb}. On ${\rm dP}_2$ there are poles of order 3, and fluxes with two vanishing
entries also contribute, as anticipated in~\cite[Subsection~7.3]{Khlaif:2026rnb}. Note also that $d(\vec\sfp)-1$ is the dimension of the generic
Klyachko fixed locus $\mathcal M_{0,\chi-\zeta_{\vec\sfp}}$ with data $\vec v=\vec\sfp$ (Subsection~\ref{sec:s7}), in agreement with the remark
of~\cite[Subsection~3.3]{Khlaif:2026rnb} that higher-order poles correspond to fixed loci of positive dimension.

\subsection{Residue at a pole of order \texorpdfstring{$d\le\chi-2$}{d<=chi-2}}\label{sec:s6}

Since $X=e^{-2\boldsymbol\beta a}$, the measure is ${\rm d}a\propto {\rm d}X/X$. Following~\cite{Bonelli:2020xps,Khlaif:2026rnb}, we compute the residue by setting
$X=1+t$ and expanding every factor of~\eqref{Zfull} in Laurent series in $t$, with coefficients that are $\sfq$-series truncated at the
order needed. For each factor, $d$ terms beyond the leading power are kept:
\begin{enumerate}
\item each one-loop factor $[(1-X^{\pm1}M)/(1-yX^{\pm1}M)]^{a_M}$ is expanded directly, and the factors with $M=1$ supply $t^{\pm a_1}$;
\item for each patch, the expansion $H_\ell(X_\ell(1+t))=\sum_{j\ge-1}h_{\ell,j}(\sfq)\,t^j$ is obtained \emph{exactly}
from~\eqref{rec}. If $\sfp_\ell\sfp_{\ell+1}>0$, the term $(m,n)=(|\sfp_\ell|,|\sfp_{\ell+1}|)$ gives the $t^{-1}$ part and a regular
tail, and all other terms are Taylor expanded. Their coefficients are the $\sfq$-series $H_\ell(y_{1,\ell}^my_{2,\ell}^{-n})$ at the dual
points, so the derivatives of the regular part never require differentiating a sum over Young diagrams;
\item the $\chi+1$ Laurent series are multiplied, and the coefficient of $t^{-1}$ is read off.
\end{enumerate}
Apart from the depth of the expansions, this procedure is equally valid for any degree $d$. On $\IP^2$ it reproduces the closed
formula~\eqref{closed} below, i.e.~\cite[Equation~(6.32)]{Khlaif:2026rnb}.

\subsection{Orbits and stability}\label{sec:s7}

Let $\eta\in\{\pm1\}^\chi$ act on fluxes by flipping the signs of their entries, $(\eta\vec\sfp)_\ell=\eta_\ell\sfp_\ell$, with
$\eta_\ell=+1$ whenever $\sfp_\ell=0$. Following~\cite[Sections~3 and~6]{Khlaif:2026rnb}, we group the fluxes into orbits $\{\eta\vec\sfp\}$ with
$\vec\sfp\in\IZ^\chi_{\ge0}$. An orbit has $2^{\chi-\zeta_{\vec\sfp}}$ elements, all with the same pole order $d$.

The orbits are naturally compared with Klyachko's description of rank 2 torus-equivariant reflexive
sheaves~\cite{klyachko1991vector,Kool2015}, which we now briefly recall. Such a sheaf is determined, up to a twist by an equivariant line
bundle, by a jump $v_\ell\ge0$ for each ray and, for each $\ell$ with $v_\ell>0$, a line in $\IC^2$, i.e., a point $P_\ell\in\IP^1$, at
which the filtration of the generic fiber associated with $D_\ell$ jumps. Configurations related by $PGL(2,\IC)$ are isomorphic. The
torus-fixed loci with data $\vec v$ are therefore labeled by the ways of grouping the points $\{P_\ell:v_\ell>0\}$ into groups $G$ of
coinciding points, with $n\ge3$ distinct groups (for $n\le2$, the sheaf splits). Each such locus is a copy of the moduli space
$\mathcal M_{0,n}$ of $n$ distinct points on $\IP^1$, with Euler number $(-1)^{n-3}(n-3)!$, and the sheaf has
\begin{equation}\label{c2kly}
c_2\,=\,c_2(\vec v)\,-\!\!\sum_{\substack{\ell:\,P_\ell=P_{\ell+1}}}\!\! v_\ell v_{\ell+1}~,\qquad
c_2(\vec v)\coloneqq\Delta_{c_1,\vec v}+\sum_\ell v_\ell v_{\ell+1}~,
\end{equation}
where $\Delta_{c_1,\vec v}$ is defined in~\eqref{Zfull}. It is $\mu$-stable (semistable) for the polarization $J$ if and only
if~\cite{Kool2015}
\begin{equation}\label{klystab}
2\sum_{\ell\in G}\beta_\ell v_\ell\,<\,\vec\beta\cdot\vec v\quad(\le)\qquad\text{for every group }G~,
\end{equation}
with $\beta_\ell=J\cdot D_\ell$. Summing $(-1)^{n-3}(n-3)!\,\sfq^{c_2}$ over the stable loci gives Kool's toric count of
$\mu$-stable vector bundles~\cite{Kool2015}; the count of torsion-free sheaves follows by dividing by $\bar\eta^{2\chi}$, the
contribution of point-like instantons~\cite[Equation~(2.25)]{Khlaif:2026rnb}, where
\begin{equation}\label{etabar}
\bar\eta(\sfq)\coloneqq\prod_{k\ge1}(1-\sfq^k)~.
\end{equation} On $\IP^2$, the condition $n\ge3$ forces three distinct points,
and~\eqref{klystab} reduces to the triangle inequalities on $\vec v$~\cite[Equation~(2.28)]{Khlaif:2026rnb}.

In the localization sum, we keep the orbits of the fluxes $\vec\sfp=\vec v$ for which some (semi)stable fixed locus has
$c_2\le c_2^{\rm max}$, where $c_2^{\rm max}$ denotes the highest power of $\sfq$ computed. Individual elements of an orbit contribute at many powers of $\sfq$, including
negative ones. In all cases considered, these cancel within the orbit, which then contributes only from the lowest $c_2$ of its
fixed loci on. Each orbit is
summed term by term. Reflections with $\vec\beta\cdot\eta\vec\sfp=0$ drop out by the rule $\sgn(0)=0$. They are the source of the
weight $\frac12$ of strictly semistable fluxes.

\subsection{The final formula}\label{sec:s8}

Collecting the above, and denoting by $\Res$ the coefficient of $(X-1)^{-1}$ in
$Z_{\rm full}\,{\rm d}X/X$, the generating function of rank 2 VW invariants is
\begin{equation}\label{general}
\mathcal Z_{c_1}[S]\,=\,\frac{1}{4(1-y)}\,\sum_{\vec\sfp\in\IZ^\chi_{\ge0}}\ \sum_{\eta}\sgn(\vec\beta\cdot\eta\vec\sfp)\,
\Res_{X=1}Z^{U(2)}_{\rm full}[S]\big|_{\eta\vec\sfp}\ \big(+\,B_S\ \text{if }c_1\equiv0\big)~,
\end{equation}
with the zero-flux term $B_S$ derived in Subsection~\ref{sec:JK} below. The overall normalization fixes the sign of~\cite[Equation~(3.17)]{Khlaif:2026rnb} such that the
$\sfq^1$ term is $+1$. The factor $1-y$ is the one carried by a simple pole~\cite[Subsection~4.1]{Khlaif:2026rnb}. We divide by it uniformly,
whatever $d$, and remove no further power of $1-y$. With this normalization the orbit sums for $\IF_0$, $\IF_1$ and ${\rm dP}_2$ are
the refined invariants obtained by wall-crossing or by~\cite{Beaujard:2020sgs}, as we will see in Sections~\ref{sec:Fn} and~\ref{sec:dP2} below.
\subsection{Jeffrey--Kirwan form and the zero-flux term}\label{sec:JK}

For $c_1\equiv0$ the flux $\vec\sfp=0$ is allowed, but $d(\vec 0)=-2$, so it does not contribute to the residue sum
in~\eqref{general}. However, its integrand has simple poles at the mass-dependent  values $X=y^{\pm1}$, which lie outside the
lattice of poles $X=y_1^ay_2^b$. In this subsection, we show that a Jeffrey--Kirwan (JK) form of the contour prescription selects
one of them, and we determine the resulting zero-flux term $B_S$. We write $N$ for the rank and $|W|=N!$ for the order of the Weyl
group; the rank 3 case is treated in Section~\ref{sec:rank3}.

\paragraph{The sign rule as a JK residue.}\label{sec:JKsign}
In one variable, the JK residue at a simple pole of charge $Q=\pm\alpha$ is $\sgn(Q)\,\theta(Q\xi)\Res$~\cite{JK,Benini:2013xpa,Hori:2014tda}.\footnote{Here $\theta$ is the Heaviside step function, $\theta(x)=1$ for $x>0$ and $\theta(x)=0$ for $x<0$. We choose $\xi$ generic such that $x=0$ never arises.}
At rank 2 we give the pole at $X=1$ the charge $\alpha$ of $X=x_1/x_2$, and take $\xi_{\vec\sfp}=\vec\beta\cdot\vec\sfp$.
It is proportional to $\mu(\mathcal L_1)-\mu(\mathcal L_2)$, the slope difference of the Cartan line bundles. Since
$Z_{\rm full}|_{-\vec\sfp}(X)=Z_{\rm full}|_{\vec\sfp}(1/X)$ (as a consequence of Weyl invariance), the residue at $X=1$ is odd under $\vec\sfp\to-\vec\sfp$. Hence
$\sum_{\vec\sfp}\theta(\xi_{\vec\sfp})\Res=\frac12\sum_{\vec\sfp}\sgn(\xi_{\vec\sfp})\Res$, and the flux sum of~\eqref{general} reads
\begin{equation}\label{JK2}
\mathcal Z_{c_1}[S]=\frac{1}{|W|\,(1-y)}\sum_{\vec\sfp\in\IZ^\chi}{\rm JK}_{\xi_{\vec\sfp}}\Big[Z^{U(2)}_{\rm full}\big|_{\vec\sfp}\,
\frac{{\rm d}X}{X}\Big]~,\qquad |W|=2~.
\end{equation}
The factor $\frac14$ of~\cite[Equation~(3.17)]{Khlaif:2026rnb} is thus $\frac1{|W|}\times\frac12$. Equation~\eqref{JK2} is the case $N=2$ of
\begin{equation}\label{JKN}
\mathcal Z^{(N)}_{c_1}[S]=\frac{1}{|W|\,(1-y)^{N-1}}\sum_{p}{\rm JK}_{\xi_p}\Big[Z^{U(N)}_{\rm full}\big|_p\,
\bigwedge_{i=1}^{N-1}\frac{{\rm d}X_i}{X_i}\Big]~,\qquad |W|=N!~,
\end{equation}
which we use at rank 3 in Section~\ref{sec:rank3}, in agreement with the expectation stated in~\cite[Section~3]{Khlaif:2026rnb} that the
higher-rank contour should be a JK residue.

\paragraph{Zero slope.}\label{sec:JKzero}
The JK residue requires a generic $\xi$. When $\xi_{\vec\sfp}=0$, we replace it by a generic auxiliary
$\xi'$ and require that the result does not depend on $\xi'$. The fluxes with $\xi_{\vec\sfp}=0$ include the principal fluxes
$\vec\sfp={\rm div}\,\chi^\lambda$. Here, $\chi^\lambda$, $\lambda\in\IZ^2$, is a character of the torus, viewed as a rational function on
$S$, and ${\rm div}\,\chi^\lambda=\sum_\ell\langle\lambda,v_\ell\rangle D_\ell$ is its divisor~\cite[Proposition~4.1.2]{cox2024toric}, i.e.,
$\sfp_\ell=\langle\lambda,v_\ell\rangle$. The fluxes $\vec\sfp$ and $\vec\sfp+{\rm div}\,\chi^\lambda$ define the same class in
${\rm Pic}(S)=\IZ^\chi/\IZ^2$, and we call them equivariant lifts of each other; the principal fluxes are the lifts of the trivial
class. On $\IP^2$, ${\rm div}\,\chi^\lambda=(\lambda_1,\lambda_2,-\lambda_1-\lambda_2)$, and $\xi_{\vec\sfp}\propto|\vec\sfp|$ vanishes only for
these. For the polarizations used below for $\IF_n$ and ${\rm dP}_2$ away from the canonical one, the other fluxes with $\xi_{\vec\sfp}=0$
have $\Delta_{c_1,\vec\sfp}\ge30$, far beyond the orders computed in this work. At $J=c_1(S)$ on $\IF_0$ and $\IF_1$, they appear at
$\Delta_{c_1,\vec\sfp}=1$ and $2$ (Section~\ref{sec:Fn}), as already observed in~\cite{Bonelli:2020xps}. For any
$\vec\sfp\neq0$ with $\xi_{\vec\sfp}=0$, the pair $\pm\vec\sfp$ gives $\theta(\xi')(\Res_{\vec\sfp}+\Res_{-\vec\sfp})=0$ for either sign
of $\xi'$. This is the rule $\sgn(0)=0$, and with it the weight $\frac12$ of strictly semistable fluxes. For instance, on $\IP^2$ the
reflections of $(1,1,2)$ with $\xi=0$, such as $(1,1,-2)$, are principal.

\paragraph{Zero flux.} For $\vec\sfp=0$ there is no pole at $X=1$, and the JK residue for $\xi'$ involves the other singular
points of $Z_{\rm full}|_{\vec0}\,{\rm d}X/X$ on $\IC^\times$. The lifts of a class are related by
\begin{equation}\label{lifts}
Z^{U(2)}_{\rm full}\big|_{\vec\sfp+{\rm div}\,\chi^\lambda}(X)=Z^{U(2)}_{\rm full}\big|_{\vec\sfp}\big(X\,\chi^\lambda\big)~,\qquad
\chi^\lambda\equiv y_1^{\lambda_1}y_2^{\lambda_2}~,
\end{equation}
since every $X_\ell$ and $A(\vec\sfp)$ are multiplied by $\chi^\lambda$, while $D_{\vec\sfp}^2$ is unchanged. The singular points of the
zero-flux integrand are therefore of three kinds:
\begin{itemize}
\item[(a)] The instanton poles $X^{\pm1}=y_{1,\ell}^my_{2,\ell}^n$ are characters $\chi^\lambda$. By~\eqref{lifts}, they are the poles at
$X=1$ of principal fluxes; for instance, on $\IP^2$, $\Res_{X=y_1y_2}=\Res_{X=1}Z_{\rm full}|_{(1,1,-2)}$. These poles are already
in the flux sum, where they cancel in pairs, and should not be counted again.
\item[(b)] The mass-dependent  poles $X=y^{\pm1}$ are the image of $X=1$ under no lift, since $y$ is not a character.
\item[(c)] At $X=0,\infty$ the gauge group is broken to $U(1)^2$. These points are discarded in every sector, like the regular
part in~\cite{Bonelli:2020xps}.
\end{itemize}
We orient the mass hyperplane $X^\alpha=y^s$ by the charge $Q=s\alpha$. Then, ${\rm JK}_{\xi'>0}=\Res_{X=y}$, and
${\rm JK}_{\xi'<0}=-\Res_{X=1/y}=\Res_{X=y}$, because $Z_{\rm full}|_{\vec0}$ is Weyl invariant and ${\rm d}X/X$ is odd. With the prefactor
of~\eqref{JK2}, the zero-flux sector thus gives, for either sign of $\xi'$,
\begin{equation}\label{B2}
B_S\,\coloneqq\,\frac{1}{2(1-y)}\,\Res_{u=y}\left[\frac{{\rm d}u}{u}\,Z_{\rm 1-loop}(u)\big|_{\vec0}\prod_{\ell=1}^\chi Z^{U(2)}_{\rm inst}[\IC^2_\ell](u)\right]
\,=\,-\frac{1}{2y(1+y)}\,\prod_{\ell=1}^\chi Z^{U(2)}_{\rm inst}[\IC^2_\ell](y)~,
\end{equation}
where we used $A(\vec0)=1$, so that $Z_{\rm 1-loop}(u)|_{\vec 0}=(1-u)(1-u^{-1})/[(1-yu)(1-yu^{-1})]$, and $\Delta_{0,\vec0}=0$, valid on any
$S$. Its weight $\frac12=1/|W|$ differs from the $\frac14$ of a flux because $\vec\sfp=0$ has no Weyl partner. Instead, the Weyl
group exchanges the two mass poles, and $\xi'$ selects one of them. Since the poles of the instanton factors lie on the lattice
$y_1^ay_2^b$, the mass pole is isolated. At $y=1$ each $Z^{U(2)}_{\rm inst}$ reduces to $\bar\eta^{-2}$, so the unrefined limit of $B_S$ is
$-\frac14\bar\eta^{-2\chi}$, the constant added by hand in~\cite{Khlaif:2026rnb}. In Sections~\ref{sec:P2}--\ref{sec:dP2} we show that, for all
surfaces considered, $B_S$ removes the $\Omega$-dependence of the $c_1\equiv0$ residue sum, and that the total is the generating function
of refined rational invariants.

\paragraph{Orientation and the $\sfq^0$ term.}\label{sec:JKq0}
Reversing the orientation, $Q\to-Q$, turns $B_S$ into $-B_S$. The orientation is therefore fixed by the $\sfq^0$ term, which is known a
priori. Since the flux sum starts at $\sfq^1$, $[\sfq^0]\mathcal Z_0$\footnote{Throughout, $[\sfq^n]F$ denotes the coefficient of $\sfq^n$ in the $\sfq$-series $F$.} must be the rational invariant of the strictly semistable sheaf
$\mathcal O\oplus\mathcal O$. With $\Omega(\mathcal O)=1$, the multi-cover formula~\cite{Joyce:2008pc,Manschot:2010qz} gives
$(y^{1/2}-y^{-1/2})/(2(y-y^{-1}))$ in symmetric conventions. Our normalization multiplies this by $(-y^{1/2})^{-3}$, where $-3=4c_2-3$ is
the expected dimension. The result is $-1/(2y(1+y))=[\sfq^0]B_S$, which fixes the orientation $Q=s\alpha$.

\paragraph{Mass poles come only from the zero flux.}\label{sec:JKonly}
We now show that, on a surface with $J\cdot K<0$, the JK prescription discards the mass poles of all other fluxes, except for one
family. A mass pole $X=y^{\pm1}$ of a flux $\vec\sfp$ comes from the trivial character in $A(\mp\vec\sfp)$ with positive multiplicity,
since a monomial $M$ of multiplicity $m$ in $A(\vec\sfp)$ contributes $[(1-XM)/(1-yXM)]^m$ to the one-loop factor. As a character,
$A(\vec\sfp)=\chi_T(\mathcal O(D_{\vec\sfp}))$, so a positive multiplicity needs the trivial character in $H^0$ or $H^2$. We consider the
three kinds of fluxes in turn.
\begin{itemize}
\item \emph{Non-zero slope.} Let $\xi_{\vec\sfp}>0$; the case $\xi_{\vec\sfp}<0$ is its Weyl image. With the orientation $Q=s\alpha$,
${\rm JK}_{\xi_{\vec\sfp}}$ selects the poles of charge $+\alpha$: $X=1$, and the mass pole $X=y$, which needs the trivial character in
$A(-\vec\sfp)$. Since $J\cdot D_{\vec\sfp}>0$, $H^0(\mathcal O(-D_{\vec\sfp}))=0$. The trivial character of $H^2(\mathcal O(-D_{\vec\sfp}))\simeq
H^0(\mathcal O(K+D_{\vec\sfp}))^\vee$ requires the $T$-divisor $K+D_{\vec\sfp}=\sum_\ell(\sfp_\ell-1)D_\ell$ to be effective, i.e.,
$\sfp_\ell\ge1$ for all $\ell$. On $\IP^2$, $\IF_0$, $\IF_1$ and ${\rm dP}_2$ the multiplicity is then exactly 1, and $\le0$ otherwise.
The JK prescription, therefore, discards the mass poles of every flux with a vanishing or negative entry. An example is
$\vec\sfp=(0,k,k)$ on $\IP^2$, with $\xi_{\vec\sfp}=2k>0$. Its only mass pole is at $X=y^{-1}$, from the canonical section of
$\mathcal O(D_{\vec\sfp})=\mathcal O(2k)$. It has charge $-\alpha$ and is not selected. Since $(0,k,k)$ has no pole at $X=1$ either
($d=0$), it does not contribute at all: the constant $-\frac14$ assigned in~\cite{Khlaif:2026rnb} to these fluxes comes from the zero flux instead.
\item \emph{Zero slope, $D_{\vec\sfp}\neq0$.} On a wall, classes $D\neq0$ with $J\cdot D=0$ also have zero slope. They have no mass poles:
neither $\mathcal O(\pm D)$ nor $\mathcal O(K\mp D)$ has sections, by $J\cdot D=0$ and $J\cdot K<0$, so $A(\pm\vec\sfp)$ has no monomial of
positive multiplicity. Their residues at $X=1$ cancel between $\pm\vec\sfp$. This agrees with the absence of multi-cover terms for
$\mathcal L_1\not\simeq \mathcal L_2$. Such classes appear at $J=c_1(S)$ on $\IF_0$ and $\IF_1$ (Section~\ref{sec:Fn}); on $\IP^2$ there are none.
\item \emph{Zero class.} The lifts $\vec\sfp={\rm div}\,\chi^\lambda$ of $D=0$ have $A(\vec\sfp)=\chi^\lambda$, which contains the trivial character
only for $\lambda=0$. The zero flux is therefore the only flux of its class with mass poles, and they give~\eqref{B2}.
\end{itemize}
The fluxes with $\xi_{\vec\sfp}\neq0$ and all $\sfp_\ell\ge1$ remain, such as $(1,1,1)$ for $c_1=1$, and $(1,1,2)$, $(1,2,1)$, $(2,1,1)$
for $c_1=0$ on $\IP^2$. The residues at their selected mass poles need no instanton pole, and start at $\sfq^{\Delta_{c_1,\vec\sfp}}$, with
$\Delta_{c_1,\vec\sfp}=c_2(\mathcal L_1\oplus \mathcal L_2)$. On $\IP^2$, $|\vec\sfp|\ge3$ gives $\Delta_{c_1,\vec\sfp}=(c_1^2-|\vec\sfp|^2)/4\le-2$, a
contribution at negative powers of $\sfq$ that no other flux can cancel. Therefore, these poles must be dropped. They have a natural
interpretation. The pole comes from the summand $H^0(\mathcal O(K+D_{\vec\sfp}))^\vee$ of the adjoint hypermultiplet zero modes, i.e.,
from the Higgs-field component $\phi\in{\rm Hom}(\mathcal L_2,\mathcal L_1\otimes K)$, with $c_1(\mathcal L_1)-c_1(\mathcal L_2)=D_{\vec\sfp}$. Thus, it would be the
contribution of the split Higgs pair $(\mathcal L_1\oplus \mathcal L_2,\phi)$ on the monopole branch. A non-zero $\phi$ requires
$J\cdot(K+D_{\vec\sfp})\ge0$, i.e., $J\cdot D_{\vec\sfp}\ge-J\cdot K>0$. The $\phi$-invariant subsheaf $\mathcal L_1$ then has a slope greater than that
of $\mathcal L_1\oplus \mathcal L_2$ and destabilizes the pair. This is the mechanism by which the monopole branch does not contribute to the VW
invariants when $J\cdot K<0$~\cite{Tanaka:2017jom}. At rank $N$, the split sheaf is $\oplus_\alpha \mathcal L_\alpha$, and the same argument applies to
each pair of Cartan line bundles with different slopes.

\paragraph{Summary: the inputs of the prescription.}\label{sec:JKinputs}
The rank 2 generating function is the JK residue~\eqref{JK2}, with $\xi_{\vec\sfp}=\vec\beta\cdot\vec\sfp$, a generic auxiliary $\xi'$ in
the zero-slope sector, and the orientation $Q=s\alpha$ of the mass hyperplanes. On surfaces with $J\cdot K<0$ it reduces to
\begin{equation}\label{generalB}
\mathcal Z_{c_1}[S]\,=\,\frac{1}{4(1-y)}\,\sum_{\vec\sfp\in\IZ^\chi_{\ge0}}\ \sum_{\eta}\sgn(\vec\beta\cdot\eta\vec\sfp)\,
\Res_{X=1}Z^{U(2)}_{\rm full}[S]\big|_{\eta\vec\sfp}\ +\ \delta_{c_1\equiv0}\,B_S~,
\end{equation}
i.e.~\eqref{general} with the zero-flux term~\eqref{B2}, provided two inputs are added. They are not derived from the zero-mode
analysis of Subsection~\ref{sec:s3}:
\begin{enumerate}
\item the exclusion of the mass poles selected at non-zero slope for fluxes with all $\sfp_\ell\ge1$. As explained above, they would correspond to split Higgs pairs on the monopole branch, which is empty for $J\cdot K<0$, so their exclusion is required by stability;
\item the orientation of the mass hyperplanes, fixed at rank 2 by the $\sfq^0$ term. At rank 3, it does not matter
(Subsection~\ref{sec:r3c0}).
\end{enumerate}
Apart from these, the JK prescription accounts for the location $X=y$ of the zero-flux term, its weight $1/|W|$, and the absence of
mass-pole contributions from all other fluxes, in particular from $(0,k,k)$ on $\IP^2$.

\section{Rank 2 VW invariants on \texorpdfstring{$\mathbb{P}^2$}{P2}}\label{sec:P2}

In this section, we apply the prescription of Section~\ref{sec:summary} to $\IP^2$, where every contributing flux has a simple pole,
and the residues are given in closed form (Subsection~\ref{sec:P2closed}). For odd $c_1$ the residue sum reproduces the
Poincar\'e polynomials of the moduli spaces, independently of the $\Omega$-background, as shown in~\cite[Section~6]{Khlaif:2026rnb}
(see~\cite[Table~2]{Khlaif:2026rnb}); we do not repeat this analysis here. For even $c_1$ (Subsection~\ref{sec:even}) the residue sum depends on the $\Omega$-background, and we show that adding
the zero-flux term~\eqref{B2} removes this dependence and yields Yoshioka's rational invariants. The comparison of the residues of
individual fluxes with the torus-fixed sheaves tabulated in~\cite{vanBree2023} is presented in Appendix~\ref{app:P2fixed}.

\subsection{Orbit sums and the closed formula}\label{sec:P2closed}

On $\IP^2$, the orbit sums of Subsection~\ref{sec:s7} simplify. The abstruse duality~\cite[Equation~(4.39)]{Khlaif:2026rnb} implies that flipping
the sign of one component flips the sign of the residue~\cite[Equation~(6.27)]{Khlaif:2026rnb}. Combined with the sign $\sgn(|\eta\vec\sfp|)$, the 8
terms of an orbit then add up to $4$, $2$ or $0$ times $-\Res_{X=1}Z_{\rm full}|_{\vec\sfp}$, according to whether $\vec\sfp$ satisfies the
strict triangle inequalities $\sfp_k<\sfp_i+\sfp_j$, saturates one of them, or violates one of them. For $\chi\ge4$, this simplification
survives only for some fluxes with a simple pole~\cite[Subsection~7.3]{Khlaif:2026rnb}. On $\IP^2$,~\eqref{general} therefore becomes
\begin{equation}\label{final}
\mathcal Z_{c_1}[\IP^2]=-\frac{1}{1-y}\sum_{\vec\sfp\in\IZ^3_{>0}}\Theta_{c_1}(\vec\sfp)\,
\Res_{X=1}Z^{U(2)}_{\rm full}[\IP^2]\big|_{\vec\sfp}\ +\ \delta_{c_1\equiv0}\,B~,
\end{equation}
where~\cite[Equation~(6.31)]{Khlaif:2026rnb} $\Theta=1$ for strictly stable fluxes with $|\vec\sfp|\equiv c_1$ mod 2, $\tfrac12$ for strictly
semistable ones, and $0$ otherwise, and $B\equiv B_{\IP^2}$ is the zero-flux term~\eqref{B2}. Since the pole is simple, the residue
factorizes:
\begin{equation}\label{closed}
\begin{split}
-\frac{\Res_{X=1}Z^{U(2)}_{\rm full}[\IP^2]\big|_{\vec\sfp}}{1-y}=\;&\frac{\sfq^{c_2(\vec\sfp)}}{(1-y)^3}
\prod_{\substack{M\in A(\vec\sfp)\cup A(-\vec\sfp)\\ M\neq1}}\frac{1-M}{1-yM}\\
&\times\prod_{\ell=1}^3\frac{\mathsf Z_\ell^2\,T^{\rm adj}_{\sfp_\ell,\sfp_{\ell+1}}(y_{1,\ell},y_{2,\ell})\,
H_\ell\big(y_{1,\ell}^{\sfp_\ell}y_{2,\ell}^{-\sfp_{\ell+1}}\big)}
{(y_{1,\ell}y_{2,\ell})^{\sfp_\ell\sfp_{\ell+1}}\big(y_{1,\ell}^{-\sfp_\ell}y_{2,\ell}^{-\sfp_{\ell+1}}-y_{1,\ell}^{\sfp_\ell}y_{2,\ell}^{\sfp_{\ell+1}}\big)}~,
\end{split}
\end{equation}
with $c_2(\vec\sfp)=\tfrac14c_1^2+\tfrac12\sum_\ell\sfp_\ell\sfp_{\ell+1}-\tfrac14\sum_\ell\sfp_\ell^2$. This is~\cite[Equation~(6.32)]{Khlaif:2026rnb}, where
$P_{\rm W}P_{\rm adj}$ of~\cite[Equation~(6.34)]{Khlaif:2026rnb} is the first product times $(1-y)^{-2}$. In the unrefined limit, it reduces to
$\bar\eta^{-6}\sum_{\vec\sfp}\Theta_{c_1}(\vec\sfp)\sfq^{c_2(\vec\sfp)}$~\cite[Equation~(6.37)]{Khlaif:2026rnb}. For $\vec\sfp=(1,1,1)$, the nine monomials
$M\neq1$ are exactly the tangent weights $\{y_{1,\ell},y_{2,\ell},y_{1,\ell}y_{2,\ell}\}_{\ell=1,2,3}$. At leading order, they cancel against $T^{\rm adj}_{1,1}$, leaving $\sfq\,(1-y)^3/(1-y)^3=\sfq$, the contribution of the exceptional bundle $T_{\IP^2}(-1)$.

\subsection{Even \texorpdfstring{$c_1$}{c1}}\label{sec:even}
\paragraph{Residue sum.} For $c_1=0$, both strictly stable ($\Theta=1$) and strictly semistable ($\Theta=\frac12$) fluxes contribute
to~\eqref{final}. For a semistable flux $\sfp_k=\sfp_i+\sfp_j$ one has $c_2=\sfp_i\sfp_j$. Up to permutations, the fluxes with
$c_2\le6$ are
\begin{equation}
\begin{split}
&\text{stable:}\quad \underbrace{(2,2,2)}_{c_2=3}~,\ \underbrace{(2,3,3)}_{5}~;\\
&\text{semistable:}\quad \underbrace{(1,1,2)}_{1}~,\ \underbrace{(1,2,3)}_{2}~,\ \underbrace{(1,3,4)}_{3}~,\
\underbrace{(1,4,5),(2,2,4)}_{4}~,\ \underbrace{(1,5,6)}_{5}~,\ \underbrace{(1,6,7),(2,3,5)}_{6}~.
\end{split}
\end{equation}
The fluxes $(0,k,k)$ have a vanishing entry, so their residue vanishes, and by Subsection~\ref{sec:JKonly} they have no mass-pole
contribution either. We denote by $L(\sfq,y;y_1,y_2)$ the residue sum, i.e., the first term of~\eqref{final}. As found
in~\cite[Equation~(6.44)]{Khlaif:2026rnb}, every coefficient $[\sfq^n]L$ with $n\ge1$ depends on $(y_1,y_2)$. In the non-equivariant limit
$y_1\to0$, $y_2\to0$ of~\cite{Khlaif:2026rnb}, which can be taken exactly term by term in~\eqref{closed}, $L$ reproduces~\cite[Table~3]{Khlaif:2026rnb} for
$n\le5$, and gives at the next order
\begin{equation}
\begin{split}
2[\sfq^6]L\big|_{y_1,y_2\to0}=\;&y^{-1}+3+8y+19y^2+42y^3+86y^4+163y^5+272y^6+420y^7+567y^8+686y^9\\
&+737y^{10}+724y^{11}+646y^{12}+516y^{13}+368y^{14}+232y^{15}\\
&+135y^{16}+70y^{17}+35y^{18}+15y^{19}+7y^{20}+2y^{21}+y^{22}~,
\end{split}
\end{equation}
for either order of limits, with unrefined limit $\frac{5755}2$. Adding $-\frac14\bar\eta^{-6}$ gives the rational invariant
$\frac{4509}2$ of~\cite[Equation~(6.19)]{Khlaif:2026rnb}. The individual semistable fluxes, however, give contributions which are neither
palindromic nor independent of the order of limits, consistently with the non-compactness of the moduli space for even $c_1$.

\label{sec:masspole}
\paragraph{Yoshioka's generating function.} Write Yoshioka's generating function for $c_1=0$~\cite{Yoshioka1995}, in the
form~\cite[Equation~(2.12)]{Bringmann:2010sd}, as $\sum_n p(\mathcal M^J_{\IP^2}(2,0,n),y)\,\sfq^n=R(\sfq,y)+M(\sfq,y)$. Here $R$ is the
generating series of rational refined VW invariants, the first term of~\cite[Equation~(6.13)]{Khlaif:2026rnb}, and $M$ is the multi-cover term
\begin{equation}\label{Mcorr}
M(\sfq,y)=\frac{1}{2y(1+y)}\prod_{d\ge1}\boldsymbol Z_{y^2}\big(\IP^2,y^{4d-2}\sfq^{2d}\big)~,\qquad
\boldsymbol Z_{y^2}(\IP^2,z)=\frac{1}{(1-z)(1-y^2z)(1-y^4z)}~.
\end{equation}
The coefficients of $R+M$ are palindromic polynomials with non-negative integer coefficients, of degree
$4n-3=\dim\mathcal M^J_{\IP^2}(2,0,n)$. Since the Chern vector $(2,0,n)$ is not primitive for $n$ even, they are the Poincar\'e polynomials of the
intersection cohomology of the moduli spaces of Gieseker semistable sheaves~\cite{Manschot:2016gsx}. For instance,
$[\sfq^2](R+M)=1+y+\dots+y^5$ is the Poincar\'e polynomial of $\mathcal M^J_{\IP^2}(2,0,2)\simeq\IP^5$~\cite{LePotier}, which is smooth,
so that its intersection and ordinary cohomologies agree.

As we shall see, supersymmetric localization computes the rational invariants $R$, and the multi-cover term $M$ has to be added
separately. This is in line with the known fact that, for $\mathcal N=4$ quiver quantum mechanics, the localization of the
refined index on the Coulomb branch computes rational invariants, from which the integer ones follow by the multi-cover
formula~\cite{Manschot:2010qz,Ohta:2014ria}.

\paragraph{The zero-flux term.} At zero flux, $\Delta_{0,\vec 0}=0$ and $X_\ell=X\equiv u$ in all patches. The one-loop factor
$Z_{\rm 1-loop}(u)|_{\vec\sfp=0}=(1-u)(1-u^{-1})/[(1-yu)(1-yu^{-1})]$ has a double zero at $u=1$, which is why $\vec\sfp=0$ does not
contribute to the residue sum, and simple poles at the mass-dependent  values $u=y^{\pm1}$. By~\eqref{B2},
\begin{equation}\label{Bterm}
B(\sfq,y;y_1,y_2)=-\frac{I(y)}{2y(1+y)}~,\qquad I(u)=\prod_{\ell=1}^3Z^{U(2)}_{\rm inst}[\IC^2_\ell](u)~.
\end{equation}
It is a rank 2 Nekrasov partition function at the special Cartan variable $u=y$, not a product of rank 1 partition functions. We
compute $I(y)$ from the Young-diagram sum, where a tangent weight $y^{\pm1}\times$(monomial equal to 1) simply gives the factor $1+y$
or $0$.

\paragraph{Results.} We find:
\begin{enumerate}
\item \emph{Exact equivariant identity.} At generic $\Omega$-background, before any limit,
\begin{equation}\label{LBR}
L(\sfq,y;y_1,y_2)+B(\sfq,y;y_1,y_2)=R(\sfq,y)~.
\end{equation}
\item \emph{Unrefined limit.} At $y=1$, $B(\sfq,1)=-\frac14\bar\eta^{-6}$ exactly. This is the constant term $-\frac14$
of~\cite[Equation~(6.18)]{Khlaif:2026rnb}, dressed by point-like instantons. At the refined level, $B$ is not proportional to $\bar\eta^{-6}$ or to
$(h_1^{\IP^2})^2$, which explains why such an ansatz failed in~\cite{Khlaif:2026rnb}.
\item \emph{Yoshioka's invariants.} Hence, $L+B+M=\sum_n p(\mathcal M^J_{\IP^2}(2,0,n),y)\,\sfq^n$:
\end{enumerate}

\begingroup
\renewcommand{\arraystretch}{1.4}
\begin{longtable}{c >{\raggedright\arraybackslash}p{0.76\textwidth} c}
\toprule
$n$ & $p(\mathcal M^J_{\IP^2}(2,0,n),y)=[\sfq^n]\,(L+B+M)$ & $y=1$\\
\midrule
\endhead
2 & $1+y+y^2+y^3+y^4+y^5$ & 6\\
3 & $1+2y+4y^2+6y^3+6y^4+6y^5+6y^6+4y^7+2y^8+y^9$ & 38\\
4 & $1+2y+6y^2+11y^3+19y^4+24y^5+27y^6+27y^7+24y^8+19y^9+11y^{10}+6y^{11}+2y^{12}+y^{13}$ & 180\\
5 & $1+2y+6y^2+13y^3+26y^4+45y^5+67y^6+85y^7+94y^8+94y^9+85y^{10}+67y^{11}+45y^{12}+26y^{13}+13y^{14}+6y^{15}+2y^{16}+y^{17}$ & 678\\
6 & $1+2y+6y^2+13y^3+29y^4+54y^5+98y^6+152y^7+216y^8+266y^9+293y^{10}+293y^{11}+266y^{12}+216y^{13}+152y^{14}+98y^{15}+54y^{16}+29y^{17}+13y^{18}+6y^{19}+2y^{20}+y^{21}$ & 2260\\
\bottomrule
\end{longtable}
\endgroup
The coefficients of $\sfq^0$ and $\sfq^1$ vanish: writing $R_n=[\sfq^n]R$, $R_0=-1/(2y(1+y))$ is canceled by $[\sfq^0]M$, and $R_1=0$. For odd $n$, $M$ does not
contribute and $R_n$ is itself a palindromic polynomial. For even $n$, $R_n$ is a rational function with denominator $2(1+y)$, e.g.\
$R_2=(y^2-y+1)(y^2+y+1)(2y^2+3y+2)/(2(1+y))$. The unrefined values reproduce~\cite[Equations~(6.14) and~(6.20)]{Khlaif:2026rnb}.

\paragraph{Refined class numbers.} In~\cite[Section~6.1]{Khlaif:2026rnb} it was observed that, in the unrefined limit, the sum over fluxes
$F_0+\frac12F_0'$ completed by the constant $-\frac14$ is the generating function $3H_0(\tau)$ of Hurwitz class numbers, and it was
conjectured that its refined counterpart is the function $3H_0^{\rm ref}(\tau,y)$, which coincides with $g_0(\tau,w)$
of~\cite{Bringmann:2010sd} up to a factor $y-1/y$, and which is related to $R$ by the point-like instanton contributions
$\prod_k(1-\sfq^k)^2(1-\sfq^k\tilde y^2)^2(1-\sfq^k/\tilde y^2)^2$ in the variable $\tilde y$ of~\cite{Beaujard:2020sgs}, $\tilde y^2=y$. The identity~\eqref{LBR} makes this precise: the refinement of
$F_0+\frac12F_0'$ is the equivariant residue sum $L$, and the refinement of the constant $-\frac14$ is the zero-flux term $B$, whose
leading term $-1/(2y(1+y))$ is the constant term of $3H_0^{\rm ref}$. Neither $L$ nor $B$ is separately independent of the
$\Omega$-background, but their sum is, and it equals $3H_0^{\rm ref}$ divided by the point-like instanton contributions. Thus
localization with the JK prescription derives the refined class-number generating function of~\cite{Khlaif:2026rnb}. We have verified~\eqref{LBR} exactly through $\sfq^3$ and numerically through $\sfq^6$; a proof of~\eqref{LBR} to all orders is left open.

\section{Rank 2 VW invariants on Hirzebruch surfaces}\label{sec:Fn}

In this section we treat the Hirzebruch surfaces $\IF_0$ and $\IF_1$, with $\chi=4$. Poles of order 2 now occur, and the
reflections within an orbit no longer contribute equally. We work at two polarizations: that of~\cite{Khlaif:2026rnb}, and the canonical
polarization $J=c_1(S)$, used in~\cite{Bonelli:2020xps}, which lies on walls across which the invariants do not jump. For each surface,
we compare the residue sums with the refined wall-crossing formula, with the results of~\cite{Beaujard:2020sgs,Khlaif:2026rnb}, and with Kool's
counts, and we add the zero-flux term for $c_1=0$. The torus-fixed points at $c_2=2$ are reconstructed from the flux orbits in
Appendix~\ref{app:Fnfixed}, and compared with~\cite{vanBree2023} where available; on $\IF_1$ they include a non-isolated family.

\subsection{Setup}\label{sec:Fnsetup}

\paragraph{Toric data.} We recall the data of~\cite[Section~7]{Khlaif:2026rnb}. The Hirzebruch surface $\IF_n$ is a $\IP^1$-bundle over $\IP^1$, with
fiber $F$ and base $C$, $C^2=-n$, $F^2=0$, $C\cdot F=1$, and $K=-2C-(n+2)F$. With $C_+=C+nF$, the toric data are
\begingroup
\renewcommand{\arraystretch}{1.3}
\begin{longtable}{c c c c c}
\toprule
$\ell$ & $v_\ell$ & $D_\ell$ & $h_\ell$ & $(y_{1,\ell},y_{2,\ell})$\\
\midrule
\endhead
1 & $(1,0)$ & $F$ & $0$ & $(y_1,\,y_2)$\\
2 & $(0,1)$ & $C$ & $n$ & $(y_1^ny_2,\,y_1^{-1})$\\
3 & $(-1,n)$ & $F$ & $0$ & $(y_1^{-1},\,y_1^{-n}y_2^{-1})$\\
4 & $(0,-1)$ & $C_+$ & $-n$ & $(y_2^{-1},\,y_1)$\\
\bottomrule
\end{longtable}
\endgroup
(see~\cite[Figure~7]{Khlaif:2026rnb}). The first Chern class $c_1=f_3F+f_4C_+$ is fixed by $f_3\equiv r=\sfp_1-n\sfp_2+\sfp_3$ and
$f_4\equiv r'=\sfp_2+\sfp_4$ mod 2, with $c_1^2=2f_3f_4+nf_4^2$, $\Delta_{c_1,\vec\sfp}=-\frac14(2rr'+nr'^2)+\frac14c_1^2$ and
$c_2(\vec\sfp)=\Delta_{c_1,\vec\sfp}+\sum_\ell\sfp_\ell\sfp_{\ell+1}$~\cite[Equations~(7.53)--(7.57)]{Khlaif:2026rnb}. We label the classes by $(f_3,f_4)$. The
sign rule~\eqref{signrule} uses $\vec\beta=(\boldsymbol b,\boldsymbol a-n\boldsymbol b,\boldsymbol b,\boldsymbol a)$ for the polarization
$J=\boldsymbol bC+\boldsymbol aF$, so that $\vec\beta\cdot\vec\sfp=\boldsymbol b\,r+\boldsymbol a\,r'$. We use two polarizations:
$(\boldsymbol a,\boldsymbol b)=(\frac{11}{10},1)$, the polarization of~\cite{Khlaif:2026rnb}, and the canonical polarization $J=c_1(S)$, i.e.,
$(\boldsymbol a,\boldsymbol b)=(1,1)$ for $\IF_0$ and $(\frac32,1)$ for $\IF_1$.

\paragraph{Zero-slope sector.} With $U=X\,y_1^{\sfp_1}y_2^{\sfp_2}$, the four patch Cartan variables are
$U$, $Uy_1^{-r}$, $Uy_1^{-r-nr'}y_2^{-r'}$ and $Uy_2^{-r'}$, and $\Delta$ depends only on $(r,r')$. Hence,
$Z_{\rm full}(X;\vec\sfp)$ depends on $\vec\sfp$ only through $(r,r')$, up to the change of variable $X\to U$, in agreement
with~\eqref{lifts}. At $(\boldsymbol a,\boldsymbol b)=(\frac{11}{10},1)$, a flux with $\vec\beta\cdot\vec\sfp=0$ and $(r,r')\neq0$ has
$(r,r')=k(11,-10)$, hence $\Delta_{c_1,\vec\sfp}\ge30$. In the computed range, the zero-slope sector is therefore $r=r'=0$, i.e., the
zero-flux integrand, which occurs only for $c_1=(0,0)$. There, the zero-flux term~\eqref{B2} is
\begin{equation}\label{BFn}
B_{\IF_n}=-\frac{1}{2y(1+y)}\prod_{\ell=1}^4Z^{U(2)}_{\rm inst}[\IC^2_\ell](y)~.
\end{equation}
It has no free parameter, and its unrefined limit $-\frac14\bar\eta^{-8}$ is the constant term added by hand
in~\cite[Equations~(7.38) and~(7.49)]{Khlaif:2026rnb}. At $J=c_1(S)$, further zero-slope classes appear at low order, as already observed
in~\cite{Bonelli:2020xps}; we treat them below.

\paragraph{Orbit sums.} Unlike for $\IP^2$, the residues of the reflected fluxes $\eta\vec\sfp$ are not equal up to sign, and double
poles occur. We therefore evaluate the 16 terms of each orbit~\cite[Equation~(7.52)]{Khlaif:2026rnb} separately, by the Laurent expansion of
Subsection~\ref{sec:s6}, with the one-loop factor determined by the character $A(\vec\sfp)$ of~\eqref{oneloop}. An orbit
$\vec\sfp\in\IZ^4_{\ge0}$ is kept if one of its (semi)stable Klyachko fixed loci has $c_2\le c_2^{\rm max}$ (Subsection~\ref{sec:s7}). For the
fixed loci on $\IF_n$ classified in~\cite{Kool2015}, this is $c_2(\vec\sfp)$ for the loci where the four filtration
points are distinct or two opposite ones coincide, and $c_2(\vec\sfp)-\sfp_\ell\sfp_{\ell+1}$ when two adjacent points $P_\ell=P_{\ell+1}$
coincide.

\paragraph{Comparison with wall-crossing.} We also evaluate the refined wall-crossing formulae~\cite[Equations~(7.2)--(7.8)]{Khlaif:2026rnb}
independently, with $J=\boldsymbol bC+\boldsymbol aF$, i.e., $(m_1,m_2)=(\boldsymbol b,\boldsymbol a-n\boldsymbol b)$, and the sign of
$\theta_1$ fixed by the $\sfq^0$ term of~\cite[Equation~(7.12)]{Khlaif:2026rnb}. All our results satisfy
$[\sfq^n]\mathcal Z_{c_1}(y)=\tilde y^{\,4n-3-c_1^2}\,[\sfq^n]\,\mathfrak h_{2,c_1}(\tilde y)$ with $y=\tilde y^2$, where $\tilde y$ is the variable of~\cite{Beaujard:2020sgs}. The exponent is the
expected dimension, so $\mathfrak h$ is the centered version of $\mathcal Z$.

\paragraph{The canonical polarization.} If $J=c_1(S)$ and $J\cdot D=0$ for $D=D_{\vec\sfp}$, then $K\cdot D=0$. In the refined wall-crossing formula the
classes $\pm D$ of the wall $D^\perp$ then contribute $y^{K\cdot D}-y^{-K\cdot D}=0$. So, $J=c_1(S)$ can lie on a wall, but the
invariants are the same on both sides. In our range, this happens in two cases:
\begin{itemize}
\item $\IF_0$ with $c_1=(1,1)$, where $D=\pm(F-C)$, i.e., $(r,r')=\pm(1,-1)$ with $\Delta_{c_1,\vec\sfp}=1$;
\item $\IF_1$ with $c_1=(1,0)$, where $D=\pm(F-2C)$, i.e., $(r,r')=\pm(3,-2)$ with $\Delta_{c_1,\vec\sfp}=2$.
\end{itemize}
These are the first zero-slope classes with $D\neq0$ that we meet. The JK prescription of Subsection~\ref{sec:JK}, with an
auxiliary $\xi'$, treats them as follows.
\begin{itemize}
\item There are no mass poles. A mass pole needs a monomial of positive multiplicity in $A(\pm\vec\sfp)$, i.e., a section of
$\mathcal O(\pm D)$ or, by Serre duality, of $\mathcal O(K\mp D)$. The first is excluded by $J\cdot D=0$ with $J$ ample and $D\neq0$,
the second by $J\cdot K<0$. Indeed $A(\vec\sfp)=0$ for $(r,r')=(1,-1)$ on $\IF_0$, while for $(r,r')=(3,-2)$ on $\IF_1$
$A(\vec\sfp)=-y_1y_2(1+y_1+y_1^2)$, the character of $-H^1(\mathcal O(F-2C))$.
\item The residues at $X=1$ of $\vec\sfp$ and $-\vec\sfp$ cancel for either sign of $\xi'$. This is the rule $\sgn(0)=0$.
\end{itemize}
Element by element in each orbit, the residue sum at $J=c_1(S)$ is, therefore, the average of the two adjacent chambers. Since the
invariants are equal there, it is the VW invariant. We evaluate it at exactly $(\boldsymbol a,\boldsymbol b)=(1,1)$ and $(\frac32,1)$,
and in the chambers on either side. Kool's count of $\mu$-stable sheaves is not the VW invariant
at $J=c_1(S)$, since some fixed bundles are strictly $\mu$-semistable there. Counting the strictly semistable configurations with
weight $\frac12$ again gives the average of the two chambers.

\subsection{\texorpdfstring{$\mathbb{F}_0$}{F0}}\label{sec:F0}

\subsubsection{\texorpdfstring{$c_1=(0,1)$}{c1=(0,1)}}

The selected orbits through $\sfq^4$ are exactly the 24 fluxes listed in~\cite[Equation~(7.68)]{Khlaif:2026rnb}. The sum is independent of
$(y_1,y_2)$, as found in~\cite{Khlaif:2026rnb}. We obtain
\begingroup
\renewcommand{\arraystretch}{1.4}
\begin{longtable}{c >{\raggedright\arraybackslash}p{0.78\textwidth} c}
\toprule
$n$ & $[\sfq^n]\,\mathcal Z_{(0,1)}[\IF_0]$ & $y=1$\\
\midrule
\endhead
1 & $1+y$ & 2\\
2 & $1+3y+7y^2+7y^3+3y^4+y^5$ & 22\\
3 & $1+3y+10y^2+22y^3+37y^4+37y^5+22y^6+10y^7+3y^8+y^9$ & 146\\
4 & $1+3y+10y^2+26y^3+60y^4+110y^5+161y^6+161y^7+110y^8+60y^9+26y^{10}+10y^{11}+3y^{12}+y^{13}$ & 742\\
\bottomrule
\end{longtable}
\endgroup
This is~\cite[Equation~(7.69)]{Khlaif:2026rnb} in full. It agrees with $\mathfrak h^{\IF_0}_{2,(0,1)}$ of~\cite[Equation~(7.10)]{Khlaif:2026rnb}, with the wall-crossing formula, and, in the unrefined limit, with
Kool's Euler numbers~\cite[Equation~(7.33)]{Khlaif:2026rnb}. No wall separates $(\frac{11}{10},1)$ from $J=c_1(S)$ for this class through $\sfq^4$, and the
computation at $(\boldsymbol a,\boldsymbol b)=(1,1)$ gives the same table. By the symmetry of $\IF_0$, the same holds for
$c_1=(1,0)$.

\subsubsection{\texorpdfstring{$c_1=(1,1)$}{c1=(1,1)} at the canonical polarization}\label{sec:F0c11}

At $J=c_1(S)$ the selected orbits through $\sfq^4$ are the 36 orbits of the two adjacent chambers, 20 in each with 4 in
common. Within each orbit, the elements with $\vec\beta\cdot\vec\sfp=0$ drop out. The sum is independent of
$(y_1,y_2)$:
\begingroup
\renewcommand{\arraystretch}{1.4}
\begin{longtable}{c >{\raggedright\arraybackslash}p{0.78\textwidth} c}
\toprule
$n$ & $[\sfq^n]\,\mathcal Z_{(1,1)}[\IF_0]$ at $J=c_1(S)$ & $y=1$\\
\midrule
\endhead
1 & $0$ & 0\\
2 & $1+y+y^2+y^3$ & 4\\
3 & $1+3y+7y^2+9y^3+9y^4+7y^5+3y^6+y^7$ & 40\\
4 & $1+3y+10y^2+22y^3+40y^4+50y^5+50y^6+40y^7+22y^8+10y^9+3y^{10}+y^{11}$ & 252\\
\bottomrule
\end{longtable}
\endgroup
This is the same series as at $(\boldsymbol a,\boldsymbol b)=(\frac{11}{10},1)$ and $(\frac9{10},1)$, i.e.,~\cite[Equation~(7.72)]{Khlaif:2026rnb}, and it agrees
with $\mathfrak h^{\IF_0}_{2,(1,1)}$ of~\cite[Equation~(7.10)]{Khlaif:2026rnb} and~\cite{Beaujard:2020sgs}. It also agrees with the wall-crossing formula in both
adjacent chambers. The zero-slope classes $(r,r')=\pm(1,-1)$ contribute no mass-pole terms, since $A(\vec\sfp)=A(-\vec\sfp)=0$.
Kool's count of $\mu$-stable sheaves at $J=c_1(S)$ is $4\sfq^4+\dots$: every fixed bundle with $c_2\le3$ is strictly $\mu$-semistable
there. With weight $\frac12$ for the 8, 16 and 16 strictly semistable configurations at $c_2=2,3,4$, the count is
$4\sfq^2+40\sfq^3+252\sfq^4$. These are the Euler numbers~\cite[Equation~(7.34)]{Khlaif:2026rnb} of the two adjacent chambers.

\subsubsection{\texorpdfstring{$c_1=(0,0)$}{c1=(0,0)}}\label{sec:F0c00}

\paragraph{Residue sum.} The orbits selected through $\sfq^4$ are the strictly stable fluxes of~\cite[Equation~(7.76)]{Khlaif:2026rnb} and the
semistable ones $(1,1,1,1)$, $(1,2,1,2)$, $(2,1,2,1)$, $(1,3,1,3)$, $(3,1,3,1)$ of~\cite[Equation~(7.77)]{Khlaif:2026rnb}. At $\sfq^4$ they also
include $(1,4,1,4)$, $(4,1,4,1)$ and $(2,2,2,2)$. Only $(1,1,1,1)$ contributes at $\sfq^1$. Its contribution,
expanded at small $y_1$, reproduces both the $O(y_1^0)$ and the $O(y_1)$ terms of~\cite[Equation~(7.77)]{Khlaif:2026rnb} exactly. As found
in~\cite{Khlaif:2026rnb}, the residue sum $L_{\IF_0}$ depends on $(y_1,y_2)$ at every order $n\ge1$.

\paragraph{Results with the mass-pole term.} Adding the zero-flux term~\eqref{BFn} (with $n=0$), we find:
\begin{enumerate}
\item $L_{\IF_0}+B_{\IF_0}$ is independent of $(y_1,y_2)$ at every order through $\sfq^5$, at generic backgrounds. At
$\sfq^1$ it vanishes identically in $(y,y_1,y_2)$.
\item The refined rational invariants $R^{\IF_0}_n=[\sfq^n](L_{\IF_0}+B_{\IF_0})$ are
\begin{equation}
\begin{split}
R_0&=-\frac{1}{2y(1+y)}~,\quad R_1=0~,\quad R_2=\frac{(1+y^2)(2+5y+8y^2+5y^3+2y^4)}{2(1+y)}~,\\
R_3&=1+3y+8y^2+16y^3+20y^4+20y^5+16y^6+8y^7+3y^8+y^9~,\\
R_4&=\tfrac{1}{2(1+y)}\big(2+8y+26y^2+67y^3+150y^4+265y^5+374y^6+410y^7\\
&\qquad\qquad+374y^8+265y^9+150y^{10}+67y^{11}+26y^{12}+8y^{13}+2y^{14}\big)~,\\
R_5&=1+3y+10y^2+26y^3+62y^4+130y^5+234y^6+354y^7+428y^8+428y^9+\dots~,
\end{split}
\end{equation}
where $R_5$ is a palindromic polynomial of degree 17. Their unrefined limits are $-\tfrac14$, $0$, $11$, $96$,
$\tfrac{1097}2$, $2496$, the rational invariants of~\cite[Equation~(7.38)]{Khlaif:2026rnb}.
\item Adding the multi-cover term, with the same structure as~\eqref{Mcorr},
\begin{equation}\label{MFn}
M_{\IF_n}=\frac{1}{2y(1+y)}\prod_{d\ge1}\frac{1}{(1-z_d)(1-y^2z_d)^2(1-y^4z_d)}~,\qquad z_d=y^{4d-2}\sfq^{2d}~,
\end{equation}
gives integer polynomials that are symmetric under $y\mapsto1/y$:
\begingroup
\renewcommand{\arraystretch}{1.4}
\begin{longtable}{c >{\raggedright\arraybackslash}p{0.78\textwidth} c}
\toprule
$n$ & $[\sfq^n](L_{\IF_0}+B_{\IF_0}+M_{\IF_0})$ & $y=1$\\
\midrule
\endhead
2 & $1+2y+3y^2+3y^3+2y^4+y^5$ & 12\\
3 & $1+3y+8y^2+16y^3+20y^4+20y^5+16y^6+8y^7+3y^8+y^9$ & 96\\
4 & $1+3y+10y^2+24y^3+51y^4+83y^5+104y^6+104y^7+83y^8+51y^9+24y^{10}+10y^{11}+3y^{12}+y^{13}$ & 552\\
\bottomrule
\end{longtable}
\endgroup
They coincide with the refined wall-crossing invariants $\mathfrak h^{\IF_0}_{2,(0,0)}$ of~\cite[Equation~(7.10)]{Khlaif:2026rnb}. The $\sfq^2$ rational part
also reproduces the first term of~\cite[Equation~(7.12)]{Khlaif:2026rnb}.
\end{enumerate}

\paragraph{Torus-fixed points.} In Appendix~\ref{sec:F0fixed}, the torus-fixed points at $c_2=2$ for $c_1=(1,0)$ and $(1,1)$ are reconstructed from the flux orbits,
and compared with~\cite{vanBree2023}. For $c_1=(1,1)$ at $J=c_1(S)$, all fixed bundles at $c_2=2$ are
strictly $\mu$-semistable, and the residue gives each of them  weight~$\frac12$.

\subsection{\texorpdfstring{$\mathbb{F}_1$}{F1}}\label{sec:F1}

\paragraph{Odd classes.} For $c_1=(0,1),(1,0),(1,1)$ the residue sums are independent of $(y_1,y_2)$. They agree with
the wall-crossing formula through $\sfq^4$ (22, 23, and 12 orbits respectively), and they reproduce~\cite[Equations~(7.80),~(7.83),~(7.86)]{Khlaif:2026rnb}, and $\mathfrak h^{\IF_1}_{2,c_1}$ of~\cite[Equation~(7.13)]{Khlaif:2026rnb}:
\begingroup
\renewcommand{\arraystretch}{1.35}
\begin{longtable}{c c >{\raggedright\arraybackslash}p{0.68\textwidth} c}
\toprule
$c_1$ & $n$ & $[\sfq^n]\,\mathcal Z_{c_1}[\IF_1]$ & $y=1$\\
\midrule
\endhead
$(0,1)$ & 1 & $1$ & 1\\
 & 2 & $1+3y+5y^2+3y^3+y^4$ & 13\\
 & 3 & $1+3y+10y^2+19y^3+27y^4+19y^5+10y^6+3y^7+y^8$ & 93\\
 & 4 & $1+3y+10y^2+26y^3+56y^4+94y^5+116y^6+94y^7+56y^8+26y^9+10y^{10}+3y^{11}+y^{12}$ & 496\\
\midrule
$(1,0)$ & 1 & $1+y$ & 2\\
 & 2 & $1+3y+7y^2+7y^3+3y^4+y^5$ & 22\\
 & 3 & $1+3y+10y^2+22y^3+36y^4+36y^5+22y^6+10y^7+3y^8+y^9$ & 144\\
 & 4 & $1+3y+10y^2+26y^3+60y^4+109y^5+156y^6+156y^7+109y^8+60y^9+26y^{10}+10y^{11}+3y^{12}+y^{13}$ & 730\\
\midrule
$(1,1)$ & 2 & $1+y+y^2$ & 3\\
 & 3 & $1+3y+7y^2+9y^3+7y^4+3y^5+y^6$ & 31\\
 & 4 & $1+3y+10y^2+22y^3+40y^4+47y^5+40y^6+22y^7+10y^8+3y^9+y^{10}$ & 199\\
\bottomrule
\end{longtable}
\endgroup
The Euler numbers agree with Kool's counts~\cite[Equations~(7.43)--(7.46)]{Khlaif:2026rnb}. For $c_1=(0,1)$ at $\sfq^4$, the wall-crossing formula also gives
496 at $(\frac{11}{10},1)$, whereas the value 497 of~\cite[Equation~(7.14)]{Khlaif:2026rnb} refers to the canonical chamber,
like~\cite[Equation~(7.13)]{Khlaif:2026rnb}. As we now show, a wall separates the two polarizations at this order, a point which was not noticed
in~\cite{Khlaif:2026rnb}.

\paragraph{The canonical polarization.} At $J=c_1(S)$, i.e., $(\boldsymbol a,\boldsymbol b)=(\frac32,1)$, the residue sums are again
independent of $(y_1,y_2)$. For $c_1=(1,0)$ and $(1,1)$ they coincide with the table above through $\sfq^4$. For $c_1=(1,0)$
this needs the zero-slope classes $(r,r')=\pm(3,-2)$ from $\sfq^2$ on (35 orbits instead of 24 or 25 in the adjacent chambers).
For $c_1=(0,1)$ only the $\sfq^4$ coefficient changes:
\begin{equation}
\begin{split}
[\sfq^4]\,\mathcal Z_{(0,1)}[\IF_1]\big|_{J=c_1(S)}&=1+3y+10y^2+26y^3+56y^4+94y^5+117y^6\\
&\quad+94y^7+56y^8+26y^9+10y^{10}+3y^{11}+y^{12}~,
\end{split}
\end{equation}
with Euler number 497, as in~\cite[Equation~(7.14)]{Khlaif:2026rnb}. The wall is $D^\perp$ with $D=-4F+3C_+$, at $\boldsymbol a/\boldsymbol b=\frac43$. It has
$D^2=-15=c_1^2-4c_2$, so it appears first at $c_2=4$, and $K\cdot D=-1$, so the invariant jumps by one unit. All three classes agree
at $J=c_1(S)$ with $\mathfrak h^{\IF_1}_{2,c_1}$ of~\cite[Equation~(7.13)]{Khlaif:2026rnb}, and with the wall-crossing formula. Kool's count
gives $\sfq+13\sfq^2+93\sfq^3+497\sfq^4$ for $(0,1)$ and $3\sfq^2+31\sfq^3+199\sfq^4$ for $(1,1)$. For $(1,0)$ it gives
$2\sfq+19\sfq^2+116\sfq^3+558\sfq^4$ for the $\mu$-stable sheaves alone, and $2\sfq+22\sfq^2+144\sfq^3+730\sfq^4$ with weight $\frac12$
for the 6, 8 and 16 strictly semistable configurations at $c_2=2,3,4$.

\paragraph{Torus-fixed points.} In Appendix~\ref{sec:F1fixed}, the torus-fixed points at $c_2=2$ for the three odd classes at $J=c_1(S)$ are reconstructed from the flux
orbits. For $c_1=(1,0)$, i.e., $c_1=F$, the fixed locus is not isolated: it contains a $\IP^1$ of
bundles with four distinct filtration points, the first non-isolated fixed locus that we meet. The residue of the corresponding orbit
reproduces its $\chi_y$-genus contribution~\eqref{P1contr}.

\paragraph{$c_1=(0,0)$: equivariant dependence.} The orbits contributing at $\sfq^1$ are $(0,1,1,1)$, $(1,1,0,1)$,
$(1,1,2,1)$ and $(2,1,1,1)$, as in~\cite[Equation~(7.88)]{Khlaif:2026rnb}. Their sum $L_{\IF_1}$ reproduces exactly both equivariant expansions of the
$\sfq^1$ coefficient given in~\cite{Khlaif:2026rnb}:
\begin{itemize}
\item~\cite[Equation~(7.90)]{Khlaif:2026rnb}, at small $y_2$ with $y_1$ fixed, including the $O(y_2)$ term;
\item~\cite[Equation~(7.91)]{Khlaif:2026rnb}, at small $y_1$ with $y_2$ fixed, including the $y_2$-dependent $O(y_1^0)$ term $\frac{y_2(1-y)}{2(y-y_2)}$ and the $O(y_1)$ term.
\end{itemize}
In particular, the non-equivariant limit of $L_{\IF_1}$ depends on the order of limits.

\paragraph{$c_1=(0,0)$ with the mass-pole term.} Adding~\eqref{BFn}, the $\sfq^1$ coefficient of $L_{\IF_1}+B_{\IF_1}$
vanishes identically in $(y,y_1,y_2)$, and $L_{\IF_1}+B_{\IF_1}$ is independent of $(y_1,y_2)$ through $\sfq^5$. The
order-of-limits ambiguity of~\cite[Equations~(7.90)--(7.91)]{Khlaif:2026rnb} therefore disappears. We find
\begin{equation}
\begin{split}
R^{\IF_1}_0&=-\frac{1}{2y(1+y)}~,\qquad R^{\IF_1}_1=0~,\qquad R^{\IF_1}_2=R^{\IF_0}_2~,\\
R^{\IF_1}_3&=1+3y+8y^2+16y^3+21y^4+21y^5+16y^6+8y^7+3y^8+y^9~,\\
R^{\IF_1}_4&=\tfrac{1}{2(1+y)}\big(2+8y+26y^2+67y^3+150y^4+267y^5+386y^6+430y^7+386y^8+267y^9\\
&\qquad\qquad+150y^{10}+67y^{11}+26y^{12}+8y^{13}+2y^{14}\big)~,\\
R^{\IF_1}_5&=1+3y+10y^2+26y^3+62y^4+130y^5+236y^6+362y^7+449y^8+449y^9+\dots~,
\end{split}
\end{equation}
with $R^{\IF_1}_5$ palindromic of degree 17. Through $\sfq^4$, they coincide with the refined rational invariants given
by the wall-crossing formula. Their unrefined limits $-\tfrac14$, $0$, $11$, $98$, $\tfrac{1121}2$, $2558$ are exactly those
of~\cite[Equation~(7.49)]{Khlaif:2026rnb}, equivalently of the second line of~\cite[Equation~(7.14)]{Khlaif:2026rnb}. Adding the multi-cover term~\eqref{MFn} gives
\begin{align}
&(1+2y+3y^2+3y^3+2y^4+y^5)\,\sfq^2\notag\\
&+(1+3y+8y^2+16y^3+21y^4+21y^5+16y^6+8y^7+3y^8+y^9)\,\sfq^3\notag\\
&+(1+3y+10y^2+24y^3+51y^4+84y^5+109y^6+109y^7+84y^8+51y^9+24y^{10}\notag\\
&\qquad+10y^{11}+3y^{12}+y^{13})\,\sfq^4+\dots~,
\end{align}
which is $\mathfrak h^{\IF_1}_{2,(0,0)}$ of~\cite[Equation~(7.13)]{Khlaif:2026rnb}, with Euler numbers $12$, $98$, $564$, $2558$ as in the first line
of~\cite[Equation~(7.14)]{Khlaif:2026rnb}.

Thus, on both Hirzebruch surfaces, the zero-flux mass-pole residue, with the normalization fixed on $\IP^2$, removes all equivariant dependence for $c_1=(0,0)$. It reproduces the refined rational
VW invariants obtained by wall-crossing.

\section{Rank 2 VW invariants on the del Pezzo surface \texorpdfstring{${\rm dP}_2$}{dP2}}\label{sec:dP2}
In this section, we turn to $S = {\rm dP}_2$, with $\chi=5$, the first case with poles of order 3 and with contributions from flux vectors with two vanishing
entries. After the setup (Subsection~\ref{sec:dP2setup}), we give an explicit formula for Kool's count of torus-fixed loci, and list
the fixed loci, i.e., the flux orbits, that contribute to the first terms of the $\sfq$-expansion (Subsection~\ref{sec:dP2kool}). We
then compute the classes $H$, $H-C_2$, and $H-C_1-C_2$ in the blow-up chamber and at the canonical polarization, and relate the two by
wall-crossing (Subsection~\ref{sec:dP2odd}). Finally, we treat the classes $C_1$, $C_1+C_2$ and $0$, where the zero-flux term is again
needed for $c_1=0$ (Subsection~\ref{sec:dP2other}).

\subsection{Setup}\label{sec:dP2setup}
The del Pezzo surface $S$ is the blow-up of $\IP^2$ at two points, which we can assume to be fixed by the torus action. We denote by $H$ the pull-back of the
hyperplane class on $\IP^2$ via the blow-down map $\phi:S\rightarrow \IP^2$, and by $C_1,C_2$ the exceptional curves, with intersection form ${\rm diag}(1,-1,-1)$ in the basis $(H,C_1,C_2)$, and
$K=-3H+C_1+C_2$. The toric data are given in Table~\ref{tab:dP2data} and Figure~\ref{fig:dP2fan}. For the polarization
$J=aH-bC_1-cC_2$, the slopes are $\beta_\ell=D_\ell\cdot J$.
\begin{table}[ht]
\centering
\renewcommand{\arraystretch}{1.3}
\begin{tabular}{c c c c c c}
\toprule
$\ell$ & $v_\ell$ & $D_\ell$ & $h_\ell$ & $(y_{1,\ell},y_{2,\ell})$ & $\beta_\ell$\\
\midrule
1 & $(1,0)$ & $H-C_2$ & $0$ & $(y_1,\,y_2)$ & $a-c$\\
2 & $(0,1)$ & $H-C_1$ & $0$ & $(y_2,\,y_1^{-1})$ & $a-b$\\
3 & $(-1,0)$ & $C_1$ & $1$ & $(y_2/y_1,\,y_2^{-1})$ & $b$\\
4 & $(-1,-1)$ & $H-C_1-C_2$ & $1$ & $(y_1^{-1},\,y_1/y_2)$ & $a-b-c$\\
5 & $(0,-1)$ & $C_2$ & $1$ & $(y_2^{-1},\,y_1)$ & $c$\\
\bottomrule
\end{tabular}
\caption{Toric data of $S={\rm dP}_2$: rays, divisor classes, $h_\ell=-D_\ell^2$, patch characters obtained from~\eqref{patchrec}, and
slopes $\beta_\ell=D_\ell\cdot J$ for $J=aH-bC_1-cC_2$.}
\label{tab:dP2data}
\end{table}
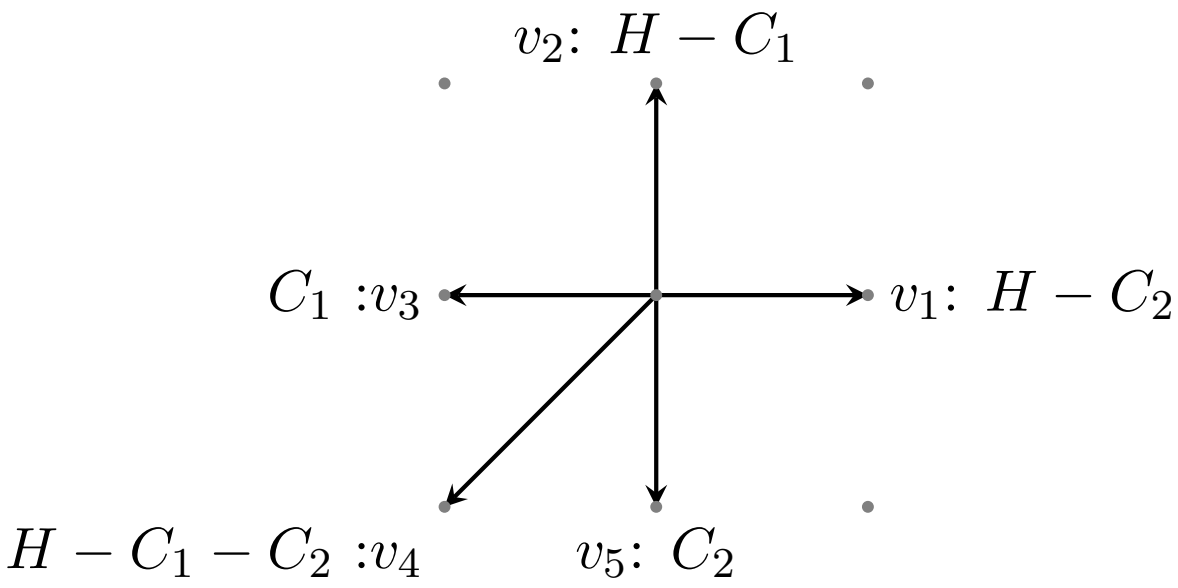
\begin{figure}[ht]
\centering
\begin{tikzpicture}[scale=1.4,>=stealth]
\draw[->,thick] (0,0)--(1,0) node[right]{$v_1$: $H-C_2$};
\draw[->,thick] (0,0)--(0,1) node[above]{$v_2$: $H-C_1$};
\draw[->,thick] (0,0)--(-1,0) node[left]{$C_1$ :$v_3$};
\draw[->,thick] (0,0)--(-1,-1) node[below left]{$H-C_1-C_2$ :$v_4$};
\draw[->,thick] (0,0)--(0,-1) node[below]{$v_5$: $C_2$};
\foreach \x in {-1,0,1} \foreach \y in {-1,0,1} \fill[gray] (\x,\y) circle (0.8pt);
\end{tikzpicture}
\caption{The fan of $S={\rm dP}_2$. The rays $v_1,v_2,v_4$ are those of $\IP^2$; the rays $v_3$ and $v_5$ correspond to the blow-ups of
the torus-fixed points $D_2\cap D_4$ and $D_4\cap D_1$ of $\IP^2$, with exceptional curves $C_1$ and $C_2$.}
\label{fig:dP2fan}
\end{figure}

We write $c_1=f_3D_3+f_4D_4+f_5D_5\in H^2(S,\IZ)$ with $f_i\in\{0,1\}$, where for a flux $\vec\sfp\in\IZ^5$
\begin{equation}
f_3\equiv\sfp_1+\sfp_3~,\qquad f_4\equiv\sfp_1+\sfp_2+\sfp_4~,\qquad f_5\equiv\sfp_2+\sfp_5\qquad\text{mod }2~,
\end{equation}
and $c_1^2=-f_3^2-f_4^2-f_5^2+2f_3f_4+2f_4f_5$. Up to the symmetry $C_1\leftrightarrow C_2$ there are six classes mod 2:
\begin{equation}
\begin{array}{c|cccccc}
c_1 & H & H-C_2 & H-C_1-C_2 & C_1 & C_1+C_2 & 0\\ \hline
(f_3,f_4,f_5) & (1,1,1) & (1,1,0) & (0,1,0) & (1,0,0) & (1,0,1) & (0,0,0)\\
c_1^2 & 1 & 0 & -1 & -1 & -2 & 0
\end{array}~.
\end{equation}
The canonical polarization $J=c_1(S)$ gives $\vec\beta=(2,2,1,1,1)$, and the blow-up chamber $J=H+\epsilon\,c_1(S)$, $0<\epsilon\ll1$,
gives $\vec\beta\simeq(1,1,0,1,0)$. For the classes $C_1+C_2$ and $0$, the polarization $H+\epsilon\,c_1(S)$ is symmetric under
$C_1\leftrightarrow C_2$, and lies on the wall $D^\perp$ with $D=C_1-C_2$, respectively $D=2(C_1-C_2)$, for which $D\equiv c_1$
mod 2. Since $K\cdot D=0$, the invariants do not jump across this wall, as for $J=c_1(S)$ on $\IF_0$. In the computations, we therefore
take $(a,b,c)=(1+3\epsilon,\epsilon+10^{-3},\epsilon-\frac1{1300})$ with $\epsilon=\frac1{97}$, slightly off the symmetric line; on the
wall itself, the strictly semistable groupings weighted by $\frac12$ give the same totals.

\subsection{Toric fixed points and contributing fluxes}\label{sec:dP2kool}

\paragraph{Kool's count.} As in Subsection~\ref{sec:s7}, a torus-fixed rank 2 vector bundle on a toric surface is described by its
Klyachko data: a jump $v_\ell\ge0$ for each ray and, if $v_\ell>0$, a point $P_\ell\in\IP^1$. The fixed loci are labeled by $\vec v$
and by a set partition $\mathcal P$ of ${\rm supp}(\vec v)=\{\ell:v_\ell>0\}$ into $|\mathcal P|\ge3$ groups of coinciding points. Each
fixed locus is a copy of $\mathcal M_{0,|\mathcal P|}$, with Euler number $(-1)^{|\mathcal P|-3}(|\mathcal P|-3)!$, i.e., $1,-1,2$ for
$|\mathcal P|=3,4,5$. Collecting~\eqref{c2kly} and~\eqref{klystab}, the generating function of Euler numbers of the moduli spaces of
$\mu$-semistable sheaves, with the conventions for even $c_1$ explained below, is
\begin{equation}\label{koolgen}
\bar\eta^{\,2\chi}\sum_{c_2}e\big(\mathcal M^J_S(2,c_1,c_2)\big)\,\sfq^{c_2}
=\sum_{\substack{\vec v\in\IZ^\chi_{\ge0}\\ D_{\vec v}\equiv c_1}}\ \sum_{\mathcal P}\ w_J(\vec v,\mathcal P)\,
(-1)^{|\mathcal P|-3}(|\mathcal P|-3)!\ \sfq^{c_2(\vec v,\mathcal P)}\ -\ \frac14\,\delta_{c_1\equiv0}~,
\end{equation}
where the second sum runs over the set partitions of ${\rm supp}(\vec v)$ with $|\mathcal P|\ge3$,
\begin{equation}\label{c2vP}
c_2(\vec v,\mathcal P)=\frac{c_1^2}4+\frac14\sum_{\ell=1}^\chi h_\ell v_\ell^2+\frac12\sum_{\ell=1}^\chi v_\ell v_{\ell+1}
-\sum_{\substack{\ell:\ \ell,\,\ell+1\text{ in the}\\ \text{same group of }\mathcal P}}v_\ell v_{\ell+1}~,
\end{equation}
and the weight
\begin{equation}
w_J(\vec v,\mathcal P)=\begin{cases}1&\text{if }2\sum_{\ell\in G}\beta_\ell v_\ell<\vec\beta\cdot\vec v\text{ for all }G\in\mathcal P~,\\
\frac12&\text{if }2\sum_{\ell\in G}\beta_\ell v_\ell\le\vec\beta\cdot\vec v\text{ for all }G\in\mathcal P\text{, with equality for some }G~,\\
0&\text{otherwise}~.\end{cases}
\end{equation}
Data with some $v_\ell=0$, including two adjacent ones, are allowed. For odd $c_1$ and generic $J$, there are no strictly semistable
groupings, and~\eqref{koolgen} is Kool's formula~\cite{Kool2015}, as written for $\IF_n$ in~\cite[Section~7]{Khlaif:2026rnb}. For $c_1\equiv0$, the
weight $\frac12$ and the constant $-\frac14$ make the l.h.s. equal to the generating function of rational invariants in the unrefined
limit, as on $\IP^2$ and $\IF_n$~\cite{Khlaif:2026rnb}. On $\IP^2$, where $|\mathcal P|=3$ necessarily,~\eqref{koolgen} reduces
to~\cite[Equation~(6.37)]{Khlaif:2026rnb}.

\paragraph{Leading fixed loci.} In the localization sum, the orbit of the flux $\vec\sfp=\vec v$ contributes from the lowest
$c_2(\vec v,\mathcal P)$ of its (semi)stable groupings on, and its leading coefficient accounts for these groupings. We denote a fixed
locus by $[\vec v]_{\mathcal P}$, listing only the groups of $\mathcal P$ with more than one element; e.g. $[(1,1,1,1,1)]_{23,15}$ has
$P_2=P_3$ and $P_1=P_5$, hence three distinct points. In the blow-up chamber, the fixed loci contributing at $\sfq^1$ are:
\begin{equation}\label{dP2q1}
\begin{array}{ll}
H: & [(1,1,0,1,0)]~,\\
H-C_2: & [(1,1,0,1,1)]_{15}~,\ [(1,1,0,1,1)]_{45}~,\\
H-C_1-C_2: & [(1,1,1,1,1)]_{23,15}~,\ [(1,1,1,1,1)]_{34,15}~,\\
& [(1,1,1,1,1)]_{23,45}~,\ [(1,1,1,1,1)]_{345}~,\\
C_1: & [(0,1,1,1,1)]_{34}~,\ [(0,1,1,1,1)]_{45}~,\ [(1,1,0,0,1)]~,\ [(1,1,0,2,1)]_{45}~,\\
C_1+C_2: & [(0,1,1,1,0)]~,\ [(0,1,1,1,2)]_{45}~,\ [(1,1,0,2,0)]~,\ [(1,1,0,2,2)]_{45}~,\\
& [(1,2,0,1,1)]_{15}~,\ [(1,2,0,1,1)]_{45}~,\\
0: & \tfrac12\big([(0,1,0,1,1)]+[(1,0,1,1,0)]+[(1,1,1,0,1)]_{15}\\
& \quad+[(1,1,1,0,1)]_{23}+[(1,1,1,2,1)]_{345}\big)~.
\end{array}
\end{equation}
All of them are isolated points, giving $1,2,4,4,6,\frac52$ at $\sfq^1$. For $H$, the single fixed point is the pull-back of
$T_{\IP^2}(-1)$, whose data are supported on the rays of $\IP^2$. For $C_1$, the bundle $[(1,1,0,0,1)]$ has two adjacent vanishing
jumps, so that its flux has a pole of order $d=1$ only. For $c_1=0$, all fixed loci at $\sfq^1$ are strictly semistable. At $\sfq^2$,
the fixed loci are
\begin{equation}\label{dP2q2}
\begin{array}{ll}
H: & [(1,1,0,1,2)]_{15}~,\ [(1,1,0,1,2)]_{45}~,\ [(1,1,2,1,0)]_{23}~,\ [(1,1,2,1,0)]_{34}~,\ \\
& [(1,2,0,2,1)]_{45}~,\ [(2,1,1,2,0)]_{34}~,\ [(2,2,1,1,1)]_{23,15}~,\\
H-C_2: & -[(1,1,0,1,1)]~,\ [(1,1,0,1,1)]_{25}~,\ [(1,1,2,1,1)]_{23,15}~,\ [(1,1,2,1,1)]_{34,15}~,\\
& [(1,1,2,1,1)]_{23,45}~,\ [(1,1,2,1,1)]_{345}~,\ [(1,2,0,2,0)]~,\ [(1,2,0,2,2)]_{45}~,\\
& [(2,1,1,2,1)]_{34,15}~,\ [(2,1,1,2,1)]_{345}~,\ [(2,2,1,1,0)]_{23}~,\ [(2,2,1,1,2)]_{23,15}~,
\end{array}
\end{equation}
with total Euler numbers $7$ and $10$. The locus $[(1,1,0,1,1)]$, with four distinct points, is a copy of $\mathcal M_{0,4}=\IP^1$ minus three
points, with Euler number $-1$: it is a positive-dimensional fixed locus, in agreement with the pole of order $d=2$ of the flux
$(1,1,0,1,1)$ (Subsection~\ref{sec:s5}). Its stable degenerations, in which two of the four points coincide, are the fixed points
$[(1,1,0,1,1)]_{15}$, $[(1,1,0,1,1)]_{45}$, $[(1,1,0,1,1)]_{25}$ at $\sfq^1$, $\sfq^1$ and $\sfq^2$. For the other classes, the orbits
contributing at $\sfq^2$, with their total weighted Euler numbers, are
\begin{equation}\label{dP2q2b}
\begin{array}{ll}
H-C_1-C_2: & (1,2,1,2,0)^2~,\ (1,2,1,2,2)^2~,\ (2,1,0,2,1)^2~,\ (2,1,2,2,1)^2~,\\
& (2,2,0,1,0)~,\ (2,2,0,1,2)~,\ (2,2,2,1,0)~,\ (2,2,2,1,2)~,\\
C_1: & (0,2,1,2,2)~,\ (1,0,2,1,0)~,\ (1,1,0,2,1)~,\ (1,1,2,0,1)~,\\
& (1,1,2,2,1)^2~,\ (1,2,0,1,2)^2~,\ (1,2,0,3,2)~,\ (2,1,1,1,1)^3~,\ (2,1,1,3,1)~,\\
C_1+C_2: & (0,1,1,1,2)~,\ (0,2,1,2,1)^2~,\ (0,2,1,2,3)~,\ (1,0,2,1,1)^2~,\ (1,1,0,0,2)~,\\
& (1,1,2,0,0)~,\ (1,1,2,0,2)~,
\ (1,2,0,3,1)~,\ (1,2,0,3,3)~,\\
&\ (1,3,0,2,2)~,\ (2,1,1,3,0)~,\ (2,1,1,3,2)~,\ (2,2,1,0,1)~,\ (2,3,1,1,2)~,\\
0: & (1,0,1,1,2)~,\ (1,1,1,0,1)~,\ (1,1,1,2,1)^3~,\ (1,2,1,1,0)~,\\
& (1,2,1,1,2)^{3/2}~,\ (1,2,1,3,2)^{1/2}~,\ (2,1,2,1,1)^{3/2}~,\ (2,1,2,3,1)^{1/2}~,
\end{array}
\end{equation}
where an exponent denotes the weighted Euler number when it differs from 1. They add up to $12$, $13$, $16$ and $10$. The orbits
$(1,1,1,1,1)$ for $H-C_1-C_2$, $(0,1,1,1,1)$ for $C_1$ and $(1,2,0,1,1)$ for $C_1+C_2$ also have fixed loci at $\sfq^2$, but with total
Euler number zero, e.g.\ $[(1,1,1,1,1)]$ ($-1$) and $[(1,1,1,1,1)]_{15}$ ($+1$). Through $\sfq^4$,~\eqref{koolgen} gives in the blow-up
chamber
\begin{equation}\label{dP2expected}
\begin{array}{ll}
c_1=H: & \sfq+7\sfq^2+19\sfq^3+30\sfq^4~,\\
c_1=H-C_2: & 2\sfq+10\sfq^2+20\sfq^3+34\sfq^4~,\\
c_1=H-C_1-C_2: & 4\sfq+12\sfq^2+20\sfq^3+48\sfq^4~,\\
c_1=C_1: & 4\sfq+13\sfq^2+25\sfq^3+40\sfq^4~,\\
c_1=C_1+C_2: & 6\sfq+16\sfq^2+28\sfq^3+44\sfq^4~,\\
c_1=0: & -\tfrac14+\tfrac52\sfq+10\sfq^2+22\sfq^3+\tfrac{71}2\sfq^4~.
\end{array}
\end{equation}
For $c_1=0$ the stable and strictly semistable groupings contribute $0,5,17,28$ and $5,10,10,15$ at $\sfq^1,\dots,\sfq^4$. Dividing
by $\bar\eta^{10}$, the Euler numbers are
\begin{equation}\label{dP2euler}
\begin{array}{ll}
H: & \sfq+17\sfq^2+154\sfq^3+1005\sfq^4+\dots~,\\
H-C_2: & 2\sfq+30\sfq^2+250\sfq^3+1544\sfq^4+\dots~,\\
H-C_1-C_2: & 4\sfq+52\sfq^2+400\sfq^3+2348\sfq^4+\dots~,\\
C_1: & 4\sfq+53\sfq^2+415\sfq^3+2455\sfq^4+\dots~,\\
C_1+C_2: & 6\sfq+76\sfq^2+578\sfq^3+3344\sfq^4+\dots~,\\
0: & -\tfrac14+0\,\sfq+\tfrac{75}4\sfq^2+202\sfq^3+1373\sfq^4+\dots~,
\end{array}
\end{equation}
which agree with the Euler numbers obtained from the blow-up formula in~\cite[Appendix~A.3]{Beaujard:2020sgs}. We note that data with two adjacent
vanishing jumps are essential for this agreement: they contribute $1,0,2,1$ for $C_1$ and $1,2,0,0$ for $C_1+C_2$ at
$\sfq^1,\dots,\sfq^4$.

\subsection{Classes \texorpdfstring{$H$, $H-C_2$, $H-C_1-C_2$}{H, H-C2, H-C1-C2}}\label{sec:dP2odd}

\paragraph{Blow-up chamber.} In the blow-up chamber, the orbits selected through $\sfq^2$ are those of the fixed loci
in~\eqref{dP2q1}--\eqref{dP2q2b}: 6, 7 and 9 orbits for $H$, $H-C_2$ and $H-C_1-C_2$ (16, 18 and 19 orbits through $\sfq^3$). The residue
sums are independent of $(y_1,y_2)$, and give
\begingroup
\renewcommand{\arraystretch}{1.35}
\begin{longtable}{c c >{\raggedright\arraybackslash}p{0.68\textwidth} c}
\toprule
$c_1$ & $n$ & $[\sfq^n]\,\mathcal Z_{c_1}[S]$, blow-up chamber & $y=1$\\
\midrule
\endhead
$H$ & 1 & $1$ & 1\\
    & 2 & $1+4y+7y^2+4y^3+y^4$ & 17\\
    & 3 & $1+4y+15y^2+33y^3+48y^4+33y^5+15y^6+4y^7+y^8$ & 154\\
\midrule
$H-C_2$ & 1 & $1+y$ & 2\\
        & 2 & $1+4y+10y^2+10y^3+4y^4+y^5$ & 30\\
        & 3 & $1+4y+15y^2+38y^3+67y^4+67y^5+38y^6+15y^7+4y^8+y^9$ & 250\\
\midrule
$H-C_1-C_2$ & 1 & $1+2y+y^2$ & 4\\
            & 2 & $1+4y+12y^2+18y^3+12y^4+4y^5+y^6$ & 52\\
            & 3 & $1+4y+15y^2+41y^3+84y^4+110y^5+84y^6+41y^7+15y^8+4y^9+y^{10}$ & 400\\
\bottomrule
\end{longtable}
\endgroup
Under $[\sfq^n]\mathcal Z(y)=\tilde y^{\,4n-3-c_1^2}[\sfq^n]\mathfrak h(\tilde y)$, these are the refined invariants $\mathfrak h_{2,H}$,
$\mathfrak h_{2,H-C_1}$ (equivalent to $H-C_2$ under $C_1\leftrightarrow C_2$) and $\mathfrak h_{2,H-C_1-C_2}$ obtained from the blow-up
formula~\cite[Appendix~A.3]{Beaujard:2020sgs}. Their Euler numbers are~\eqref{dP2euler}. At $\sfq^1$, the coefficients $1$, $1+y$ and
$(1+y)^2$ are the $\chi_y$-genera of the moduli spaces, of dimensions $0$, $1$ and $2$, whose fixed points are listed in~\eqref{dP2q1}.

\paragraph{Canonical polarization.} At $J=c_1(S)$ exactly, the flux $(0,1,1,0,1)$ of class $H-C_2$ is strictly semistable, since
$\vec\beta\cdot\vec\sfp=4=2\beta_2\sfp_2$, so $J=c_1(S)$ lies on a wall. We therefore perturb $J$ in two generic directions with
opposite signs, $(a,b,c)=(3,1,1)+O(10^{-2})$. Both give the same results through $\sfq^3$, independent of $(y_1,y_2)$, and we computed
the $\sfq^4$ terms on one side:
\begingroup
\renewcommand{\arraystretch}{1.35}
\begin{longtable}{c c >{\raggedright\arraybackslash}p{0.68\textwidth} c}
\toprule
$c_1$ & $n$ & $[\sfq^n]\,\mathcal Z_{c_1}[S]$, $J\simeq c_1(S)$ & $y=1$\\
\midrule
\endhead
$H$ & 1 & $1$ & 1\\
    & 2 & $1+4y+8y^2+4y^3+y^4$ & 18\\
    & 3 & $1+4y+15y^2+35y^3+54y^4+35y^5+15y^6+4y^7+y^8$ & 164\\
    & 4 & $1+4y+15y^2+45y^3+112y^4+215y^5+288y^6+215y^7+112y^8+45y^9+15y^{10}+4y^{11}+y^{12}$ & 1072\\
\midrule
$H-C_2$ & 1 & $1+y$ & 2\\
        & 2 & $1+4y+10y^2+10y^3+4y^4+y^5$ & 30\\
        & 3 & $1+4y+15y^2+38y^3+68y^4+68y^5+38y^6+15y^7+4y^8+y^9$ & 252\\
        & 4 & $1+4y+15y^2+45y^3+116y^4+237y^5+365y^6+365y^7+237y^8+116y^9+45y^{10}+15y^{11}+4y^{12}+y^{13}$ & 1566\\
\midrule
$H-C_1-C_2$ & 1 & $1+2y+y^2$ & 4\\
            & 2 & $1+4y+12y^2+20y^3+12y^4+4y^5+y^6$ & 54\\
            & 3 & $1+4y+15y^2+41y^3+88y^4+122y^5+88y^6+41y^7+15y^8+4y^9+y^{10}$ & 420\\
            & 4 & $1+4y+15y^2+45y^3+120y^4+268y^5+480y^6+615y^7+480y^8+268y^9+\dots$ (degree 14) & 2481\\
\bottomrule
\end{longtable}
\endgroup
Compared with the blow-up chamber, $[\sfq^2]$ changes by $y^2$ for $H$ and by $2y^3$ for $H-C_1-C_2$. Kool's count~\eqref{koolgen} at
this polarization gives the vector-bundle counts $1,8,19,32$; $2,10,22,36$; $4,14,20,51$, hence the Euler numbers
$e(\mathcal M)=1,18,164,1072$; $2,30,252,1566$; $4,54,420,2481$, in agreement with the table.

\paragraph{Wall-crossing.} The two chambers are related by the primitive wall-crossing formula of
G\"ottsche and Zagier~\cite{Gottsche:1996aoa} at rank 2, which is reproduced in~\cite[Equation~(7.5)]{Khlaif:2026rnb}:
\begin{equation}\label{wcdP2}
h^{J'}_{2,\mu}-h^{J}_{2,\mu}=\tfrac12\,h_1^2\sum_{D\in\mu+2H^2(S,\IZ)}\big[\sgn(D\cdot J')-\sgn(D\cdot J)\big]\,
\tilde y^{-D\cdot K}\,\sfq^{-D^2/4}~,\qquad h_1=\frac{\mathrm{i}}{\eta(\tau)^2\,\theta_1(\tau,2w)}~,
\end{equation}
where $\eta(\tau)=\sfq^{1/24}\bar\eta(\sfq)$ is the Dedekind eta function, with $\bar\eta$ as in~\eqref{etabar},
\begin{equation}
\theta_1(\tau,w)=\mathrm{i}\sum_{r\in\IZ+\frac12}(-1)^{r-\frac12}\sfq^{r^2/2}e^{2\pi\mathrm{i}rw}
\end{equation}
is the Jacobi theta function, $\tilde y=e^{2\pi\mathrm{i}w}$ is the variable of~\cite{Beaujard:2020sgs}, with $\tilde y^2=y$, and $h_1$ is the generating function of rank 1 invariants~\cite[Section~5]{Khlaif:2026rnb}. For
$H$ the first wall is $D=H-2C_1-2C_2$, with $-D^2/4=\frac74$. The jumps $\mathcal Z^{\rm can}-\mathcal Z^{\rm blow\text{-}up}$ come out as
\begin{equation}
\begin{split}
H:&\quad y^2\,\sfq^2+(2y^3+6y^4+2y^5)\,\sfq^3+(3y^4+14y^5+33y^6+14y^7+3y^8)\,\sfq^4~,\\
H-C_2:&\quad (y^4+y^5)\,\sfq^3+(2y^5+9y^6+9y^7+2y^8)\,\sfq^4~,\\
H-C_1-C_2:&\quad 2y^3\,\sfq^2+(4y^4+12y^5+4y^6)\,\sfq^3+(6y^5+29y^6+63y^7+29y^8+6y^9)\,\sfq^4~.
\end{split}
\end{equation}
They reproduce exactly the differences between our two tables at $\sfq^2$ and $\sfq^3$, for all three classes. At $\sfq^4$, beyond the range of our
blow-up chamber computation, adding them to the Euler numbers~\eqref{dP2euler} gives $1005+67$, $1544+22$, $2348+133$, the Euler
numbers of the canonical chamber found above.

\subsection{Classes \texorpdfstring{$C_1$, $C_1+C_2$ and $0$}{C1, C1+C2 and 0}}\label{sec:dP2other}

For these classes the canonical polarization and the blow-up chamber are not separated by a wall in the range computed, and Kool's
count gives the same results~\eqref{dP2expected} in both. In both chambers the residue sums for $C_1$ and $C_1+C_2$ are independent of
$(y_1,y_2)$. For $c_1=0$ the residue sum $L$ depends on $(y_1,y_2)$ at every order. Adding the zero-flux term~\eqref{B2},
$B_S=-\prod_{\ell=1}^5Z^{U(2)}_{\rm inst}[\IC^2_\ell](y)/(2y(1+y))$, removes this dependence, and its unrefined limit
$-\frac14\bar\eta^{-10}$ supplies the constant term of~\eqref{dP2euler}. The blow-up chamber and both sides of the canonical polarization
give identical results through $\sfq^3$:
\begingroup
\renewcommand{\arraystretch}{1.35}
\begin{longtable}{c c >{\raggedright\arraybackslash}p{0.68\textwidth} c}
\toprule
$c_1$ & $n$ & $[\sfq^n]\,\mathcal Z_{c_1}[S]$ & $y=1$\\
\midrule
\endhead
$C_1$ & 1 & $1+2y+y^2$ & 4\\
      & 2 & $1+4y+12y^2+19y^3+12y^4+4y^5+y^6$ & 53\\
      & 3 & $1+4y+15y^2+41y^3+87y^4+119y^5+87y^6+41y^7+15y^8+4y^9+y^{10}$ & 415\\
\midrule
$C_1+C_2$ & 1 & $1+2y+2y^2+y^3$ & 6\\
          & 2 & $1+4y+12y^2+21y^3+21y^4+12y^5+4y^6+y^7$ & 76\\
          & 3 & $1+4y+15y^2+41y^3+90y^4+138y^5+138y^6+90y^7+41y^8+15y^9+4y^{10}+y^{11}$ & 578\\
\midrule
$0$ ($L+B$) & 0 & $-\frac{1}{2y(1+y)}$ & $-\frac14$\\
          & 1 & $0$ & 0\\
          & 2 & $\frac{(1+y+y^2)(2+5y+11y^2+5y^3+2y^4)}{2(1+y)}$ & $\frac{75}4$\\
          & 3 & $1+4y+13y^2+32y^3+51y^4+51y^5+32y^6+13y^7+4y^8+y^9$ & 202\\
\bottomrule
\end{longtable}
\endgroup
For $C_1$ and $C_1+C_2$ these are the refined invariants $\mathfrak h_{2,C_1}$ and $\mathfrak h_{2,C_1+C_2}$
of~\cite[Appendix~A.3]{Beaujard:2020sgs}. For $c_1=0$, $R_2$ is the rational invariant
$(2+7\tilde y^2+18\tilde y^4+21\tilde y^6+18\tilde y^8+7\tilde y^{10}+2\tilde y^{12})/(2(\tilde y^5+\tilde y^7))$ in the variable $\tilde y$ of~\cite{Beaujard:2020sgs}, and $R_3$ is the $\sfq^3$ term of $\mathfrak h_{2,0}$,
$\tilde y^9+4\tilde y^7+13\tilde y^5+32\tilde y^3+51\tilde y+\dots$, where the dots are fixed by the symmetry $\tilde y\to1/\tilde y$. Adding the multi-cover term~\eqref{MFn} with
$(1-y^2z_d)^3$ for $b_2=3$ gives the integer invariant $1+3y+6y^2+6y^3+3y^4+y^5$ at $\sfq^2$, i.e., the $\sfq^2$ term
$\tilde y^5+3\tilde y^3+6\tilde y+\dots$ of $\mathfrak h_{2,0}$, with Euler number 20. Thus, for all six classes, the localization sums, with the zero-flux
term for $c_1=0$, reproduce the refined invariants of $S$ in both chambers.

\section{Rank 3 VW invariants on \texorpdfstring{$\IP^2$}{P2}}\label{sec:rank3}

In this section, we extend the analysis to rank 3, restricting to the projective plane $\IP^2$ for simplicity. We first recall Kool's toric formula for the Euler numbers and
Manschot's refined invariants, which provide the data to compare with (Subsection~\ref{sec:r3data}). We then apply the
Jeffrey--Kirwan prescription~\eqref{JKN} to $U(3)$, with a selection of flux orbits based on Kool's stability conditions, and show
that it reproduces the refined invariants for $c_1=1$ (Subsection~\ref{sec:r3loc}). For $c_1=0$, the localization sum must be completed
by the JK residues of the zero-flux integrand at all points of its mass lines (Subsection~\ref{sec:r3c0}). The Zamolodchikov-type recursion for the 5D $\mathcal N=1^*$ $U(3)$ instanton
partition function, which renders these computations tractable, is derived in Subsection~\ref{sec:BS}. The torus-fixed points are
reconstructed from the residues in Appendix~\ref{app:r3fixed}.

Throughout, $c_1=fH$. Since $E\mapsto E^\vee(1)$ maps $(3,1,c_2)$ to $(3,2,c_2+1)$, the cases
$c_1=1$ and $c_1=2$ are equivalent, and $c_1=0$ is the only other case.

\subsection{Toric counts and refined invariants}\label{sec:r3data}

\paragraph{Kool's formula.} In~\cite[Subsection~4.2]{Kool2015} a torus-equivariant reflexive sheaf of rank 3 is described by
three flags $p_i\subset q_i\subset\IC^3$, one per toric divisor, with jumps $v_i$ (line) and $w_i$ (plane). Kool lists fifteen
incidence spaces of such flags, associated to six different 
sets $\mathcal C_1,\dots,\mathcal C_6$ of vectors $(v,w)\in\IZ^6_{\ge0}$ with prescribed strict inequalities, along with the congruence condition $3\,|\,{-f}+|v|+2|w|$ with $f:=c_1(E)$, and obtains
\begin{multline}\label{kool3}
\sfq^{-f^2/2}\prod_{k\ge1}(1-\sfq^k)^9\sum_{c_2}e\big(\mathcal M^{J,\mu{\rm s}}_{\IP^2}(3,f,c_2)\big)\,\sfq^{c_2}\\
=\Big(-\!\!\sum_{\mathcal C_1}+\sum_{\mathcal C_2}+\sum_{\mathcal C_3}\Big)\sfq^{Q_1}+6\sum_{\mathcal C_4}\sfq^{Q_1-v_1w_3}
+3\sum_{\mathcal C_5}\sfq^{Q_1}+3\sum_{\mathcal C_6}\sfq^{Q_1}~,
\end{multline}
with $Q_1=-\frac1{18}\big[(f+2|v|+|w|)^2+(f-|v|+|w|)^2+(f-|v|-2|w|)^2\big]+\sum_{i<j}(v_i+w_i)(v_j+w_j)$, so that
$c_2=Q_1+f^2/2$. Here $\mathcal M^{J,\mu{\rm s}}_{\IP^2}(3,f,c_2)$ is the moduli space of $\mu$-stable torsion-free sheaves; for $f=\pm H$ it coincides
with the Gieseker moduli space $\mathcal M^J_{\IP^2}(3,f,c_2)$.

\paragraph{The fifteen incidence types.} The flag on ray $i$ consists of a point $p_i\in\IP^2$ (the line in $\IC^3$, jump $v_i$)
and a line $q_i\subset\IP^2$ (the plane, jump $w_i$), with $p_i\in q_i$. A torus-fixed locus of $\mu$-stable reflexive sheaves
with data $(v,w)$ is the space of such configurations, of a given incidence type, modulo $SL(3,\IC)$. Kool's fifteen types,
drawn as pictures in~\cite[Subsection~4.2]{Kool2015}, are listed in Table~\ref{tab:kooltypes}.
\begin{table}[ht]
\centering
\small
\renewcommand{\arraystretch}{1.25}
\begin{tabular}{c c l >{\raggedright\arraybackslash}p{6.6cm} r l}
\toprule
type & set & data & configuration of the $p_i\in q_i$ in $\IP^2$ & $e$ & $c_2-\frac{f^2}2$\\
\midrule
1 & $\mathcal C_1$ & all $>0$ & $q_1,q_2,q_3$ in general position; no $p_i$ at a vertex; $p_1,p_2,p_3$ not collinear & $-1$ & $Q_1$\\
2 & $\mathcal C_2$ & all $>0$ & as type 1, but $p_1,p_2,p_3$ collinear & $1$ & $Q_1$\\
3 & $\mathcal C_3$ & all $>0$ & $q_1,q_2,q_3$ concurrent; no $p_i$ at the common point; $p_1,p_2,p_3$ not collinear & $1$ & $Q_1$\\
4--9 & $\mathcal C_4$ & all $>0$ & $q_1,q_2,q_3$ in general position; $p_i$ at the vertex $q_i\cap q_k$, for one of the six ordered pairs
$(i,k)$; the other two points generic on their lines & $1$ & $Q_1-v_iw_k$\\
10--12 & $\mathcal C_5$ & $v_i=0$ & no point on ray $i$; $q_1,q_2,q_3$ in general position; $p_j,p_k$ generic on $q_j,q_k$ & $1$ & $Q_1$\\
13--15 & $\mathcal C_6$ & $w_i=0$ & no line on ray $i$; $p_i$ off $q_j\cup q_k$; $p_j,p_k$ generic on $q_j,q_k$; $p_1,p_2,p_3$ not collinear & $1$ & $Q_1$\\
\bottomrule
\end{tabular}
\caption{Kool's incidence types for rank 3 on $\IP^2$~\cite[Subsection~4.2]{Kool2015}, with $\{i,j,k\}=\{1,2,3\}$. ``Set'' is the
set of data $(v,w)$, with its strict $\mu$-stability inequalities, on which the type occurs; $\mathcal C_4$ is written for
$(i,k)=(1,3)$, and $\mathcal C_5,\mathcal C_6$ for $i=1$, as the inequalities of $\mathcal C_1$ evaluated at $v_1=0$, respectively
$w_1=0$. $e$ is the Euler characteristic of the configuration space modulo $SL(3,\IC)$: a point, except for type 1. The
last column is the second Chern class of the fixed reflexive sheaf; the incidence $p_i\in q_k$ of types 4--9 lowers it by the product
$v_iw_k$.}
\label{tab:kooltypes}
\end{table}
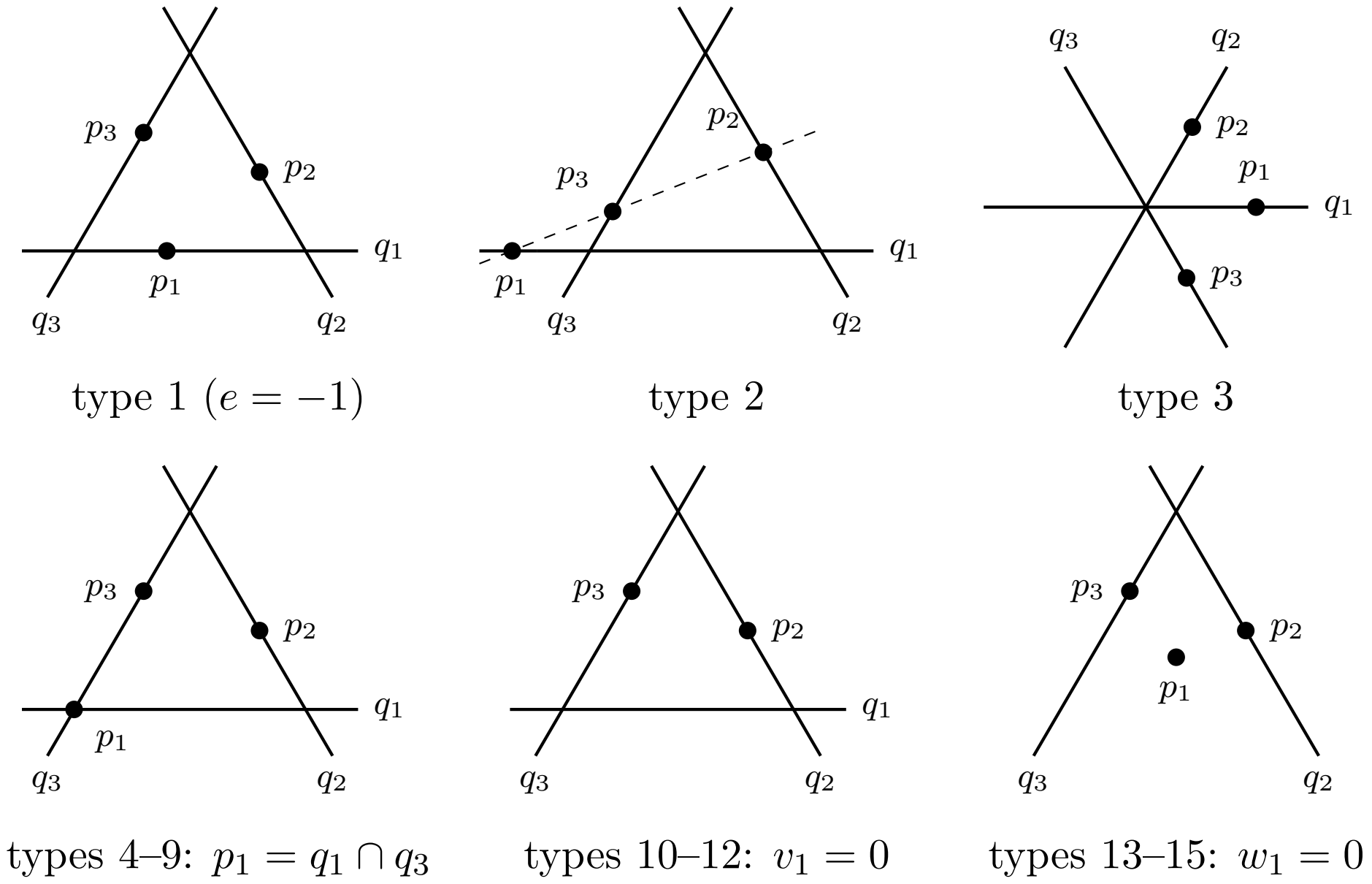
\begin{figure}[ht]
\centering
\tikzset{ln/.style={thick},pt/.style={circle,fill,inner sep=1.6pt},lab/.style={font=\footnotesize}}
\newcommand{\tri}{%
  \draw[ln] (-0.45,0)--(2.45,0) node[lab,right]{$q_1$};
  \draw[ln] (0.77,2.1)--(2.23,-0.4) node[lab,below]{$q_2$};
  \draw[ln] (1.23,2.1)--(-0.23,-0.4) node[lab,below]{$q_3$};}
\begin{tabular}{ccc}
\begin{tikzpicture}[scale=1.05]\tri
  \node[pt,label={[lab]below:$p_1$}] at (0.8,0){};
  \node[pt,label={[lab]right:$p_2$}] at (1.6,0.68){};
  \node[pt,label={[lab]left:$p_3$}] at (0.6,1.02){};
\end{tikzpicture}&
\begin{tikzpicture}[scale=1.05]\tri
  \draw[ln] (-0.95,0)--(-0.45,0);
  \draw[dashed] (-0.95,-0.11)--(2.0,1.05);
  \node[pt,label={[lab]below:$p_1$}] at (-0.667,0){};
  \node[pt,label={[lab]above left:$p_2$}] at (1.5,0.85){};
  \node[pt,label={[lab]above left:$p_3$}] at (0.2,0.34){};
\end{tikzpicture}&
\begin{tikzpicture}[scale=1.05]
  \draw[ln] (-0.4,0.8)--(2.4,0.8) node[lab,right]{$q_1$};
  \draw[ln] (0.3,-0.41)--(1.7,2.01) node[lab,above]{$q_2$};
  \draw[ln] (1.7,-0.41)--(0.3,2.01) node[lab,above]{$q_3$};
  \node[pt,label={[lab]above:$p_1$}] at (1.95,0.8){};
  \node[pt,label={[lab]right:$p_2$}] at (1.4,1.49){};
  \node[pt,label={[lab]right:$p_3$}] at (1.35,0.19){};
\end{tikzpicture}\\[2pt]
type 1 ($e=-1$) & type 2 & type 3\\[10pt]
\begin{tikzpicture}[scale=1.05]\tri
  \node[pt,label={[lab]below right:$p_1$}] at (0,0){};
  \node[pt,label={[lab]right:$p_2$}] at (1.6,0.68){};
  \node[pt,label={[lab]left:$p_3$}] at (0.6,1.02){};
\end{tikzpicture}&
\begin{tikzpicture}[scale=1.05]\tri
  \node[pt,label={[lab]right:$p_2$}] at (1.6,0.68){};
  \node[pt,label={[lab]left:$p_3$}] at (0.6,1.02){};
\end{tikzpicture}&
\begin{tikzpicture}[scale=1.05]
  \draw[ln] (0.77,2.1)--(2.23,-0.4) node[lab,below]{$q_2$};
  \draw[ln] (1.23,2.1)--(-0.23,-0.4) node[lab,below]{$q_3$};
  \node[pt,label={[lab]below:$p_1$}] at (1.0,0.45){};
  \node[pt,label={[lab]right:$p_2$}] at (1.6,0.68){};
  \node[pt,label={[lab]left:$p_3$}] at (0.6,1.02){};
\end{tikzpicture}\\[2pt]
types 4--9: $p_1=q_1\cap q_3$ & types 10--12: $v_1=0$ & types 13--15: $w_1=0$
\end{tabular}
\caption{The six kinds of incidence configurations of Table~\ref{tab:kooltypes}, after~\cite[Subsection~4.2]{Kool2015}. The flag on
ray $i$ is a point $p_i$ on a line $q_i$ of $\IP^2$. Type~1 is a one-parameter family; in type~2 the points are collinear (dashed);
in type~3, the lines are concurrent. Types 4--9 are drawn for $(i,k)=(1,3)$, types 10--12 and 13--15 for $i=1$; the others follow by
permuting the rays.}
\label{fig:kooltypes}
\end{figure}
Figure~\ref{fig:kooltypes} depicts them. All types except type 1 are isolated points. Type 1 is a one-dimensional family, isomorphic to $\IP^1$ minus three points:
three lines and three points on them carry three parameters beyond the six that fix the lines, and the stabilizer of the
triangle in $SL(3,\IC)$ is a two-dimensional torus. Its three missing points are degenerations into other types, such as
type 2, when the points become collinear. Its Euler characteristic is therefore $2-3=-1$, which is the weight of $\mathcal C_1$
in~\eqref{kool3}. These one-parameter families are non-isolated torus-fixed loci of the moduli space; as discussed in
Appendix~\ref{app:r3fixed}, they first contribute at $c_2=4$. In~\eqref{kool3}, the sets enter with the multiplicities of their labelings: $\mathcal C_4$ with 6,
$\mathcal C_5$ and $\mathcal C_6$ with 3. Under $v_i\leftrightarrow w_i$ and $f\to-f$, i.e., $F\mapsto F^\vee$, points and lines are
exchanged: types 2 and 3, and the sets 10--12 and 13--15, are swapped, while types 1 and 4--9 are mapped to themselves.
Evaluating~\eqref{kool3} reproduces all expansions printed in~\cite{Kool2015}, and gives through $\sfq^{10}$:
\begin{align}
\sum_{c_2}e(\mathcal M^J_{\IP^2}(3,\pm1,c_2))\sfq^{c_2}&=3\sfq^2+42\sfq^3+333\sfq^4+1968\sfq^5+9609\sfq^6+40881\sfq^7\nonumber\\
&\quad+156486\sfq^8+550392\sfq^9+1805283\sfq^{10}+\dots~,\\
\sum_{c_2}e(\mathcal M^{J,\mu{\rm s}}_{\IP^2}(3,0,c_2))\sfq^{c_2}&=-\sfq^3-9\sfq^4-60\sfq^5-309\sfq^6-1362\sfq^7\nonumber\\
&\quad-5322\sfq^8-18957\sfq^9-62574\sfq^{10}+\dots~.
\end{align}
The reflexive parts (r.h.s. of~\eqref{kool3}) are $3,15,36,69,114,165,246,303,432$ for $c_2=2,\dots,10$ ($f=1$) and
$-1,0,-6,0,-3,-12,6,12$ for $c_2=3,\dots,10$ ($f=0$). Listing, for each $(v,w)$, the labeled incidence types
(types 1--3 from $\mathcal C_{1,2,3}$, the six labelings of $\mathcal C_4$, the three of $\mathcal C_5$ and of $\mathcal C_6$) and
weighting them by $-1$ (type 1) or $+1$ (all others) reproduces the $f=1$ reflexive part; we use this per-orbit list below.

\paragraph{Refined invariants.} The refined rank 3 invariants of $\IP^2$ were computed for
$c_1=-H$ in~\cite{Manschot:2010nc} and for $c_1=0$ in~\cite{Manschot:2011ym}, from those of $\IF_1$ by wall-crossing and the
blow-up formula; Table~1 of each of these two papers lists the Betti numbers for $c_2\le6$. The authors of~\cite[Appendix~A.2]{Beaujard:2020sgs} rewrote these results in terms of 
the generalized Appell functions $\Psi^{a,b}_{N_1,\dots,N_\ell}$ of~\cite{Manschot:2014cca}, the 
generating series of stack invariants $H_N=\eta^{2N-3}/[\theta_1(2Nw)\prod_{k<N}\theta_1(2kw)^2]$ of $\IF_1$ on the boundary of the K\"ahler cone~\cite{Mozgovoy:2013zqx}, and in terms of the
blow-up factor $B_{3,0}$. Explicitly,
\begin{align}
h_{3,1}&=\frac{(\Psi^{-1,1}_{1,2}+\Psi^{-1,1}_{2,1})H_1H_2+\Psi^{-1,1}_{1,1,1}H_1^3}{B_{3,0}}~,&
\tilde h_{3,1}&=\sfq^{17/24}(\tilde y-\tilde y^{-1})\,h_{3,1}~,\\
h_{3,0}&=\frac{H_3+(\Psi^{0,0}_{1,2}+\Psi^{0,0}_{2,1})H_1H_2+\Psi^{0,0}_{1,1,1}H_1^3}{B_{3,0}}-h_{2,0}h_1-\tfrac16h_1^3~,&&\\
\tilde h_{3,0}&=\sfq^{3/8}(\tilde y-\tilde y^{-1})\big(h_{3,0}-\tfrac13h_1(3\tau,3w)\big)~.&&
\end{align}
Evaluating these expressions reproduces the
rank 2 series of~\cite{Beaujard:2020sgs} and all printed rank 3 coefficients in~\cite[Equation~(A.40)]{Beaujard:2020sgs}, and extends them to $\sfq^{10}$ for
$c_1=1$ and $\sfq^7$ for $c_1=0$. In terms of the variable $y=\tilde y^2$ used in the rest of this paper,
$\tilde y^{\,d}\,[\sfq^n]\tilde h_{3,1}$, with $d=\dim\mathcal M^J_{\IP^2}(3,1,n)=6n-10$, is the Poincar\'e polynomial $\sum_kb_{2k}\,y^k$.
Its coefficients, listed up to the middle (the others are determined by the palindromic property), are:
\begingroup
\renewcommand{\arraystretch}{1.25}
\small
\begin{longtable}{c c >{\raggedright\arraybackslash}p{0.72\textwidth} r}
\toprule
$n$ & $d$ & $b_0,b_2,\dots,b_d$ (up to the middle) & $e(\mathcal M)$\\
\midrule
\endhead
2 & 2 & 1, 1 & 3\\
3 & 8 & 1, 2, 5, 8, 10 & 42\\
4 & 14 & 1, 2, 6, 12, 24, 38, 54, 59 & 333\\
5 & 20 & 1, 2, 6, 13, 28, 52, 94, 149, 217, 273, 298 & 1968\\
6 & 26 & 1, 2, 6, 13, 29, 56, 108, 189, 322, 505, 744, 992, 1200, 1275 & 9609\\
7 & 32 & 1, 2, 6, 13, 29, 57, 112, 203, 362, 610, 997, 1542, 2274, 3126, 3996, 4654, 4913 & 40881\\
8 & 38 & 1, 2, 6, 13, 29, 57, 113, 207, 376, 650, 1102, 1795, 2852, 4346, 6384, 8906, 11760, 14482, 16527, 17270 & 156486\\
9 & 44 & 1, 2, 6, 13, 29, 57, 113, 208, 380, 664, 1142, 1900, 3105, 4924, 7639, 11488, 16766, 23533, 31655, 40378, 48525, 54385, 56566 & 550392\\
10 & 50 & 1, 2, 6, 13, 29, 57, 113, 208, 381, 668, 1156, 1940, 3210, 5177, 8217, 12743, 19391, 28786, 41710, 58609, 79642, 103844, 129199, 152075, 168355, 174219 & 1805283\\
\bottomrule
\end{longtable}
\endgroup

\paragraph{\texorpdfstring{$c_1=0$}{c1=0}: comparison with Manschot.} With $d=6n-8$ and the normalization $\tilde y^{\,d}$ as above,
the integer invariants $[\sfq^n]\tilde h_{3,0}$ are, in terms of $y=\tilde y^2$,
\begin{equation}
\begin{split}
n=3:&\quad (1+y^2)(1+y+y^2)(1+y^3+y^6)\qquad(e=18)~,\\
n=4:&\quad (1+y+y^2)^2(1+y^3+y^6)(1+2y^2+2y^3+2y^4+y^6)\qquad(e=216)~,
\end{split}
\end{equation}
where $e$ is the Euler number of the moduli space, i.e., the value at $y=1$. Both coincide with~\cite[Equation~(A.40)]{Beaujard:2020sgs}. The coefficients up to the middle are given below; the rows $n\le6$ agree with~\cite[Table~1]{Manschot:2011ym}.
\begingroup
\renewcommand{\arraystretch}{1.25}
\small
\begin{longtable}{c c >{\raggedright\arraybackslash}p{0.72\textwidth} r}
\toprule
$n$ & $d$ & $b_0,b_2,\dots$ (up to the middle) & $e(\mathcal M)$\\
\midrule
\endhead
3 & 10 & 1, 1, 2, 2, 2, 2 & 18\\
4 & 16 & 1, 2, 5, 9, 15, 19, 22, 23, 24 & 216\\
5 & 22 & 1, 2, 6, 12, 25, 43, 70, 98, 125, 142, 154, 156 & 1512\\
6 & 28 & 1, 2, 6, 13, 28, 53, 99, 165, 264, 383, 515, 631, 723, 774, 795 & 8109\\
7 & 34 & 1, 2, 6, 13, 29, 56, 109, 194, 338, 552, 866, 1270, 1760, 2266, 2736, 3091, 3321, 3392 & 36612\\
\bottomrule
\end{longtable}
\endgroup
The \emph{rational} invariants, i.e., $\sfq^{3/8}(\tilde y-\tilde y^{-1})h_{3,0}$ without the multi-cover term $-\frac13h_1(3\tau,3w)$, are
\begin{equation}\label{R3c0}
\begin{split}
&R_0=\frac{1}{3y^3(1+y+y^2)}~,\qquad R_1=R_2=0~,\\
&R_3=\frac{(1+y^3+y^6)(3+6y+12y^2+13y^3+12y^4+6y^5+3y^6)}{3(1+y+y^2)}~,
\end{split}
\end{equation}
with $R_4,R_5,R_7$ equal to the integer invariants and $R_6$ differing from them by the term with denominator
$3(1+y+y^2)$. At $y=1$ they are $\frac19,0,0,\frac{55}3,216,1512,8110,36612$. Here $R_0$ is $\tilde y^{-8}$ times the rational invariant
$(\tilde y-\tilde y^{-1})/(3(\tilde y^3-\tilde y^{-3}))$ of $\mathcal O^{\oplus3}$, in the variable $\tilde y=y^{1/2}$ of~\cite{Beaujard:2020sgs}.

\paragraph{\texorpdfstring{$c_1=0$}{c1=0}: comparison with Kool.} For $c_1=0$, Kool's~\eqref{kool3} counts $\mu$-stable sheaves
only, whereas $R_n$ includes all strictly $\mu$-semistable ones with Joyce-type weights. At rank 2, the two were related by
$\bar\eta^6R(y=1)=\sum_{\rm stable}\sfq^{c_2}+\frac12\sum_{\rm strictly\ semistable}\sfq^{c_2}-\frac14$~\cite[Equations~(6.18) and~(6.37)]{Khlaif:2026rnb}. The rank 3
analogue of the l.h.s. is
\begin{equation}\label{R3kool}
\prod_{k\ge1}(1-\sfq^k)^9\,R(y=1)=\tfrac19-\sfq+3\sfq^2+17\sfq^3+41\sfq^4+78\sfq^5+120\sfq^6+193\sfq^7+\dots~,
\end{equation}
to be compared with Kool's $\mu$-stable reflexive part $0,0,0,-1,0,-6,0,-3$ (for $n=0,\dots,7$). The difference,
$\frac19,-1,3,18,41,84,120,196$, must come from strictly semistable toric fixed loci and from zero-slope (mass-pole) terms.
The constant $\frac19$ is reproduced by the mass-pole term $B_3$ below, whose unrefined limit is $\frac19\bar\eta^{-9}$.
The fact that the Vafa--Witten invariants for $c_1=0$ differ from Kool's Euler numbers of $\mu$-stable loci was already noted
in~\cite[Section~6]{Manschot:2011ym}. At rank 2, the strictly semistable loci all have two Jordan--H\"older factors and carry the
weight $\frac12$. At rank 3, there are loci with two or three factors, and a uniform weight $\frac12$ does not reproduce the difference
above. In Subsection~\ref{sec:r3c0}, the localization sum assigns $\frac16$ per orbit to the strictly semistable loci at $\sfq^2$
(and 2 to one self-dual orbit). We have not derived these weights from Kool's incidence types.

\subsection{\texorpdfstring{$U(3)$}{U(3)} localization}\label{sec:r3loc}

\paragraph{Integrand.} The Cartan torus of $U(3)$ is parametrized by  
$x_1,x_2,x_3\in \IC^\times$, and the fluxes of the splitting
line bundles $\mathcal L_\alpha$ through $D_\ell$ by  integers $p_\alpha^{(\ell)}$. We write $X_{\alpha\beta}=x_\alpha/x_\beta$, with $X_1=X_{12}$ and $X_2=X_{23}$.
Gluing as in~\cite[Equation~(4.44)]{Khlaif:2026rnb}, with $x^{(\ell)}_\alpha=x_\alpha\,y_{1,\ell}^{p_\alpha^{(\ell)}}y_{2,\ell}^{p_\alpha^{(\ell+1)}}$,
\begin{equation}\label{Z3full}
\begin{split}
Z^{U(3)}_{\rm full}\big|_p&=\sfq^{\,c_2(\oplus_\alpha \mathcal L_\alpha)}\prod_{\alpha\neq\beta}\;\prod_{M\in A(p_\alpha-p_\beta)}
\frac{1-X_{\alpha\beta}M}{1-yX_{\alpha\beta}M}\;\prod_{\ell=1}^3Z^{U(3)}_{\rm inst}[\IC^2_\ell](x^{(\ell)})~,\\
c_2(\oplus_\alpha \mathcal L_\alpha)&=\frac{f^2}3-\frac16\sum_{\alpha<\beta}\deg(\mathcal L_\alpha-\mathcal L_\beta)^2~,
\end{split}
\end{equation}
after twisting to $c_1=fH$. Here, $Z^{U(3)}_{\rm inst}$ is the sum over triples of Young diagrams~\cite[Equation~(4.10)]{Khlaif:2026rnb}, which we evaluate with the
recursion of Subsection~\ref{sec:BS}. Only $p_\alpha-p_\beta$ enters, and
$f\equiv\sum_\ell(p_{12}^{(\ell)}+2p_{23}^{(\ell)})$ mod 3.

\paragraph{Contour: Jeffrey--Kirwan residue.} 
As demonstrated in the companion paper~\cite{BonelliToAppear}, the integration contour should follow the 
JK residue prescription~\cite{JK,Benini:2013xpa,Hori:2014tda}. To implement it, we denote the positive roots $\Delta_+=\{\alpha_1,\alpha_2,\alpha_1+\alpha_2\}$ of $U(3)$, with simple roots
$\alpha_1=e_{12}$, $\alpha_2=e_{23}$, and highest root $\alpha_1+\alpha_2=e_{13}$, where $e_{\alpha\beta}=e_\alpha-e_\beta$. We identify the components of the stability parameter
$\xi=(\xi_1,\xi_2,\xi_3)$ with the slopes $\xi_\alpha=\vec\beta\cdot\vec p_\alpha=J\cdot c_1(\mathcal L_\alpha)$ of the three line
bundles, where $\vec p_\alpha=(p_\alpha^{(\ell)})_\ell$. We denote by $\bar\xi=\frac13(\xi_1+\xi_2+\xi_3)$ the mean slope, which is the slope
of $E=\oplus_\alpha\mathcal L_\alpha$ up to normalization. We write $X^{\alpha_1}=X_1$,
$X^{\alpha_2}=X_2$ and $X^{\alpha_1+\alpha_2}=X_1X_2=X_{13}$. All singular lines through the origin are the `root lines' $X^\alpha=1$, $\alpha\in\Delta_+$.
Writing $\xi-\bar\xi\,(1,1,1)=\kappa_1\alpha_1+\kappa_2\alpha_2$, i.e., $\kappa_1=\xi_1-\bar\xi$ and $\kappa_2=\bar\xi-\xi_3$, and
$X_i=1+t_i$ near the origin, the JK residue is given by:
\begin{itemize}
\item zero unless $\kappa_1,\kappa_2>0$, i.e., unless $\xi_1>\bar\xi>\xi_3$;
\item for $\kappa_1>\kappa_2$, i.e., $\xi\in{\rm cone}(e_{12},e_{13})$ or $\xi_2<\bar\xi$, the iterated residue
$\Res^{(12)}\coloneqq\Res_{t_2=0}\Res_{t_1=0}$, taken in the region $|t_1|\ll|t_2|$;
\item for $\kappa_2>\kappa_1$, i.e., $\xi\in{\rm cone}(e_{13},e_{23})$ or $\xi_2>\bar\xi$, the iterated residue
$\Res^{(21)}\coloneqq\Res_{t_1=0}\Res_{t_2=0}$, taken in $|t_2|\ll|t_1|$.
\end{itemize}
In practice, we compute these iterated residues by blowing up the origin $t_1=t_2=0$ of the $(t_1,t_2)$-plane, i.e., by setting
$(t_1,t_2)=(\sigma t,t)$ in the region $|t_1|\ll|t_2|$ (respectively $(t_1,t_2)=(t,\sigma t)$ in $|t_2|\ll|t_1|$). Here $t$ is the
local coordinate of Subsection~\ref{sec:s6}, and $\sigma$ is the coordinate along the exceptional divisor $t=0$. Since all
singular lines through the origin are root lines, every factor $1-cX^e$ of~\eqref{Z3full} vanishing at the origin becomes a
monomial in $(\sigma,t)$ times a unit. The residue is then the coefficient of $\sigma^{-1}t^{-1}$ of $t\,Z_{\rm full}/(X_1X_2)$, for the
measure $\frac{{\rm d}X_1}{X_1}\wedge\frac{{\rm d}X_2}{X_2}$. Eq.~\eqref{JKN} specializes for $N=3$ to
\begin{equation}\label{Z3}
\mathcal Z^{(3)}_{f}[\IP^2]=\frac{1}{6(1-y)^2}\sum_{p}{\rm JK}_\xi\Big[Z^{U(3)}_{\rm full}\big|_p\,\frac{{\rm d}X_1}{X_1}\wedge\frac{{\rm d}X_2}{X_2}\Big]~.
\end{equation}

\paragraph{Orbits and pole structure.} The fluxes on each ray $\ell$ are a permutation of $(v_\ell+w_\ell,w_\ell,0)$ up to a
common shift. We therefore sum over orbits of the Weyl group action on each ray $(S_3)^3$, with $216$ elements for generic $(v,w)$, the
analogue of the sign flips of Section~\ref{sec:summary}. As at rank 2, we keep the orbits whose data $(v,w)$ admits one of Kool's
$\mu$-stable incidence types with $c_2\le c_2^{\rm max}$. The following two properties of the series in each patch, which we have confirmed numerically,
determine which instanton numbers contribute:
\begin{itemize}
\item The genuine poles of $Z^{U(3)}_{\rm inst}[\IC^2_\ell]$ through the origin are simple, along the root lines $(\alpha\beta)$
with $p_{\alpha\beta}^{(\ell)}p_{\alpha\beta}^{(\ell+1)}>0$. They appear from instanton number
$c_{\alpha\beta}=|p_{\alpha\beta}^{(\ell)}p_{\alpha\beta}^{(\ell+1)}|$ on.
\item Two such poles are present simultaneously from instanton number $\max(c,c')$ if the common color is the upper (or the lower)
one of both lines. For a chain ($\alpha>\beta>\gamma$, lines $\alpha\beta$ and $\beta\gamma$) this happens only from $c+c'$ on.
\end{itemize}

\paragraph{Results for \texorpdfstring{$c_1=1$}{c1=1}.} With the 15 orbits selected for $c_2\le3$, and the 48 selected for
$c_2\le4$ (Table~\ref{tab:r3orbits}),~\eqref{Z3} gives
\begin{multline}\label{eq:Z3c1}
\mathcal Z^{(3)}_1[\IP^2]=(1+y+y^2)\,\sfq^2+(1+2y+5y^2+8y^3+10y^4+8y^5+5y^6+2y^7+y^8)\,\sfq^3\\
+(1+2y+6y^2+12y^3+24y^4+38y^5+54y^6+59y^7+54y^8+\dots+y^{14})\,\sfq^4+\dots~.
\end{multline}
\begin{table}[ht]
\centering
\renewcommand{\arraystretch}{1.2}
\small
\begin{tabular}{c l c l c c c}
\toprule
first $c_2$ & class representative $(v;w)$ & orbits & Kool types (at $c_2$) & $e_2$ & $e_3$ & $e_4$\\
\midrule
2 & $(1,1,1;\,0,1,1)$ & 3 & 13--15 (2) & 3 & & \\
\midrule
3 & $(0,1,1;\,2,1,1)$ & 3 & 10--12 (3) & & 3 & \\
3 & $(1,1,2;\,0,2,1)$ & 6 & 13--15 (3) & & 6 & \\
3 & $(1,1,2;\,1,1,1)$ & 3 & $2\times$4--9 (3); 1 and 3 (4) & & 6 & 0\\
\midrule
4 & $(1,1,1;\,1,2,2)$ & 3 & $2\times$4--9 (4); 1 and 2 (5) & & & 6\\
4 & $(1,1,2;\,1,2,0)$ & 6 & 13--15 (4) & & & 6\\
4 & $(1,1,3;\,0,3,1)$ & 6 & 13--15 (4) & & & 6\\
4 & $(1,1,3;\,1,2,1)$ & 6 & 4--9 (4), 4--9 (5); 1 and 3 (6) & & & 6\\
4 & $(1,2,2;\,0,2,2)$ & 3 & 13--15 (4) & & & 3\\
4 & $(1,2,2;\,1,1,2)$ & 6 & 4--9 (4), 4--9 (5); 1 and 3 (6) & & & 6\\
4 & $(2,2,2;\,0,1,1)$ & 3 & 13--15 (4) & & & 3\\
\midrule
 & total & 48 & & 3 & 15 & 36\\
\bottomrule
\end{tabular}
\caption{The flux orbits (Klyachko data $(v_1,v_2,v_3;\,w_1,w_2,w_3)$, line and plane jumps on the three rays) entering~\eqref{eq:Z3c1}
through $\sfq^4$ for $c_1=1$. Orbits are grouped into classes under the $S_3$ permuting the rays of $\IP^2$; ``orbits'' is the number
of members. Each orbit is the set of $216$ (or fewer) per-ray color permutations of the fluxes, summed with the JK
rule. The Kool types are the stable incidence spaces of~\cite[Subsection~4.2]{Kool2015} admitted by the data, with their $c_2$; types 1
and 3 at the same $c_2$ contribute $-1+1=0$. $e_n$ is the class's contribution to the reflexive part of~\eqref{kool3} at
$c_2=n$, i.e., to the leading (point-like-instanton-free) Euler number. The totals $3,15,36$ are Kool's reflexive part. The 5D
orbit sums start at the first $c_2$ listed; their higher orders add point-like instantons. Individual orbit sums depend on
$(y_1,y_2)$; only their total is $\Omega$-independent.}
\label{tab:r3orbits}
\end{table}
This is exactly $\tilde h_{3,1}$ of~\cite{Beaujard:2020sgs} through $\sfq^4$. The result does not depend on
the $\Omega$-background. Individual orbits do depend on
$(y_1,y_2)$: the three orbits at $c_2=2$, $(v,w)=((1,1,1),(0,1,1))$ and its rotations, are the three torus-fixed points of
$\mathcal M^J_{\IP^2}(3,1,2)\simeq\IP^2$, and only their sum is $1+y+y^2$. Elements of an orbit can have residues at $\sfq$-powers 
below the order predicted by Klyachko's classification of fixed points,
but they cancel after summing over the orbit. For instance, the elements of $((1,2,1),(1,1,1))$, of type $\mathcal C_4$
with $c_2=3$, have $\sfq^2$ terms which add up to zero.

\subsection{\texorpdfstring{$c_1=0$}{c1=0}: localization and the mass-pole terms}\label{sec:r3c0}

\paragraph{Walls.} For $f=0$, $\xi$ can lie on a JK wall ($\kappa_2=0$, $\kappa_1=0$ or $\kappa_1=\kappa_2$). Equivalently, one of the $\mathcal L_\alpha$
has the slope of $E$; this is impossible mod 3 for $f=1$. On a wall, we average the adjacent chambers: $\frac12(\Res^{(12)}+\Res^{(21)})$ for
$\kappa_1=\kappa_2$, $\frac12\Res^{(12)}$ for $\kappa_2=0$, $\frac12\Res^{(21)}$ for $\kappa_1=0$. This is the rank 2 rule $\sgn(0)=0$. At $\xi=0$ (all slopes
equal), we tentatively use the weight $\frac16$ per chamber, the angular fraction of each chamber.

\paragraph{Orbit scan.} Scanning over all orbits with entries $\le2$, we find 52 which contribute through $\sfq^3$, 19 of them
already at $\sfq^2$. They come in pairs $(v,w)\leftrightarrow(w,v)$ with equal sums, as required by $E\mapsto E^\vee$. No orbit
contributes at $\sfq^0$ or $\sfq^1$, so that the coefficients $L_n\coloneqq[\sfq^n]L$ of the localization sum $L$ vanish for $n=0,1$. An interrupted scan with entries $\le3$ found 18 further contributing orbits,
all at $\sfq^3$ only. Hence $L_2$ is presumably complete, while the scan alone does not settle $L_3$; from $\sfq^3$ on we use the semistable selection described below.

\paragraph{The mass-pole term \texorpdfstring{$B_3$}{B3}.} At zero flux the one-loop factor
$\prod_{\alpha\neq\beta}(1-X_{\alpha\beta})/(1-yX_{\alpha\beta})$ has simple poles on the six `mass lines' $X_{\alpha\beta}=y^{-1}$, i.e.,
$X^\alpha=y^{s}$ with $\alpha\in\Delta_+$ and $s=\pm1$. Those pairwise intersections of mass lines that do not lie on a zero line
$X^\alpha=1$ are the six `pure mass points' $(x_1:x_2:x_3)=w\cdot(y^2:y:1)$, with $w\in S_3$. We orient the mass line $X^\alpha=y^s$ by
the charge $Q=s\alpha$. The JK charges at $w\cdot(y^2:y:1)$ are then $\{w\alpha_1,w\alpha_2\}$. The six cones
$w\,{\rm cone}(\alpha_1,\alpha_2)$ cover the plane exactly twice, so a generic $\xi'$ selects exactly two pure mass points.
$Z^{U(3)}_{\rm inst}$ is regular there and Weyl invariant. Each point thus contributes the one-loop residue
$(1-y)^3/(y^3(1-y^3))$ times
\begin{equation}
I^{(3)}(y)=\prod_{\ell=1}^3Z^{U(3)}_{\rm inst}[\IC^2_\ell]\big(x=(y^2,y,1)\big)~,
\end{equation}
times the prefactor of~\eqref{Z3}
\begin{equation}\label{B3}
B_3=\frac{2}{6(1-y)^2}\,\frac{(1-y)^3}{y^3(1-y^3)}\,I^{(3)}(y)=\frac{I^{(3)}(y)}{3y^3(1+y+y^2)}~,
\end{equation}
which is the rank 3 analogue of~\eqref{Bterm}. The same
pair of points arises from the contour argument for the zero-slope sector. There, the Gaussian factor does not require shifting the contour, and
integrating over $|X_{12}|=|X_{23}|=1$ with $|y|<1$ picks up $(X_{12},X_{23})=(y,y)$ and $(y^2,y^{-1})$. The other mass-pole
intersections lie on the double zero $(1-X_{\alpha\gamma})(1-X_{\gamma\alpha})$ and drop out.

For $n=0$, we find that the sum  $L_n+[\sfq^n]B_3$ 
agrees with the rational invariants $R_0$ in~\eqref{R3c0},
however this fails for  $n=1,2$ where $L_n$
depends on $(y_1,y_2)$ but $R_1=R_2=0$. So, unlike at rank 2, the
contribution $B_3$ is not sufficient by itself to complete the
localization sum for $c_1=0$.

\begin{figure}[ht]
\centering
\begin{tikzpicture}[scale=1.75]
\clip (0,0) circle (2.30);
\draw[red,thick] (-1.000,-4.000)--(-1.000,4.000);
\draw[blue!60,dashed,thin] (0.800,-4.000)--(0.800,4.000);
\draw[blue!60,dashed,thin] (-0.100,-4.000)--(-0.100,4.000);
\draw[blue!60,dashed,thin] (-0.700,-4.000)--(-0.700,4.000);
\draw[red,thick] (1.000,-4.000)--(1.000,4.000);
\draw[blue!60,dashed,thin] (-0.800,-4.000)--(-0.800,4.000);
\draw[blue!60,dashed,thin] (0.100,-4.000)--(0.100,4.000);
\draw[blue!60,dashed,thin] (0.700,-4.000)--(0.700,4.000);
\draw[red,thick] (3.964,1.134)--(-2.964,-2.866);
\draw[blue!60,dashed,thin] (3.064,2.693)--(-3.864,-1.307);
\draw[blue!60,dashed,thin] (3.514,1.913)--(-3.414,-2.087);
\draw[blue!60,dashed,thin] (3.814,1.394)--(-3.114,-2.606);
\draw[red,thick] (2.964,2.866)--(-3.964,-1.134);
\draw[blue!60,dashed,thin] (3.864,1.307)--(-3.064,-2.693);
\draw[blue!60,dashed,thin] (3.414,2.087)--(-3.514,-1.913);
\draw[blue!60,dashed,thin] (3.114,2.606)--(-3.814,-1.394);
\draw[red,thick] (2.964,-2.866)--(-3.964,1.134);
\draw[blue!60,dashed,thin] (3.864,-1.307)--(-3.064,2.693);
\draw[blue!60,dashed,thin] (3.414,-2.087)--(-3.514,1.913);
\draw[blue!60,dashed,thin] (3.114,-2.606)--(-3.814,1.394);
\draw[red,thick] (3.964,-1.134)--(-2.964,2.866);
\draw[blue!60,dashed,thin] (3.064,-2.693)--(-3.864,1.307);
\draw[blue!60,dashed,thin] (3.514,-1.913)--(-3.414,2.087);
\draw[blue!60,dashed,thin] (3.814,-1.394)--(-3.114,2.606);
\fill[gray] (0,0) circle (1.2pt);
\node[draw,fill=black,rectangle,inner sep=2.2pt] at (-1.000,-1.732){};
\node[draw,fill=black,circle,inner sep=1.3pt] at (-1.000,0.346){};
\node[draw,fill=black,circle,inner sep=1.3pt] at (-1.000,-0.693){};
\node[draw,fill=black,circle,inner sep=1.3pt] at (-1.000,-1.386){};
\node[draw,fill=white,circle,inner sep=1.3pt] at (-1.000,-1.501){};
\node[draw,fill=white,circle,inner sep=1.3pt] at (-1.000,-0.462){};
\node[draw,fill=white,circle,inner sep=1.3pt] at (-1.000,0.231){};
\node[draw,fill=black,circle,inner sep=1.3pt] at (-1.000,1.501){};
\node[draw,fill=black,circle,inner sep=1.3pt] at (-1.000,0.462){};
\node[draw,fill=black,circle,inner sep=1.3pt] at (-1.000,-0.231){};
\node[draw,fill=white,rectangle,inner sep=2.2pt] at (-1.000,1.732){};
\node[draw,fill=white,circle,inner sep=1.3pt] at (-1.000,-0.346){};
\node[draw,fill=white,circle,inner sep=1.3pt] at (-1.000,0.693){};
\node[draw,fill=white,circle,inner sep=1.3pt] at (-1.000,1.386){};
\node[draw,fill=black,circle,inner sep=1.3pt] at (0.800,-0.693){};
\node[draw,fill=white,circle,inner sep=1.3pt] at (0.800,1.617){};
\node[draw,fill=black,circle,inner sep=1.3pt] at (0.800,-1.617){};
\node[draw,fill=white,circle,inner sep=1.3pt] at (0.800,0.693){};
\node[draw,fill=black,circle,inner sep=1.3pt] at (-0.100,-1.212){};
\node[draw,fill=white,circle,inner sep=1.3pt] at (-0.100,1.097){};
\node[draw,fill=black,circle,inner sep=1.3pt] at (-0.100,-1.097){};
\node[draw,fill=white,circle,inner sep=1.3pt] at (-0.100,1.212){};
\node[draw,fill=black,circle,inner sep=1.3pt] at (-0.700,-1.559){};
\node[draw,fill=white,circle,inner sep=1.3pt] at (-0.700,0.751){};
\node[draw,fill=black,circle,inner sep=1.3pt] at (-0.700,-0.751){};
\node[draw,fill=white,circle,inner sep=1.3pt] at (-0.700,1.559){};
\node[draw,fill=white,circle,inner sep=1.3pt] at (1.000,1.501){};
\node[draw,fill=white,circle,inner sep=1.3pt] at (1.000,0.462){};
\node[draw,fill=white,circle,inner sep=1.3pt] at (1.000,-0.231){};
\node[draw,fill=white,rectangle,inner sep=2.2pt] at (1.000,1.732){};
\node[draw,fill=white,circle,inner sep=1.3pt] at (1.000,-0.346){};
\node[draw,fill=white,circle,inner sep=1.3pt] at (1.000,0.693){};
\node[draw,fill=white,circle,inner sep=1.3pt] at (1.000,1.386){};
\node[draw,fill=white,rectangle,inner sep=2.2pt] at (1.000,-1.732){};
\node[draw,fill=white,circle,inner sep=1.3pt] at (1.000,0.346){};
\node[draw,fill=white,circle,inner sep=1.3pt] at (1.000,-0.693){};
\node[draw,fill=white,circle,inner sep=1.3pt] at (1.000,-1.386){};
\node[draw,fill=white,circle,inner sep=1.3pt] at (1.000,-1.501){};
\node[draw,fill=white,circle,inner sep=1.3pt] at (1.000,-0.462){};
\node[draw,fill=white,circle,inner sep=1.3pt] at (1.000,0.231){};
\node[draw,fill=white,circle,inner sep=1.3pt] at (-0.800,-1.617){};
\node[draw,fill=white,circle,inner sep=1.3pt] at (-0.800,0.693){};
\node[draw,fill=white,circle,inner sep=1.3pt] at (-0.800,-0.693){};
\node[draw,fill=white,circle,inner sep=1.3pt] at (-0.800,1.617){};
\node[draw,fill=white,circle,inner sep=1.3pt] at (0.100,-1.097){};
\node[draw,fill=white,circle,inner sep=1.3pt] at (0.100,1.212){};
\node[draw,fill=white,circle,inner sep=1.3pt] at (0.100,-1.212){};
\node[draw,fill=white,circle,inner sep=1.3pt] at (0.100,1.097){};
\node[draw,fill=white,circle,inner sep=1.3pt] at (0.700,-0.751){};
\node[draw,fill=white,circle,inner sep=1.3pt] at (0.700,1.559){};
\node[draw,fill=white,circle,inner sep=1.3pt] at (0.700,-1.559){};
\node[draw,fill=white,circle,inner sep=1.3pt] at (0.700,0.751){};
\node[draw,fill=white,circle,inner sep=1.3pt] at (1.800,-0.115){};
\node[draw,fill=white,circle,inner sep=1.3pt] at (0.900,-0.635){};
\node[draw,fill=white,circle,inner sep=1.3pt] at (0.300,-0.981){};
\node[draw,fill=white,rectangle,inner sep=2.2pt] at (2.000,0.000){};
\node[draw,fill=white,circle,inner sep=1.3pt] at (0.200,-1.039){};
\node[draw,fill=white,circle,inner sep=1.3pt] at (1.100,-0.520){};
\node[draw,fill=white,circle,inner sep=1.3pt] at (1.700,-0.173){};
\node[draw,fill=white,circle,inner sep=1.3pt] at (-1.800,-0.115){};
\node[draw,fill=white,circle,inner sep=1.3pt] at (0.200,1.039){};
\node[draw,fill=white,circle,inner sep=1.3pt] at (-0.900,-0.635){};
\node[draw,fill=white,circle,inner sep=1.3pt] at (1.100,0.520){};
\node[draw,fill=white,circle,inner sep=1.3pt] at (-0.300,-0.981){};
\node[draw,fill=white,circle,inner sep=1.3pt] at (1.700,0.173){};
\node[draw,fill=black,rectangle,inner sep=2.2pt] at (-2.000,0.000){};
\node[draw,fill=black,circle,inner sep=1.3pt] at (-0.200,1.039){};
\node[draw,fill=black,circle,inner sep=1.3pt] at (-1.100,0.520){};
\node[draw,fill=black,circle,inner sep=1.3pt] at (-1.700,0.173){};
\node[draw,fill=white,circle,inner sep=1.3pt] at (-1.800,0.115){};
\node[draw,fill=white,circle,inner sep=1.3pt] at (-0.900,0.635){};
\node[draw,fill=white,circle,inner sep=1.3pt] at (-0.300,0.981){};
\node[draw,fill=black,circle,inner sep=1.3pt] at (-0.200,-1.039){};
\node[draw,fill=white,circle,inner sep=1.3pt] at (1.800,0.115){};
\node[draw,fill=black,circle,inner sep=1.3pt] at (-1.100,-0.520){};
\node[draw,fill=white,circle,inner sep=1.3pt] at (0.900,0.635){};
\node[draw,fill=black,circle,inner sep=1.3pt] at (-1.700,-0.173){};
\node[draw,fill=white,circle,inner sep=1.3pt] at (0.300,0.981){};
\end{tikzpicture}
\caption{Singular lines of the zero-flux $U(3)$ integrand on $\IP^2$ at order $\sfq^1$, in the real slice of the Cartan torus, for
real $y<1$ and $(y_1,y_2)$. The slice is chosen to make the symmetry under the Weyl
group manifest. The gray dot is the origin $X_1=X_2=1$, the six mass lines $X^\alpha=y^{\pm1}$ are shown in red, the instanton lines $X^\alpha=(y_{1,\ell}y_{2,\ell})^{\pm1}$ ($m=n=1$) of the
three patches in dashed blue. Squares: the six pure mass points $w\cdot(y^2:y:1)$ are denoted by squares, the 72 mass--instanton points by circles. Filled symbols denote 
the points selected by the JK rule~\eqref{Bfull} for $\xi'=7\alpha_1+3\alpha_2$: two pure mass points and 18 mass--instanton
points. Points on two instanton lines only, and the intersections of mass lines lying on a zero line $X^\alpha=1$, are not
included.}
\label{fig:poles}
\end{figure}
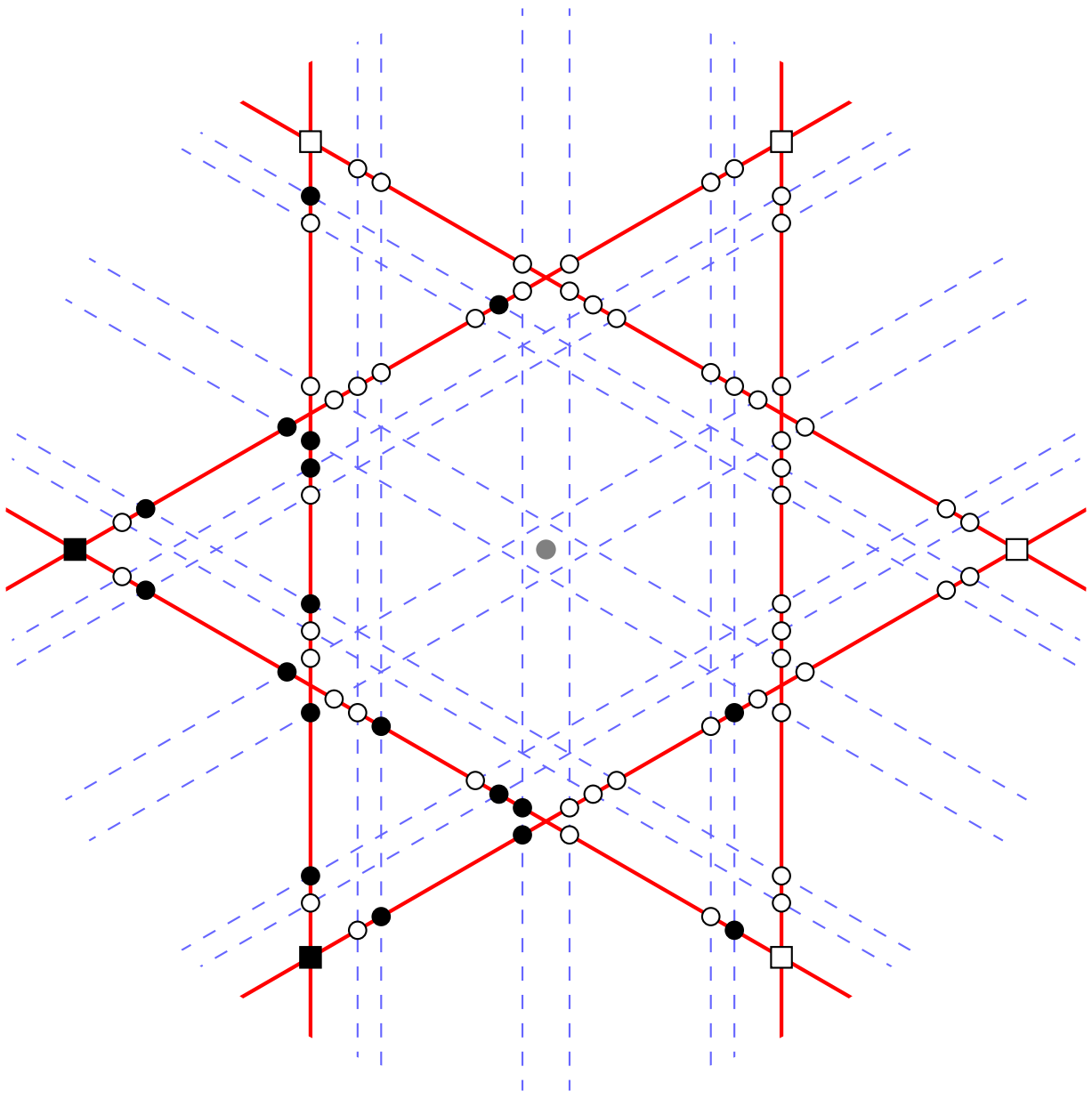

\paragraph{Mass--instanton points from the zero-flux sector.} The pure mass points are only some of the poles that lie on the
mass lines $X^{\alpha}=y^{\pm1}$. A mass line also meets the \emph{instanton lines} $X^{\alpha'}=(y_{1,\ell}^my_{2,\ell}^n)^{\pm1}$,
$\alpha'\neq\alpha$, $m,n\ge1$, present from instanton number $mn$ on, at \emph{mass--instanton points}, all of which are normal
crossings. Figure~\ref{fig:poles} shows these points at order $\sfq^1$. We define the zero-flux term as the JK
residue, for a generic stability parameter $\xi'$, at all points of the zero-flux integrand lying on at least one mass line:
\begin{equation}\label{Bfull}
B^{\rm full}_3=\frac1{6(1-y)^2}\sum_{P}\big[\xi'\in{\rm cone}(Q_1,Q_2)\big]\;
s_1s_2\Res_P\Big[Z^{U(3)}_{\rm full}\big|_{p=0}\,\frac{{\rm d}X_1}{X_1}\wedge\frac{{\rm d}X_2}{X_2}\Big]~.
\end{equation}
Here, $P$ runs over the pure mass points and the mass--instanton points. It is the intersection of two lines
$X^{\alpha}=c^{s}$ and $X^{\alpha'}=c'^{s'}$, with $\alpha\neq\alpha'\in\Delta_+$, $s,s'=\pm1$ and $c,c'\in\{y,\,y_{1,\ell}^my_{2,\ell}^n\}$, at
least one of which is a mass line, and the charges are $Q_1=s\alpha$, $Q_2=s'\alpha'$, with $s_1s_2=ss'$. $\Res_P$ is the iterated
residue in the region adapted to $(\alpha,\alpha')$ ($|t_1|\ll|t_2|$ if $\alpha_1+\alpha_2$
is paired with $\alpha_1$, $|t_2|\ll|t_1|$ if it is paired with $\alpha_2$). Points on two instanton lines and no mass line are
\emph{not} included. They are the residues of principal fluxes at $\xi=0$, and contribute nothing through $\sfq^2$: with vertex weight $0$
or $\frac16$, the results below are identical. At rank 2, the only point on the `mass line' $u=y$ is the mass pole itself,
and~\eqref{Bfull} reduces to~\eqref{Bterm}. We find the following, 
for up to six random choices of the stability parameter $\xi'$ :
\begin{itemize}
\item At order $\sfq^1$: The JK residue prescription selects 18 of the 72 mass--instanton points, which sum up to $-[\sfq^1]B_3$, as before.
\item The total~\eqref{Bfull} is independent of $\xi'$ 
at every order computed.
\item $L+B^{\rm full}_3$ agrees with the 
rational invariants~\eqref{R3c0} at every order through $\sfq^5$. In more detail,  we selected the semistable  orbits at order $\sfq^k$ using the prescription described in the paragraph below, and collected the contributions of mass--instanton points with $mn\le k$: we find that
94 orbits and 372 points contribute for $k=3$, 216 and 588 for $k=4$, 471 and 732 for $k=5$. In particular, $L_2+[\sfq^2]B^{\rm full}_3=0$; $R_3$,
with its denominator $3(1+y+y^2)$, is reproduced; and $R_4$, $R_5$ are the Poincar\'e polynomials of $\mathcal M^J_{\IP^2}(3,0,4)$ and
$\mathcal M^J_{\IP^2}(3,0,5)$, with Betti numbers $1,2,5,9,15,19,22,23,24,\dots$ and $1,2,6,12,25,\dots$, and Euler numbers 216 and
1512.
\item The $\xi=0$ part of
$L$ vanishes identically at each order.
\end{itemize}
So, to the order $\sfq^5$ where we have been able to push the computation, the contributions of the mass-line poles 
in the zero-flux sector provide the completion of the localization sum for $c_1=0$ and yield the expected rational refined VW invariants. 

\paragraph{Semistable orbit selection.} Replacing the strict inequalities of Kool's $\mathcal C_1,\dots,\mathcal C_4$ (and those of $\mathcal C_1$
inside $\mathcal C_5,\mathcal C_6$) by non-strict ones, and keeping the orbits whose lowest type has $c_2\le c_2^{\rm max}$, reproduces exactly the 52 orbits found by the scan for $c_2^{\rm max}=3$ and entries $\le2$. For $c_2^{\rm max}=3$ this gives 94 orbits, all with entries $\le3$. For $c_2^{\rm max}=4$ it gives 216 orbits with entries $\le4$. The orbits through $\sfq^3$ are listed in Table~\ref{tab:r3orbitsc0}.

\begin{table}[ht]
\centering
\renewcommand{\arraystretch}{1.15}
\small
\begin{tabular}{c l c l l c}
\toprule
first $c_2$ & class $(v;w)$ & orbits & dual class & semistable Kool types (at $c_2$) & $[\sfq^2]_{y=1}$\\
\midrule
2 & $(0,1,1;\,1,2,2)$ & 3 & $(1,2,2;\,0,1,1)$ & 10--12 (2) & $\frac16$\\
2 & $(1,2,2;\,0,1,1)$ & 3 & $(0,1,1;\,1,2,2)$ & 13--15 (2) & $\frac16$\\
2 & $(0,1,2;\,1,1,1)$ & 6 & $(1,1,1;\,0,1,2)$ & 10--12 (2) & $\frac16$\\
2 & $(1,1,1;\,0,1,2)$ & 6 & $(0,1,2;\,1,1,1)$ & 13--15 (2) & $\frac16$\\
2 & $(1,1,1;\,1,1,1)$ & 1 & self & $6\times$4--9 (2); 1, 2, 3 (3) & $2$\\
\midrule
3 & $(0,1,1;\,2,1,2)$ & 6 & $(1,2,2;\,1,0,1)$ & 10--12 (3) & \\
3 & $(1,2,2;\,1,0,1)$ & 6 & $(0,1,1;\,2,1,2)$ & 13--15 (3) & \\
3 & $(0,1,1;\,3,1,1)$ & 3 & $(1,1,3;\,1,1,0)$ & 10--12 (3) & \\
3 & $(1,1,3;\,1,1,0)$ & 3 & $(0,1,1;\,3,1,1)$ & 13--15 (3) & \\
3 & $(0,1,2;\,1,3,2)$ & 6 & $(1,2,3;\,0,2,1)$ & 10--12 (3) & \\
3 & $(1,2,3;\,0,2,1)$ & 6 & $(0,1,2;\,1,3,2)$ & 13--15 (3) & \\
3 & $(0,1,3;\,1,2,1)$ & 6 & $(1,1,2;\,0,3,1)$ & 10--12 (3) & \\
3 & $(1,1,2;\,0,3,1)$ & 6 & $(0,1,3;\,1,2,1)$ & 13--15 (3) & \\
3 & $(0,2,2;\,1,1,2)$ & 6 & $(1,1,2;\,0,2,2)$ & 10--12 (3) & \\
3 & $(1,1,2;\,0,2,2)$ & 6 & $(0,2,2;\,1,1,2)$ & 13--15 (3) & \\
3 & $(1,1,1;\,1,2,3)$ & 6 & $(1,2,3;\,1,1,1)$ & 4--9 (3), $2\times$4--9 (4); 1, 2 (5) & \\
3 & $(1,2,3;\,1,1,1)$ & 6 & $(1,1,1;\,1,2,3)$ & 4--9 (3), $2\times$4--9 (4); 1, 3 (5) & \\
3 & $(1,1,2;\,1,1,2)$ & 3 & self & $2\times$4--9 (3); 1, 2, 3 (4) & \\
3 & $(1,1,2;\,1,2,1)$ & 6 & self & $2\times$4--9 (3), $3\times$4--9 (4); 1, 2, 3 (5) & \\
\midrule
 & total & 94 & & & 5\\
\bottomrule
\end{tabular}
\caption{The flux orbits entering the $c_1=0$ localization sum $L$ through $\sfq^3$, from the semistable selection (Kool's incidence types
with non-strict inequalities), grouped into classes under the $S_3$ permuting the rays. ``Dual class'' is the image under
$(v,w)\mapsto(w,v)$ ($E\mapsto E^\vee$). The orbit sums of dual classes are equal, and they start at the first $c_2$ listed
(checked by brute force for all orbits with entries $\le2$). The last column is the unrefined limit of the $\sfq^2$ term of
each orbit sum, at two backgrounds. Orbits with $c_2\ge3$ have no $\sfq^2$ term.}
\label{tab:r3orbitsc0}
\end{table}

\paragraph{Unrefined limit vs Kool's computation.} At fixed $(y_1,y_2)$, each orbit sum $[\sfq^2]$ is a rational function of $y$ of low degree
($6/2$ or $7/3$). Setting $y=1$, the 19 orbits contributing at
$\sfq^2$ give $\frac16$ each (18 orbits), and $2$ for $((1,1,1),(1,1,1))$. The values agree for two backgrounds. Hence
$L_2(y{=}1)=5$, and since $R_2=0$, $[\sfq^2]B^{\rm full}_3(y{=}1)=-5$. Multiplying by $\prod_k(1-\sfq^k)^9$,
\begin{equation}
\bar\eta^9L\big|_{y=1}=5\sfq^2+O(\sfq^3)~,\qquad \bar\eta^9B^{\rm full}_3\big|_{y=1}=\tfrac19-\sfq-2\sfq^2+O(\sfq^3)~,
\end{equation}
whose sum is $\frac19-\sfq+3\sfq^2$, i.e.~\eqref{R3kool} through $\sfq^2$. At order $\sfq^2$ Kool's $\mu$-stable part vanishes, so the 5 is
entirely strictly semistable, in units of $\frac16$ per orbit (and 2 for the orbit with the stable type 1 at $c_2=3$). Unlike
at rank 2, the zero-flux term does not reduce to the naive constant term $\frac19\bar\eta^{-9}$ in the unrefined limit: the mass--instanton points give a non-vanishing contribution $-\sfq-2\sfq^2+\dots$.

\subsection{Zamolodchikov-type recursion for 5D \texorpdfstring{$\mathcal N=1^*$}{N=1*} with gauge group \texorpdfstring{$U(3)$}{U(3)}}\label{sec:BS}

The computations of the previous subsections require expanding 
the instanton factors to higher instanton number, which is computationally expensive. At rank 2, the recursion~\eqref{rec} gave an efficient substitute for the sum over Young diagrams. 
In this subsection we
construct its analogue for the K-theoretic $U(3)$ $\mathcal N=1^*$ instanton partition function
\begin{equation}
Z(x)=\sum_{\vec\lambda}\sfq^{|\vec\lambda|}\prod_w\frac{1-yw}{1-w}~,
\end{equation}
the sum running over triples of Young diagrams and the product over the tangent weights $w$ of the corresponding fixed point. For
the pure four-dimensional $\mathcal N=2$ $U(N)$ theory, a recursion of this type was obtained in~\cite{Sysoeva:2022syp}. We view $Z$ as a
function of $u=X_{13}$ at fixed $v=X_{23}$, with $X_{ab}=x_a/x_b$, and write $Y_{a,b}=y_1^ay_2^b$. The recursion
follows from three properties of $Z$, which we established by exact Laurent expansion of the Young-diagram sum.
\begin{itemize}
\item \emph{Poles.} In $u$, $Z$ has only simple poles, at $u=Y_{mn}^{\pm1}$ (pair 13) and at $u/v=X_{12}=Y_{mn}^{\pm1}$ (pair 12), with
$m,n\ge1$. They are present from instanton number $mn$ on, and there are none at $Y_{a,b}$ with $ab\le0$ (checked through $\sfq^4$).
\item \emph{Residues and dual points.} Through $\sfq^4$, every residue is $\sfq^{mn}$ times a $\sfq$-independent coefficient times $Z$
at a dual point, the K-theoretic version of the dual points of Subsection~\ref{sec:s4}:
\begin{equation}
\Res_{u=Y_{mn}}\Big[Z\,\frac{{\rm d}u}{u}\Big]=\sfq^{mn}\,C_{mn}\,\mathcal B_{mn}(v)\;Z\big(Y_{m,-n},\,v\,y_2^{-n}\big)~,\qquad
C_{mn}=\frac{Y_{mn}\,T^{\rm adj}_{m,n}}{(y_1y_2)^{mn}(1-Y_{mn}^2)}~.
\end{equation}
Here $C_{mn}$ is the same factor as in the $U(2)$ recursion~\eqref{rec} while the additional, third color yields an extra factor of 
\begin{equation}\label{Bmn}
\mathcal B_{mn}(v)=\prod_{i=1}^m\prod_{j=1}^n\frac{1-y\,Y_{i,j}/v}{1-Y_{i,j}/v}\;\prod_{i=0}^{m-1}\prod_{j=0}^{n-1}\frac{1-y\,v/Y_{i,j}}{1-v/Y_{i,j}}~.
\end{equation}
Note that $\mathcal B_{mn}\to y^{mn}$ as
$v\to\infty$. It is the K-theoretic, $\mathcal N=1^*$ version of the contribution of the third Cartan variable to the residues of the
pure $U(3)$ partition function~\cite{Sysoeva:2022syp}: each factor $a_{vw}+\epsilon_{i,j}$ there becomes a ratio
$(1-yM)/(1-M)$ of the corresponding character $M$ and its shift by the adjoint mass. The other three families follow by
$v\to1/v$, with an extra sign for negative poles:
\begin{equation}
\begin{aligned}
u&=Y_{mn}^{-1}: &&-\sfq^{mn}C_{mn}\mathcal B_{mn}(1/v)\,Z(Y_{-m,n},\,v y_2^{n})~,\\
u/v&=Y_{mn}: &&+\sfq^{mn}C_{mn}\mathcal B_{mn}(1/v)\,Z(v y_2^{n}Y_{m,-n},\,v y_2^{n})~,\\
u/v&=Y_{mn}^{-1}: &&-\sfq^{mn}C_{mn}\mathcal B_{mn}(v)\,Z(v y_2^{-n}Y_{-m,n},\,v y_2^{-n})~.
\end{aligned}
\end{equation}
For $U(2)$, the factors $\mathcal B_{mn}$ are absent and the residues at $Y_{mn}$ and $Y_{mn}^{-1}$ are related by the Weyl group, so that they
combine into the single term of~\eqref{rec}. For $U(3)$, $\mathcal B_{mn}(v)\neq \mathcal B_{mn}(1/v)$ and the dual points differ, so the four families
of poles must be kept separately.
\item \emph{Behavior at infinity.} When $x_1$ decouples, each weight between color 1 and the others tends to 0 or $\infty$, and
contributes 1 or $y$. Hence, exactly,
\begin{equation}
\lim_{u\to\infty}Z(u,v)=\lim_{u\to0}Z(u,v)=Z^{U(1)}_{\rm inst}(\sfq y^2)\;Z^{U(2)}_{\rm inst}(\sfq y;\,X=v)\equiv Z_\infty(v)~,
\end{equation}
with $Z^{U(1)}_{\rm inst}(\sfq)=\sum_\lambda\sfq^{|\lambda|}\prod_w(1-yw)/(1-w)$ and $Z^{U(2)}_{\rm inst}$ the $U(2)$ function
of~\eqref{rec}. This parallels $Z^{U(2)}_{\rm inst}=\mathsf Z^2H$ with $\mathsf Z=Z^{U(1)}_{\rm inst}(\sfq y)$ and $H\to1$.
\end{itemize}
Since the limits at $u\to0$ and $u\to\infty$ agree, the 
partial-fraction expansion
$f(u)=f(\infty)+\sum_p\Res_p[f\,{\rm d}u/u]/(u/p-1)$ gives the recursion\footnote{ 
A Weyl invariant formulation of the $U(3)$ recurrence relation for 
 $\mathcal N=2$ 
 in four dimensions appears in~\cite{BonelliToAppear}, which contains derivatives
in the additive Cartan variable.
The limit $y\to0$ and the four-dimensional limit $\boldsymbol\beta\to 0$ of \eqref{U3rec} should provide an equivalent recursion in the appropriate non-Weyl symmetric basis.}
\begin{equation}\label{U3rec}
\begin{split}
Z(u,v)=Z_\infty(v)+\sum_{m,n\ge1}\sfq^{mn}C_{mn}\Bigg\{
\frac{\mathcal B_{mn}(v)\,Z(Y_{m,-n},vy_2^{-n})}{u/Y_{mn}-1}
-\frac{\mathcal B_{mn}(1/v)\,Z(Y_{-m,n},vy_2^{n})}{uY_{mn}-1}\\
+\frac{\mathcal B_{mn}(1/v)\,Z(vy_2^{n}Y_{m,-n},vy_2^{n})}{u/(vY_{mn})-1}
-\frac{\mathcal B_{mn}(v)\,Z(vy_2^{-n}Y_{-m,n},vy_2^{-n})}{uY_{mn}/v-1}\Bigg\}~.
\end{split}
\end{equation}
At a dual point, the remaining variable is generic, so~\eqref{U3rec} can be applied again there, and its depth is bounded by the
order in $\sfq$. The $U(2)$ factor in $Z_\infty$ is itself computed from~\eqref{rec}. We have checked that~\eqref{U3rec} reproduces the sum over
triples of Young diagrams \emph{exactly}, at generic $(y_1,y_2,y,u,v)$, through $\sfq^8$. The residues needed in
Subsections~\ref{sec:r3loc}--\ref{sec:r3c0} are given in closed form by the residue formula above, in terms of $Z$ at the dual points,
and the regular parts of the patch factors in the blown-up coordinates of Subsection~\ref{sec:r3loc} follow from~\eqref{U3rec}.

\appendix
\section{Torus-fixed sheaves on \texorpdfstring{$\IP^2$}{P2} and residues}\label{app:P2fixed}\label{sec:vanbree}

In this appendix we compare the residues of individual fluxes in~\eqref{closed} with the torus-fixed points of the moduli spaces
$\mathcal M^J_{\IP^2}(2,1,c_2)$ for $c_2\le3$, and we reconstruct the fixed points of $\mathcal M^J_{\IP^2}(2,1,3)$ from the residues alone.

\paragraph{Data.} Appendix~A of~\cite{vanBree2023} lists, for several Chern vectors $(r,c_1,c_2)$, the torus-fixed points $F$ of the
moduli space of stable sheaves on $\IP^2$ through their K-theory classes $F|_{X_i}$ at the three fixed points $X_i$ of $\IP^2$
(Laurent polynomials in the torus characters $(s,t)$). There are 1, 9, 48 and 3 fixed sheaves for $(r,c_1,c_2)=(2,1,1)$, $(2,1,2)$, $(2,1,3)$ and $(3,1,2)$,
respectively; the last case is treated in Appendix~\ref{app:r3fixed}. Throughout, we refer to the published version of~\cite{vanBree2023}.

\paragraph{Tangent space and Bia{\l}ynicki--Birula decomposition.} At a stable sheaf $F$ on $\IP^2$, one has
${\rm Ext}^0(F,F)=\IC$ and ${\rm Ext}^2(F,F)=0$, so that, as a character, the tangent space ${\rm Ext}^1(F,F)$ is $1-\chi(F,F)$. With
$x_{1,\ell},x_{2,\ell}$ the cotangent weights at $X_\ell$, namely $\{s^{-1},t^{-1}\}$, $\{s,s/t\}$ and $\{t,t/s\}$, localization
gives~\cite[Section~4]{vanBree2023}
\begin{equation}\label{TFM}
T_F\mathcal M=1-\sum_{\ell=1}^3\frac{F|_{X_\ell}\,\overline{F|_{X_\ell}}}{(1-x_{1,\ell})(1-x_{2,\ell})}~.
\end{equation}
Along a generic one-parameter subgroup $t=s^\alpha$, $s\to\infty$, let $n_+(F)$ and $n_-(F)$ be the
numbers of weights of $T_F\mathcal M$ that grow and decay, so that $n_++n_-=\dim\mathcal M$, and let ${\rm Ind}\,F=n_+-n_-$. The standard
Bia{\l}ynicki--Birula cell decomposition~\cite{BialynickiBirula} gives the Poincar\'e polynomial as $\sum_F\tilde y^{\,{\rm Ind}\,F}$, in the symmetric
variable $\tilde y$ of~\cite{Beaujard:2020sgs}, with $\tilde y^2=y$.

\paragraph{Localization versus Bia{\l}ynicki--Birula.} Supersymmetric localization gives instead a sum over residues $\sum_FC_F$, where $C_F$ (the equivariant
$\chi_y$-contribution of $F$) is the product of $(1-yw)/(1-w)$ over the weights $w$ of $T_F\mathcal M$. The
two agree for the following reason:
along $t=s^\alpha$, $s\to\infty$, each factor $(1-yw)/(1-w)$ tends to $y$ if $w$ grows and to $1$ if $w$ decays, so that
$C_F\to y^{n_+(F)}$. Since $\sum_FC_F$ does not depend on $(s,t)$ (rigidity of the $\chi_y$-genus of a smooth projective
variety), it equals its limit:
\begin{equation}\label{BBloc}
\sum_FC_F=\sum_Fy^{\,n_+(F)}=\tilde y^{\,\dim\mathcal M}\sum_F\tilde y^{\,{\rm Ind}\,F}~,\qquad y=\tilde y^{\,2}~.
\end{equation}
The limit $s\to0$ counts $n_-$ instead and gives the same polynomial, by Poincar\'e duality. The Bia{\l}ynicki--Birula sum is
thus the specialization of the equivariant localization sum to a generic one-parameter subgroup. The two differ only by the
factor $\tilde y^{\,\dim\mathcal M}$ and the change of variable $y=\tilde y^2$.

For all the tables of~\cite[Appendix~A]{vanBree2023} on $\IP^2$,~\eqref{TFM} gives isolated fixed points, and
$\sum_F\tilde y^{\,{\rm Ind}\,F}$ reproduces the Poincar\'e polynomials of~\cite[Table~2]{Khlaif:2026rnb} and Subsection~\ref{sec:r3data}, in agreement with~\cite[Appendix~A.2]{Beaujard:2020sgs}.

\paragraph{Example: $(r,c_1,c_2)=(2,1,2)$.} Here $\mathcal M^J_{\IP^2}(2,1,2)$ has dimension 4 and Poincar\'e polynomial
$1+2y+3y^2+2y^3+y^4$, i.e., Euler number 9. Its nine
torus-fixed sheaves are, in the order of~\cite[Appendix~A]{vanBree2023}:
\begingroup
\renewcommand{\arraystretch}{1.3}
\begin{longtable}{c|c|c|c}
 & $F|_{X_1}$ & $F|_{X_2}$ & $F|_{X_3}$ \\ \hline
\endhead
$F_1$ & $t^{-1} + 1 + ts^{-1} - t$ & $ 1 + t^{-1}$ & $ 1+s^{-1}$ \\
$F_2$ & $s^{-1} + 1 + st^{-1} - s$ & $ 1 + t^{-1}$ & $ 1+s^{-1}$ \\
$F_3$ & $t^{-1} + s^{-1}$ & $ 1 + s^{-1} + s^{-1}t^{-1} - s^{-2}$ & $ 1+s^{-1}$ \\
$F_4$ & $t^{-1} + s^{-1}$ & $ t^{-1} + s^{-1} + ts^{-1} - ts^{-2}$ & $ 1+s^{-1}$ \\
$F_5$ & $t^{-1} + s^{-1}$ & $ 1 + t^{-1}$ & $ 1 + t^{-1} + s^{-1}t^{-1} - t^{-2}$ \\
$F_6$ & $t^{-1} + s^{-1}$ & $ 1 + t^{-1}$ & $ s^{-1} + st^{-1} + t^{-1} - st^{-2}$ \\
$F_7$ & $st^{-1} + ts^{-1}$ & $ st^{-1} + t$ & $ ts^{-1} + s$ \\
$F_8$ & $s^{-1} + st^{-1}$ & $ t^{-1} + s$ & $ s^{-1} + s$ \\
$F_9$ & $t^{-1} + ts^{-1}$ & $ t + t^{-1}$ & $ t + s^{-1}$ \\
\end{longtable}
\endgroup
The torus acts by $(s,t)\cdot(x:y:z)=(s^{-1}x:t^{-1}y:z)$, with fixed points $X_1=(1:0:0)$, $X_2=(0:1:0)$, $X_3=(0:0:1)$. The
tangent weights at $X_1,X_2,X_3$ are $(s,t)$, $(ts^{-1},s^{-1})$ and $(t^{-1},st^{-1})$. They coincide with the patch characters
$(y_{1,\ell},y_{2,\ell})$ for $(y_1,y_2)=(s,t)$, and the cotangent weights $x_{1,\ell},x_{2,\ell}$ in~\eqref{TFM} are their inverses.
Evaluating~\eqref{TFM} gives:
\begingroup
\renewcommand{\arraystretch}{1.3}
\small
\begin{longtable}{c l c c c c}
\toprule
 & $T_F\mathcal M$ & ${\rm Ind}$ & hull: flux $\vec\sfp$ & residue term & $Q_\ell$\\
\midrule
\endhead
$F_1$ & $s+t+st^{-1}+t^2$ & $2$ & $(1,1,1)$ & $\ell=1$, $(\square,\emptyset)$ & $Q_1=t$\\
$F_2$ & $s+t+s^{-1}t+s^2$ & $4$ & $(1,1,1)$ & $\ell=1$, $(\emptyset,\square)$ & $Q_1=s$\\
$F_3$ & $s^{-1}t+s^{-1}+t+s^{-2}$ & $0$ & $(1,1,1)$ & $\ell=2$, $(\square,\emptyset)$ & $Q_2=s^{-2}$\\
$F_4$ & $s^{-1}t+s^{-1}+t^{-1}+s^{-2}t^2$ & $0$ & $(1,1,1)$ & $\ell=2$, $(\emptyset,\square)$ & $Q_2=s^{-2}t$\\
$F_5$ & $t^{-1}+st^{-1}+s+t^{-2}$ & $-2$ & $(1,1,1)$ & $\ell=3$, $(\emptyset,\square)$ & $Q_3=t^{-2}$\\
$F_6$ & $t^{-1}+st^{-1}+s^{-1}+s^2t^{-2}$ & $-4$ & $(1,1,1)$ & $\ell=3$, $(\square,\emptyset)$ & $Q_3=st^{-2}$\\
$F_7$ & $st^{-1}+s^{-1}t+t^{-1}+s^{-1}$ & $-2$ & $(2,2,1)$ & leading & --\\
$F_8$ & $s+t+s^{-1}t+s^{-1}$ & $2$ & $(2,1,2)$ & leading & --\\
$F_9$ & $s+t+st^{-1}+t^{-1}$ & $0$ & $(1,2,2)$ & leading & --\\
\bottomrule
\end{longtable}
\endgroup
${\rm Ind}$ is computed along $t=s^\alpha$ with $\alpha=\log\pi/\log2$; it takes the values $-4,-2,-2,0,0,0,2,2,4$. Hence
$\sum_i\tilde y^{\,{\rm Ind}\,F_i}=\tilde y^{-4}+2\tilde y^{-2}+3+2\tilde y^2+\tilde y^4$, the $\sfq^2$ coefficient of
$\tilde h_{2,1}$ in~\cite{Beaujard:2020sgs}, i.e., $1+2y+3y^2+2y^3+y^4$ by~\eqref{BBloc}. Each line of the table is
reproduced by the localization formula~\eqref{closed}, as follows.
\begin{itemize}
\item \emph{$F_7,F_8,F_9$: the three locally free sheaves} (all coefficients positive). They are the three stable fluxes with
$c_2=2$, namely $\vec\sfp=(2,2,1),(2,1,2),(1,2,2)$, i.e., the leading $\sfq^2$ terms of their contributions to~\eqref{closed}.
\begin{itemize}
\item The fibers are the Cartan variables at the dual point. For $F_9$, $\vec\sfp=(1,2,2)$, the dual points
$y_{1,\ell}^{\sfp_\ell}y_{2,\ell}^{-\sfp_{\ell+1}}$ are $st^{-2}$, $t^2$ and $(st)^{-1}$. They are exactly the ratios $\varphi_1/\varphi_2$ of the
two monomials of $F_9|_{X_1}=t^{-1}+ts^{-1}$, $F_9|_{X_2}=t+t^{-1}$ and $F_9|_{X_3}=s^{-1}+t$ (first monomial $\varphi_1$).
\item The tangent space can be read off from~\eqref{closed}. At leading order in $\sfq$, $\mathsf Z_\ell=H_\ell=1$. In patch $\ell$,
with $Y=y_{1,\ell}^{\sfp_\ell}y_{2,\ell}^{\sfp_{\ell+1}}$, the factor $T^{\rm adj}_{\sfp_\ell,\sfp_{\ell+1}}$ divided by the pole factor
$(y_{1,\ell}y_{2,\ell})^{\sfp_\ell\sfp_{\ell+1}}(Y^{-1}-Y)$ equals $(1-y)\prod_{w\in R_\ell}(1-yw)/(1-w)$. Here $R_\ell$ is the set of
monomials $y_{1,\ell}^iy_{2,\ell}^j$ with $-\sfp_\ell<i\le\sfp_\ell$, $-\sfp_{\ell+1}<j\le\sfp_{\ell+1}$ and $(i,j)\neq(0,0)$. The weight $w=Y$
comes from $(1+Y)/(Y^{-1}-Y)$, the monomial prefactors cancel, and $(i,j)=(0,0)$ gives the factor $1-y$. The three factors $1-y$
cancel the prefactor $(1-y)^{-3}$, and the one-loop product is $\prod_{M\neq1}[(1-yM)/(1-M)]^{-1}$. The leading term of the flux
is therefore $\prod_{w\in W}(1-yw)/(1-w)$, the equivariant $\chi_y$-contribution of an isolated fixed point with tangent
weights $W$, where, as characters,
\begin{equation}\label{TFMflux}
T_{F_{\vec\sfp}}\mathcal M=\sum_{\ell=1}^3\ \sum_{\substack{-\sfp_\ell<i\le\sfp_\ell,\ -\sfp_{\ell+1}<j\le\sfp_{\ell+1}\\(i,j)\neq(0,0)}}
y_{1,\ell}^{\,i}y_{2,\ell}^{\,j}\;-\!\!\sum_{\substack{M\in A(\vec\sfp)\cup A(-\vec\sfp)\\M\neq1}}\!\!M~.
\end{equation}
The first sum has $4\sfp_\ell\sfp_{\ell+1}-1$ weights per patch: $7+15+7=29$ for $(1,2,2)$. The one-loop sum has
$\chi(\mathcal O(5))+\chi(\mathcal O(-5))-2=21+6-2=25$ weights. The $-2$ removes the trivial character, which occurs once in
$A(\vec\sfp)$ and once in $A(-\vec\sfp)$. These two factors give the double zero of the one-loop factor at $X=1$, which is used up in
taking the residue.\footnote{On
$\IP^2$, $\chi(\mathcal O(m))=\frac12(m+1)(m+2)$ for all $m\in\IZ$, by Riemann--Roch, $\chi(\mathcal O(D))=\chi(\mathcal O)+\frac12D\cdot(D-K)$
with $K=-3H$. The cohomology sits in a single degree: $H^0$, of dimension $\binom{m+2}{2}$, for $m\ge0$; none for $m=-1,-2$;
and $H^2\simeq H^0(\mathcal O(-m-3))^\vee$ for $m\le-3$.}
The difference is the four weights $s+t+st^{-1}+t^{-1}$ of $T_{F_9}\mathcal M$. Equation~\eqref{TFMflux} holds for all seven stable fluxes with $c_2\le3$.
\end{itemize}
\item \emph{$F_1,\dots,F_6$: $T(-1)$ with one point-like instanton.} The hull of each is $F_0=T_{\IP^2}(-1)$, the unique point of
$\mathcal M^J_{\IP^2}(2,1,1)$, with $F_0|_{X_\ell}=t^{-1}+s^{-1}$, $1+t^{-1}$, $1+s^{-1}$ and flux $(1,1,1)$; indeed
$F_i|_{X_\ell}=F_0|_{X_\ell}-Q_\ell(1-x_{1,\ell})(1-x_{2,\ell})$ for $i=1,\dots,6$, with a single monomial $Q_\ell$ at one fixed point. For instance
$F_1|_{X_1}-F_0|_{X_1}=1-t+ts^{-1}-s^{-1}=-t(1-s^{-1})(1-t^{-1})$, so $Q_1=t$. Since $T_{F_0}\mathcal M=0$, the flux $(1,1,1)$ contributes
$C_{F_0}=1$ at $\sfq^1$, and its $\sfq^2$ term in~\eqref{closed} is
\begin{equation}
\sum_{\ell=1}^3[\sfq^1]\,Z^{U(2)}_{\rm inst}[\IC^2_\ell]\big(X_\ell^{\rm dual}\big)~,\qquad X^{\rm dual}_\ell=y_{1,\ell}y_{2,\ell}^{-1}=st^{-1}~,\ t~,\ s^{-1}~.
\end{equation}
The one-instanton fixed points $(\square,\emptyset)$ and $(\emptyset,\square)$ at Cartan variable $X$ have tangent weights
$\{y_{1,\ell},y_{2,\ell},X,y_{1,\ell}y_{2,\ell}X^{-1}\}$ and $\{y_{1,\ell},y_{2,\ell},X^{-1},y_{1,\ell}y_{2,\ell}X\}$. At the dual points these
are \emph{exactly} the six tangent spaces $T_{F_1}\mathcal M,\dots,T_{F_6}\mathcal M$ above. For $\ell=1$, for instance,
$\{s,t,st^{-1},t^2\}$ and $\{s,t,s^{-1}t,s^2\}$ are $T_{F_1}\mathcal M$ and $T_{F_2}\mathcal M$.
\item \emph{Color of the box.} With $F_0|_{X_\ell}=\varphi_1+\varphi_2$ and $\varphi_1/\varphi_2=X^{\rm dual}_\ell$, the box sits in $\lambda_1$ or $\lambda_2$
according to $Q_\ell=y_{1,\ell}y_{2,\ell}\,\varphi_2$ or $y_{1,\ell}y_{2,\ell}\,\varphi_1$. For $F_1$, $\varphi_1=t^{-1}$, $\varphi_2=s^{-1}$ and $Q_1=st\cdot s^{-1}=t$:
$(\square,\emptyset)$.
\end{itemize}
Summing $C_{F_i}=\prod_{w\in T_{F_i}\mathcal M}(1-yw)/(1-w)$ over the nine sheaves gives $1+2y+3y^2+2y^3+y^4$ for any $(s,t)$, the
$\sfq^2$ entry of~\cite[Table~2]{Khlaif:2026rnb}. The nine individual terms of the residue sum are thus the nine fixed points, each with its own
equivariant weight.

\paragraph{Reflexive hulls.} Seven of the rank 2 sheaves with $c_1=1$, $c_2\le3$ are locally free (all coefficients positive).
Every other one is uniquely of the form
\begin{equation}
F'|_{X_\ell}=F|_{X_\ell}-Q_\ell\,(1-x_{1,\ell})(1-x_{2,\ell})~,
\end{equation}
with $F$ locally free (no character twist needed) and $Q_\ell$ the character of the finite-length quotient $F/F'$ at $X_\ell$.
$T(-1)$ ($c_2=1$) is the hull of $6$ sheaves at $c_2=2$ (one point-like instanton at one of the three fixed points, in two ways)
and of $27$ at $c_2=3$: 15 with length 2 at one point (5 per point, as many as pairs of Young diagrams of total size 2), and 12 with
length 1 at two points (4 per pair). Each of the three locally free sheaves at $c_2=2$ is the hull of 6 sheaves at $c_2=3$. Together
with the three locally free sheaves at $c_2=3$, this accounts for all $9$ and $48$ fixed points.

\paragraph{Matching with the residues.} Let $C_F$ be as in~\eqref{BBloc}, with $(y_1,y_2)=(s,t)$. Then the patch characters $(y_{1,\ell},y_{2,\ell})$ of Subsection~\ref{sec:s1} are the tangent weights at
$X_\ell$. We find:
\begin{enumerate}
\item For each of the seven stable fluxes $\vec\sfp=(1,1,1)$, $(1,2,2)$, $(1,3,3)$ and permutations, the
contribution of~\eqref{closed} to $\mathcal Z_1[\IP^2]$, as a series in $\sfq$ through $\sfq^3$, equals $\sum C_{F'}$ over the
fixed sheaves $F'$ whose hull is the locally free $F_{\vec\sfp}$. With $(y_1,y_2)=(s,t)^{-1}$ the same holds with
$w\to w^{-1}$; no other assignment works.
\item  For each locally free $F_{\vec\sfp}$ and each $\ell$, $F|_{X_\ell}=\varphi_1+\varphi_2$ with
$\varphi_1/\varphi_2=y_{1,\ell}^{\sfp_\ell}y_{2,\ell}^{-\sfp_{\ell+1}}$. This is exactly the Cartan variable $X=x_1/x_2$ at the dual point where
$H_\ell$ is evaluated in~\eqref{closed}: the fibers of the fixed bundle are the $U(2)$ Cartan variables at the pole.
\item Writing $Z_{\rm inst}[\IC^2_\ell](X_\ell^{\rm dual})=\sum_{(\lambda_1,\lambda_2)}\sfq^{|\lambda|}\prod_w(1-yw)/(1-w)$,
 each of the 51 non-locally-free sheaves $F'$ matches \emph{exactly one} term of
$\prod_\ell Z_{\rm inst}[\IC^2_\ell](X^{\rm dual}_\ell)$. That term equals $C_{F'}/C_{F_{\vec\sfp}}$, and the sizes of its diagrams are the lengths of $Q_\ell$.
No spurious denominators occur through instanton number 2.
\item In all $3\times51$ cases, the monomial quotients are given by Young diagrams, 
\begin{equation}
Q_\ell=\det T_{X_\ell}\Big(\varphi_2\!\!\sum_{(i,j)\in\lambda_1}\!\!+\,\varphi_1\!\!\sum_{(i,j)\in\lambda_2}\Big)\,y_{1,\ell}^{\,i-1}y_{2,\ell}^{\,j-1}~,
\end{equation}
with $(i,j)$ the (row, column) of a box and $\det T_{X_\ell}=y_{1,\ell}y_{2,\ell}$.
\end{enumerate}
So, for $\IP^2$, rank 2, $c_1=1$ and $c_2\le3$, the residue of a stable flux orbit of~\cite{Khlaif:2026rnb} coincides with the equivariant $\chi_y$
localization sum over the torus-fixed sheaves with that reflexive hull. The one-loop factor and the pole factors of~\eqref{closed}
build $T_{F_{\vec\sfp}}\mathcal M$, and the Young diagrams of the instanton factors at the dual points are the monomial
quotients $F_{\vec\sfp}\to Q$ of the point-like instantons.

\paragraph{The reverse direction: toric fixed points of $\mathcal M^J_{\IP^2}(2,1,3)$ from the residues.} The matching above started
from the sheaves tabulated in~\cite{vanBree2023}. Going the other way,
we now construct the fixed points for $c_2=3$ by inspecting the residue computation, and compare with~\cite[Appendix~A]{vanBree2023} 
only at the end.
\begin{enumerate}
\item \emph{Residue terms.} By~\eqref{closed}, $[\sfq^3]\mathcal Z_1[\IP^2]$ is a sum over the seven stable fluxes with
$c_2(\vec\sfp)\le3$ and over the Young-diagram terms of $\prod_\ell Z^{U(2)}_{\rm inst}[\IC^2_\ell](X^{\rm dual}_\ell)$ of total size
$3-c_2(\vec\sfp)$. This gives $48$ terms:
\begin{itemize}
\item $27$ for $(1,1,1)$ with two boxes: $5$ pairs of diagrams of size 2 at one of three patches, or one box at each of two
patches in $4$ ways;
\item $6$ for each of $(1,2,2),(2,1,2),(2,2,1)$, with one box;
\item the leading terms of $(1,3,3),(3,1,3),(3,3,1)$.
\end{itemize}
Each term is $\prod_{w\in W}(1-yw)/(1-w)$, where $W$ is the sum of $T_{F_{\vec\sfp}}\mathcal M$ of~\eqref{TFMflux} and the Nekrasov
tangent weights at the dual points. In all 48 cases, $W$ consists of 8 weights with positive multiplicity and none trivial. It is
therefore the tangent space of an isolated fixed point of the 8-dimensional moduli space. Summed flux by flux, the terms reproduce the
residues. Along $t=s^\alpha$, the indices of the $W$ give
\begin{equation}
\sum\tilde y^{\,{\rm Ind}}=\tilde y^{\pm8}+2\tilde y^{\pm6}+6\tilde y^{\pm4}+9\tilde y^{\pm2}+12~,
\end{equation}
the Betti numbers $1,2,6,9,12$ of $\mathcal M^J_{\IP^2}(2,1,3)$~\cite[Table~2]{Khlaif:2026rnb}.
\item \emph{Sheaves.} For the hull, we use Klyachko's description with $v_\ell=\sfp_\ell$. At $X_\ell$, the two lines $P_\ell\neq P_{\ell+1}$
split the fiber, and
\begin{equation}\label{klyhull}
F_{\vec\sfp}|_{X_\ell}=\Lambda_\ell\,\big(y_{1,\ell}^{\sfp_\ell}+y_{2,\ell}^{\sfp_{\ell+1}}\big)\equiv \varphi_{1,\ell}+\varphi_{2,\ell}
~,\qquad
\Lambda_\ell=y_{1,\ell}^{A_\ell}y_{2,\ell}^{A_{\ell+1}}~,
\end{equation}
where $A\in\IZ^3$ and $\sum_\ell(2A_\ell+\sfp_\ell)=-1$ fixes $c_1$, in the convention where
$\chi_T(F)=\sum_\ell F|_{X_\ell}/((1-x_{1,\ell})(1-x_{2,\ell}))$. The ratio $\varphi_{1,\ell}/\varphi_{2,\ell}
$ is the dual point, as found for
$(2,1,2)$. A term with diagrams $(\lambda_1,\lambda_2)$ at patch $\ell$ replaces $F_{\vec\sfp}|_{X_\ell}$ by
$F_{\vec\sfp}|_{X_\ell}-Q_\ell(1-x_{1,\ell})(1-x_{2,\ell})$, a monomial-ideal quotient. We did not assume the form of $Q_\ell$. Instead, we
tried the twelve natural choices: the color assignment $\lambda_{1,2}\leftrightarrow c_{1,2}$ or $c_{2,1}$, times the box
monomials $y_{1,\ell}^{\pm(i-1)}y_{2,\ell}^{\pm(j-1)}$, $y_{1,\ell}^{\pm i}y_{2,\ell}^{\pm j}$ and two transposes. Exactly two of them
make the tangent space~\eqref{TFM} equal to $W$ for all 48 terms:
\begin{equation}\label{Qtwo}
\begin{aligned}
&{\rm (a)}\quad Q_\ell=y_{1,\ell}y_{2,\ell}\Big(\varphi_{2,\ell}
\!\!\sum_{(i,j)\in\lambda_1}\!\!+\,\varphi_{1,\ell}\!\!\sum_{(i,j)\in\lambda_2}\Big)
y_{1,\ell}^{\,i-1}y_{2,\ell}^{\,j-1}~,\\
&{\rm (b)}\quad Q_\ell=\Big(\varphi_{1,\ell}\!\!\sum_{(i,j)\in\lambda_1}\!\!+\,\varphi_{2,\ell}
\!\!\sum_{(i,j)\in\lambda_2}\Big)x_{1,\ell}^{\,i-1}x_{2,\ell}^{\,j-1}~.
\end{aligned}
\end{equation}
At every fixed point, (a) is the complex conjugate of (b) times $\det F_{\vec\sfp}|_{X_\ell}=\varphi_{1,\ell}\varphi_{2,\ell}
$. In other words, (a) is
the class of $R\mathcal Hom(F',\det F_{\vec\sfp})$ when (b) is that of $F'$. The two agree on locally free sheaves, where
$F^\vee\otimes\det F\simeq F$. They have the same $T_F\mathcal M$, since~\eqref{TFM} only involves $F|_{X_i}\overline{F|_{X_i}}$. The
residue cannot distinguish them. It also leaves an overall character $F\mapsto mF$ per hull unfixed, i.e., the choice of
$A$ with given $\sum_\ell A_\ell$.
\item \emph{Comparison.} With (a), each of the 48 derived classes equals exactly one entry of~\cite[Appendix~A]{vanBree2023}
up to a character, bijectively. The character is the same for all sheaves with a given hull. The normalization of~\cite{vanBree2023} corresponds to
$A=(-1,-1,0)$ for $(1,1,1)$, $A=(-1,-1,-1)$ for the three fluxes of type $(1,2,2)$, and $A_\ell=1-\sfp_\ell$ for those of type
$(1,3,3)$. With these choices all 48 entries agree identically. With (b), only the three locally free ones do.
Table~\ref{tab:vb213} lists the result in the order of~\cite{vanBree2023}, with the residue term attached to each sheaf.
\end{enumerate}
Thus the residue computation reconstructs the table of~\cite{vanBree2023} for $(2,1,3)$. It gives the sheaves, their tangent spaces
and their indices, up to an equivariant twist and up to the duality $F\mapsto R\mathcal Hom(F,\det F)$, both of which are invisible
in~\eqref{TFM}. The hull
structure of the previous paragraph, 27 sheaves on $T_{\IP^2}(-1)$, $3\times6$ on the bundles with $c_2=2$ and three locally free,
is read off directly from the fluxes.

{\footnotesize
\setlength\tabcolsep{3pt}
\renewcommand{\arraystretch}{1.25}
\begin{longtable}{>{\raggedright\arraybackslash}p{0.7cm} >{\raggedright\arraybackslash}p{2.5cm}
>{\raggedright\arraybackslash}p{3.75cm} >{\raggedright\arraybackslash}p{3.75cm} >{\raggedright\arraybackslash}p{3.75cm} r}
\caption{The 48 torus-fixed points of $\mathcal M^J_{\IP^2}(2,1,3)$ reconstructed from the residues, with convention (a)
of~\eqref{Qtwo} and the normalization of each hull of~\cite{vanBree2023}. The numbering $F_n$ is that of~\cite[Appendix~A]{vanBree2023},
and every entry coincides with it. The residue term is given by the hull flux $\vec\sfp$ and, for each patch $\ell$ carrying
point-like instantons, by $[\lambda_1|\lambda_2]_\ell$, with partitions written as row lengths ($\cdot$ is empty). ${\rm Ind}$ is
computed from $W$ along $t=s^\alpha$, $\alpha=\log\pi/\log2$.}\label{tab:vb213}\\
\toprule
 & residue term & $F|_{X_1}$ & $F|_{X_2}$ & $F|_{X_3}$ & Ind\\
\midrule
\endfirsthead
\toprule
 & residue term & $F|_{X_1}$ & $F|_{X_2}$ & $F|_{X_3}$ & Ind\\
\midrule
\endhead
\bottomrule
\endfoot
$F_{1}$ & $(1,1,1)$ $[1|1]_1$ & $st^{-1}+2+s^{-1}t-s-t$ & $1+t^{-1}$ & $1+s^{-1}$ & $8$\\
$F_{2}$ & $(1,1,1)$ $[2|\cdot]_1$ & $s^{-1}t^{2}+1+t^{-1}-t^{2}$ & $1+t^{-1}$ & $1+s^{-1}$ & $2$\\
$F_{3}$ & $(1,1,1)$ $[\cdot|11]_1$ & $s^{2}t^{-1}+1+s^{-1}-s^{2}$ & $1+t^{-1}$ & $1+s^{-1}$ & $6$\\
$F_{4}$ & $(1,1,1)$ $[11|\cdot]_1$ & $s+s^{-1}t+t^{-1}-st$ & $1+t^{-1}$ & $1+s^{-1}$ & $4$\\
$F_{5}$ & $(1,1,1)$ $[\cdot|2]_1$ & $t+st^{-1}+s^{-1}-st$ & $1+t^{-1}$ & $1+s^{-1}$ & $4$\\
$F_{6}$ & $(1,1,1)$ $[1|1]_2$ & $t^{-1}+s^{-1}$ & $s^{-1}t+2s^{-1}+s^{-1}t^{-1}-s^{-2}t-s^{-2}$ & $1+s^{-1}$ & $0$\\
$F_{7}$ & $(1,1,1)$ $[\cdot|11]_2$ & $t^{-1}+s^{-1}$ & $s^{-2}t^{2}+t^{-1}+s^{-1}-s^{-3}t^{2}$ & $1+s^{-1}$ & $0$\\
$F_{8}$ & $(1,1,1)$ $[2|\cdot]_2$ & $t^{-1}+s^{-1}$ & $1+s^{-1}+s^{-2}t^{-1}-s^{-3}$ & $1+s^{-1}$ & $0$\\
$F_{9}$ & $(1,1,1)$ $[11|\cdot]_2$ & $t^{-1}+s^{-1}$ & $1+s^{-2}t+s^{-1}t^{-1}-s^{-3}t$ & $1+s^{-1}$ & $0$\\
$F_{10}$ & $(1,1,1)$ $[\cdot|2]_2$ & $t^{-1}+s^{-1}$ & $s^{-1}t+t^{-1}+s^{-2}-s^{-3}t$ & $1+s^{-1}$ & $0$\\
$F_{11}$ & $(1,1,1)$ $[2|\cdot]_3$ & $t^{-1}+s^{-1}$ & $1+t^{-1}$ & $s^{2}t^{-2}+t^{-1}+s^{-1}-s^{2}t^{-3}$ & $-8$\\
$F_{12}$ & $(1,1,1)$ $[1|1]_3$ & $t^{-1}+s^{-1}$ & $1+t^{-1}$ & $st^{-1}+2t^{-1}+s^{-1}t^{-1}-st^{-2}-t^{-2}$ & $-6$\\
$F_{13}$ & $(1,1,1)$ $[\cdot|11]_3$ & $t^{-1}+s^{-1}$ & $1+t^{-1}$ & $1+t^{-1}+s^{-1}t^{-2}-t^{-3}$ & $-2$\\
$F_{14}$ & $(1,1,1)$ $[\cdot|2]_3$ & $t^{-1}+s^{-1}$ & $1+t^{-1}$ & $1+st^{-2}+s^{-1}t^{-1}-st^{-3}$ & $-4$\\
$F_{15}$ & $(1,1,1)$ $[11|\cdot]_3$ & $t^{-1}+s^{-1}$ & $1+t^{-1}$ & $st^{-1}+s^{-1}+t^{-2}-st^{-3}$ & $-4$\\
$F_{16}$ & $(1,1,1)$ $[\cdot|1]_1[\cdot|1]_2$ & $st^{-1}+1+s^{-1}-s$ & $s^{-1}t+t^{-1}+s^{-1}-s^{-2}t$ & $1+s^{-1}$ & $4$\\
$F_{17}$ & $(1,1,1)$ $[\cdot|1]_1[1|\cdot]_2$ & $st^{-1}+1+s^{-1}-s$ & $1+s^{-1}+s^{-1}t^{-1}-s^{-2}$ & $1+s^{-1}$ & $4$\\
$F_{18}$ & $(1,1,1)$ $[\cdot|1]_1[1|\cdot]_3$ & $st^{-1}+1+s^{-1}-s$ & $1+t^{-1}$ & $st^{-1}+t^{-1}+s^{-1}-st^{-2}$ & $0$\\
$F_{19}$ & $(1,1,1)$ $[\cdot|1]_1[\cdot|1]_3$ & $st^{-1}+1+s^{-1}-s$ & $1+t^{-1}$ & $1+t^{-1}+s^{-1}t^{-1}-t^{-2}$ & $2$\\
$F_{20}$ & $(1,1,1)$ $[1|\cdot]_1[\cdot|1]_2$ & $1+s^{-1}t+t^{-1}-t$ & $s^{-1}t+t^{-1}+s^{-1}-s^{-2}t$ & $1+s^{-1}$ & $2$\\
$F_{21}$ & $(1,1,1)$ $[1|\cdot]_1[1|\cdot]_2$ & $1+s^{-1}t+t^{-1}-t$ & $1+s^{-1}+s^{-1}t^{-1}-s^{-2}$ & $1+s^{-1}$ & $2$\\
$F_{22}$ & $(1,1,1)$ $[1|\cdot]_1[1|\cdot]_3$ & $1+s^{-1}t+t^{-1}-t$ & $1+t^{-1}$ & $st^{-1}+t^{-1}+s^{-1}-st^{-2}$ & $-2$\\
$F_{23}$ & $(1,1,1)$ $[1|\cdot]_1[\cdot|1]_3$ & $1+s^{-1}t+t^{-1}-t$ & $1+t^{-1}$ & $1+t^{-1}+s^{-1}t^{-1}-t^{-2}$ & $0$\\
$F_{24}$ & $(1,1,1)$ $[\cdot|1]_2[1|\cdot]_3$ & $t^{-1}+s^{-1}$ & $s^{-1}t+t^{-1}+s^{-1}-s^{-2}t$ & $st^{-1}+t^{-1}+s^{-1}-st^{-2}$ & $-4$\\
$F_{25}$ & $(1,1,1)$ $[\cdot|1]_2[\cdot|1]_3$ & $t^{-1}+s^{-1}$ & $s^{-1}t+t^{-1}+s^{-1}-s^{-2}t$ & $1+t^{-1}+s^{-1}t^{-1}-t^{-2}$ & $-2$\\
$F_{26}$ & $(1,1,1)$ $[1|\cdot]_2[1|\cdot]_3$ & $t^{-1}+s^{-1}$ & $1+s^{-1}+s^{-1}t^{-1}-s^{-2}$ & $st^{-1}+t^{-1}+s^{-1}-st^{-2}$ & $-4$\\
$F_{27}$ & $(1,1,1)$ $[1|\cdot]_2[\cdot|1]_3$ & $t^{-1}+s^{-1}$ & $1+s^{-1}+s^{-1}t^{-1}-s^{-2}$ & $1+t^{-1}+s^{-1}t^{-1}-t^{-2}$ & $-2$\\
$F_{28}$ & $(2,2,1)$ $[\cdot|1]_1$ & $s^{2}t^{-1}+s+s^{-1}t-s^{2}$ & $t+st^{-1}$ & $s+s^{-1}t$ & $2$\\
$F_{29}$ & $(2,2,1)$ $[1|\cdot]_1$ & $t+s^{-1}t^{2}+st^{-1}-t^{2}$ & $t+st^{-1}$ & $s+s^{-1}t$ & $0$\\
$F_{30}$ & $(2,2,1)$ $[1|\cdot]_2$ & $st^{-1}+s^{-1}t$ & $t+1+t^{-1}-s^{-1}$ & $s+s^{-1}t$ & $-2$\\
$F_{31}$ & $(2,2,1)$ $[\cdot|1]_2$ & $st^{-1}+s^{-1}t$ & $s^{-1}t^{2}+st^{-1}+s^{-1}t-s^{-2}t^{2}$ & $s+s^{-1}t$ & $-2$\\
$F_{32}$ & $(2,2,1)$ $[\cdot|1]_3$ & $st^{-1}+s^{-1}t$ & $t+st^{-1}$ & $s+1+s^{-1}-t^{-1}$ & $-4$\\
$F_{33}$ & $(2,2,1)$ $[1|\cdot]_3$ & $st^{-1}+s^{-1}t$ & $t+st^{-1}$ & $s^{2}t^{-1}+st^{-1}+s^{-1}t-s^{2}t^{-2}$ & $-6$\\
$F_{34}$ & $(2,1,2)$ $[1|\cdot]_1$ & $st^{-1}+1+s^{-1}t-t$ & $s+t^{-1}$ & $s+s^{-1}$ & $6$\\
$F_{35}$ & $(2,1,2)$ $[\cdot|1]_1$ & $s^{2}t^{-1}+s+s^{-1}-s^{2}$ & $s+t^{-1}$ & $s+s^{-1}$ & $4$\\
$F_{36}$ & $(2,1,2)$ $[1|\cdot]_2$ & $st^{-1}+s^{-1}$ & $s+s^{-1}+s^{-1}t^{-1}-s^{-2}$ & $s+s^{-1}$ & $2$\\
$F_{37}$ & $(2,1,2)$ $[\cdot|1]_2$ & $st^{-1}+s^{-1}$ & $t+1+t^{-1}-s^{-1}t$ & $s+s^{-1}$ & $2$\\
$F_{38}$ & $(2,1,2)$ $[\cdot|1]_3$ & $st^{-1}+s^{-1}$ & $s+t^{-1}$ & $s+t^{-1}+s^{-1}t^{-1}-t^{-2}$ & $0$\\
$F_{39}$ & $(2,1,2)$ $[1|\cdot]_3$ & $st^{-1}+s^{-1}$ & $s+t^{-1}$ & $s^{2}t^{-1}+st^{-1}+s^{-1}-s^{2}t^{-2}$ & $-2$\\
$F_{40}$ & $(1,2,2)$ $[\cdot|1]_1$ & $st^{-1}+1+s^{-1}t-s$ & $t+t^{-1}$ & $t+s^{-1}$ & $4$\\
$F_{41}$ & $(1,2,2)$ $[1|\cdot]_1$ & $t+s^{-1}t^{2}+t^{-1}-t^{2}$ & $t+t^{-1}$ & $t+s^{-1}$ & $2$\\
$F_{42}$ & $(1,2,2)$ $[\cdot|1]_2$ & $s^{-1}t+t^{-1}$ & $s^{-1}t^{2}+s^{-1}t+t^{-1}-s^{-2}t^{2}$ & $t+s^{-1}$ & $0$\\
$F_{43}$ & $(1,2,2)$ $[1|\cdot]_2$ & $s^{-1}t+t^{-1}$ & $t+s^{-1}+s^{-1}t^{-1}-s^{-2}$ & $t+s^{-1}$ & $0$\\
$F_{44}$ & $(1,2,2)$ $[1|\cdot]_3$ & $s^{-1}t+t^{-1}$ & $t+t^{-1}$ & $s+1+s^{-1}-st^{-1}$ & $-2$\\
$F_{45}$ & $(1,2,2)$ $[\cdot|1]_3$ & $s^{-1}t+t^{-1}$ & $t+t^{-1}$ & $t+t^{-1}+s^{-1}t^{-1}-t^{-2}$ & $-2$\\
$F_{46}$ & $(3,3,1)$ & $st^{-2}+s^{-2}t$ & $s^{-1}t+st^{-2}$ & $st^{-1}+s^{-2}t$ & $-4$\\
$F_{47}$ & $(3,1,3)$ & $s+s^{-2}t$ & $st+s^{-1}$ & $st+s^{-2}t$ & $2$\\
$F_{48}$ & $(1,3,3)$ & $t+st^{-2}$ & $st+st^{-2}$ & $st+t^{-1}$ & $0$\\
\end{longtable}
}

\section{Torus-fixed points on \texorpdfstring{$\IF_0$}{F0} and \texorpdfstring{$\IF_1$}{F1} at \texorpdfstring{$c_2=2$}{c2=2}}\label{app:Fnfixed}\label{app:Fn}

\subsection{\texorpdfstring{$\IF_0$}{F0}}\label{sec:F0fixed}

\paragraph{Method.} We construct the fixed points from the flux orbits, as for $\IP^2$ in Appendix~\ref{app:P2fixed}, and compare
with~\cite[Appendix~A]{vanBree2023} only at the end. An orbit with representative
$\vec\sfp\in\IZ^4_{\ge0}$ gives the Klyachko data $v_\ell=\sfp_\ell$ of a rank 2 equivariant bundle. Its filtration points
$P_\ell\in\IP^1$, for $v_\ell>0$, are grouped into $k\ge3$ distinct points, with (semi)stability
$2\sum_{\ell\in G}\beta_\ell v_\ell<\vec\beta\cdot\vec v$ ($\le$) for each group $G$. For $k=3$ the bundle is unique; for $k=4$ the
cross-ratio gives a one-parameter family. At the fixed point of patch $\ell$ the fiber is $y_{1,\ell}^{v_\ell}+y_{2,\ell}^{v_{\ell+1}}$
if $P_\ell\neq P_{\ell+1}$, and $y_{1,\ell}^{v_\ell}y_{2,\ell}^{v_{\ell+1}}+1$ if $P_\ell=P_{\ell+1}$; in the latter case $c_2$ drops by
$v_\ell v_{\ell+1}$, as in Kool's types. Point-like instantons are added by rule (a) of~\eqref{Qtwo}. The tangent space follows
from~\eqref{TFM} with the cotangent weights $(y_{1,\ell}^{-1},y_{2,\ell}^{-1})$. The dictionary with~\cite{vanBree2023} is $(y_1,y_2)=(s,t)$:
patches $1,2,3,4$ in~\cite{Khlaif:2026rnb} are the fixed points $X_1,X_4,X_3,X_2$ there, and the weights listed at $X_i$ are the $x_{1,i},x_{2,i}$
of~\eqref{TFM}. For each orbit we compare its residue at $\sfq^{2}$ with $\sum C_F$ over the fixed points with $v=\vec\sfp$, for generic $(y_1,y_2,y)$.

\paragraph{\underline{$c_1=(1,0)$, i.e., $\Delta=F$.}} At $J=c_1(S)$, which lies in the chamber of the polarization $H=3F+5Z$ of~\cite{vanBree2023} (where $Z$ denotes our base curve $C$), there are 22 fixed
points, all isolated: each $T_F\mathcal M$ consists of 5 weights with positive multiplicity, none trivial. They come from six orbits:
\begin{itemize}
\item $(0,1,1,1)$ and $(1,1,0,1)$, the two bundles with $c_2=1$ (adjacent points coincide), each with one point-like instanton at one
of the four fixed points, in two colors: $2\times8$;
\item the bundles $(0,2,1,2)$ and $(1,2,0,2)$, and two bundles each for $(1,1,2,1)$ and $(2,1,1,1)$, which differ by the pair of
coinciding points.
\end{itemize}
Each orbit residue equals the sum of its $C_F$. The indices give the Betti numbers $1,3,7,7,3,1$. Each derived class equals
exactly one entry of the corresponding table of~\cite{vanBree2023}, up to a line-bundle twist, and all 22 entries are hit.
Table~\ref{tab:F0c10} in Appendix~\ref{app:Fn} lists them in the same order.\footnote{In the arXiv version of~\cite{vanBree2023}, four of these entries
(rows 3, 4, 11, 12) lack the leading minus sign at $X_1$, e.g.\ $st+s+t+s^{-1}t$ for $-st+s+t+s^{-1}t$. The published version
has the signs.} In the chamber
$\frac14<\boldsymbol a/\boldsymbol b<\frac12$ ($H=2F+7Z$) the same construction gives the six bundles of~\cite{vanBree2023}. At $c_2=1$ we find
two isolated bundles with one-dimensional tangent spaces, $s^{-1}$ and $s$. The table of~\cite{vanBree2023} for $\IF_0$ labeled
$(\Delta,c_2)=(F,1)$ instead coincides with the one for $\IF_1$ with the same labels; its entries do not give a Laurent
polynomial in~\eqref{TFM} for $\IF_0$.

\paragraph{\underline{$c_1=(1,1)$, i.e., $\Delta=F+Z$.}} In each adjacent chamber, there are four isolated fixed points, all locally free. They
are exactly the two tables of~\cite{vanBree2023}, $H=5F+2Z$ for $J\cdot(F-Z)<0$ and $H=2F+5Z$ for $J\cdot(F-Z)>0$
(Tables~\ref{tab:F0c11p} and~\ref{tab:F0c11m}). The bundles of the two chambers lie in different orbits, $(1,0,2,1)$, $(1,1,2,0)$,
$(2,0,1,1)$, $(2,1,1,0)$ and $(0,1,1,2)$, $(0,2,1,1)$, $(1,1,0,2)$, $(1,2,0,1)$. Their tangent spaces are nevertheless the same
four, $st+s+t$, $t+s^{-1}t+s^{-1}$, $s+st^{-1}+t^{-1}$, $t^{-1}+s^{-1}+s^{-1}t^{-1}$. These are the tangent spaces at the fixed
points of $\IP^3$ with torus weights $(1,s,t,st)$. At $J=c_1(S)$ all eight bundles are strictly $\mu$-semistable, and the residue
gives each of them weight $\frac12$. All fixed points are isolated.

The Gieseker moduli space at $J=c_1(S)$ has different fixed points. Its stable objects with $c_2=2$ include the non-locally-free
sheaves $E=\ker\big(\mathcal O(F)\oplus\mathcal O(Z)\to\mathcal O_p\big)$ with both components non-zero. Their subsheaves
$\mathcal O(F)\otimes I_p$ and $\mathcal O(Z)\otimes I_p$ have smaller reduced Hilbert polynomial, and they contain neither
$\mathcal O(F)$ nor $\mathcal O(Z)$. For $p$ a fixed point, $E$ is fixed (rows A1--A4 of Table~\ref{tab:F0c11m}). Its tangent space
is again one of the four above, so these are four isolated fixed points with the same $\chi_y$ contributions. Their hull is
split, with Klyachko data such as $(0,0,1,1)$, which has no residue. The residue sum at $J=c_1(S)$ is the average of the two
chambers, not the sum over these four sheaves, although the two agree.

{\footnotesize\renewcommand{\arraystretch}{1.12}\setlength{\tabcolsep}{6pt}
\begin{longtable}{r l l l l c}
\caption{Torus-fixed points of $\mathcal M_{\IF_0}(2,F+Z,2)$ for $J\cdot(F-Z)<0$.}\label{tab:F0c11p}\\
\toprule
& $F|_{X_1}$ & $F|_{X_2}$ & $F|_{X_3}$ & $F|_{X_4}$ & vB\\
& \multicolumn{4}{l}{\quad $T_F\mathcal M$; Ind; hull $(v_1,v_2,v_3,v_4)$; point-like instanton} &\\
\midrule\endfirsthead
\multicolumn{6}{l}{Table~\thetable\ (continued)}\\
\toprule
& $F|_{X_1}$ & $F|_{X_2}$ & $F|_{X_3}$ & $F|_{X_4}$ & vB\\
\midrule\endhead
1 & $s+s^{-1}$ & $st+s^{-1}$ & $s+t$ & $s+1$ & 1\\
& \multicolumn{4}{l}{\quad $t^{-1}+s^{-1}+s^{-1}t^{-1}$; \ Ind $-3$; \ (2,0,1,1); \ --} &\\[2pt]
2 & $st^{-1}+s^{-1}$ & $s+s^{-1}$ & $s+1$ & $s+t^{-1}$ & 2\\
& \multicolumn{4}{l}{\quad $t+s^{-1}t+s^{-1}$; \ Ind $1$; \ (2,1,1,0); \ --} &\\[2pt]
3 & $st^{-1}+1$ & $s+1$ & $s^{2}+1$ & $s^{2}+t^{-1}$ & 3\\
& \multicolumn{4}{l}{\quad $st+s+t$; \ Ind $3$; \ (1,1,2,0); \ --} &\\[2pt]
4 & $s+1$ & $st+1$ & $s^{2}+t$ & $s^{2}+1$ & 4\\
& \multicolumn{4}{l}{\quad $s+st^{-1}+t^{-1}$; \ Ind $-1$; \ (1,0,2,1); \ --} &\\[2pt]
\bottomrule
\end{longtable}}
{\footnotesize\renewcommand{\arraystretch}{1.12}\setlength{\tabcolsep}{6pt}
\begin{longtable}{r l l l l c}
\caption{Torus-fixed points of $\mathcal M_{\IF_0}(2,F+Z,2)$ for $J\cdot(F-Z)>0$, and at $J=-K$.}\label{tab:F0c11m}\\
\toprule
& $F|_{X_1}$ & $F|_{X_2}$ & $F|_{X_3}$ & $F|_{X_4}$ & vB\\
& \multicolumn{4}{l}{\quad $T_F\mathcal M$; Ind; hull $(v_1,v_2,v_3,v_4)$; point-like instanton} &\\
\midrule\endfirsthead
\multicolumn{6}{l}{Table~\thetable\ (continued)}\\
\toprule
& $F|_{X_1}$ & $F|_{X_2}$ & $F|_{X_3}$ & $F|_{X_4}$ & vB\\
\midrule\endhead
1 & $1+s^{-1}t$ & $t^{2}+s^{-1}$ & $t^{2}+1$ & $t+1$ & 1\\
& \multicolumn{4}{l}{\quad $st+s+t$; \ Ind $3$; \ (1,1,0,2); \ --} &\\[2pt]
2 & $t+t^{-1}$ & $t+1$ & $s+t$ & $st+t^{-1}$ & 2\\
& \multicolumn{4}{l}{\quad $t^{-1}+s^{-1}+s^{-1}t^{-1}$; \ Ind $-3$; \ (0,2,1,1); \ --} &\\[2pt]
3 & $t+1$ & $t^{2}+1$ & $t^{2}+s$ & $st+1$ & 3\\
& \multicolumn{4}{l}{\quad $t+s^{-1}t+s^{-1}$; \ Ind $1$; \ (0,1,1,2); \ --} &\\[2pt]
4 & $s^{-1}t+t^{-1}$ & $t+s^{-1}$ & $t+1$ & $t+t^{-1}$ & 4\\
& \multicolumn{4}{l}{\quad $s+st^{-1}+t^{-1}$; \ Ind $-1$; \ (1,2,0,1); \ --} &\\[2pt]
\midrule
\multicolumn{6}{l}{At $J=-K$: $E=\ker\big(\mathcal O(F)\oplus\mathcal O(Z)\to\mathcal O_p\big)$, $p$ a fixed point}\\
A1 & $-st+s+t+1$ & $1+t^{-1}$ & $t^{-1}+s^{-1}$ & $1+s^{-1}$ & \\
& \multicolumn{4}{l}{\quad $st+s+t$; \ Ind $3$; \ (0,0,1,1) split; \ $X_{1}$: mixed} &\\[2pt]
A2 & $t+1$ & $s-st^{-1}+1+t^{-1}$ & $1+s^{-1}$ & $t+s^{-1}$ & \\
& \multicolumn{4}{l}{\quad $s+st^{-1}+t^{-1}$; \ Ind $-1$; \ (0,1,1,0) split; \ $X_{2}$: mixed} &\\[2pt]
A3 & $s+t$ & $s+1$ & $1+t^{-1}+s^{-1}-s^{-1}t^{-1}$ & $t+1$ & \\
& \multicolumn{4}{l}{\quad $t^{-1}+s^{-1}+s^{-1}t^{-1}$; \ Ind $-3$; \ (1,1,0,0) split; \ $X_{3}$: mixed} &\\[2pt]
A4 & $s+1$ & $s+t^{-1}$ & $1+t^{-1}$ & $t+1-s^{-1}t+s^{-1}$ & \\
& \multicolumn{4}{l}{\quad $t+s^{-1}t+s^{-1}$; \ Ind $1$; \ (1,0,0,1) split; \ $X_{4}$: mixed} &\\[2pt]
\bottomrule
\end{longtable}}

\subsection{\texorpdfstring{$\IF_1$}{F1}}\label{sec:F1fixed}

We use the construction of Appendix~\ref{sec:F0fixed}, at $J=c_1(S)$.

\begin{itemize}
\item $c_1=(1,1)$, i.e., $c_1=F+C_+=2F+C$, dimension 2: three isolated fixed points, from the orbits $(1,0,2,1)$, $(1,1,1,0)$ and
$(2,0,1,1)$ (Table~\ref{tab:F1c11}). Up to a line-bundle twist, which takes $(c_1,c_2)=(2F+C,2)$ to $(C,1)$, they are the table
of~\cite{vanBree2023} for $(\Delta,c_2)=(Z,1)$, entry by entry.
\item $c_1=(0,1)$, i.e., $c_1=C_+=F+Z$, dimension 4: thirteen isolated fixed points (Table~\ref{tab:F1c01}). Eight come from the
unique bundle with $c_2=1$, which is the table of~\cite{vanBree2023} for $(F+Z,1)$, with one point-like instanton. The other five are bundles from
the orbits $(1,1,2,2)$, $(1,2,1,1)$ (two), $(2,0,2,1)$ and $(2,1,1,2)$. The indices give $1,3,5,3,1$.
\item $c_1=(1,0)$, i.e., $c_1=F$, dimension 5: the fixed locus is \emph{not} isolated (Table~\ref{tab:F1c10}). Besides isolated
points, it contains a $\IP^1$ of bundles with $v=(1,1,1,1)$ and four distinct filtration points, parametrized by their
cross-ratio. Its generic $T_F\mathcal M$ is $\mathbf 1+N$, with $\mathbf 1$ the direction along the $\IP^1$ and normal weights
$N=s^{-1}+t+s+st$. The three degenerations of the cross-ratio stay in the moduli space. $P_1=P_3$ for
$\boldsymbol a/\boldsymbol b>\frac32$, or $P_2=P_4$ for $\boldsymbol a/\boldsymbol b<\frac32$, gives a bundle. $P_1=P_2$ and $P_2=P_3$ give the
hulls with $c_2=1$ plus one point-like instanton at $X_1$ and $X_4$, respectively. These special points have the same K-theory
class as the generic point and the same normal weights, and $T_F\mathcal M$ contains the trivial weight once. In each adjacent chamber
there are 20 isolated points: 14 in the orbit $(1,1,1,1)$, from its two hulls with $c_2=1$, and six bundles from other orbits.
Two of the six depend on the chamber: $(0,1,2,1)$ and $(2,1,0,1)$ for $\boldsymbol a/\boldsymbol b>\frac32$, $(1,0,2,2)$ and
$(2,0,1,2)$ for $\boldsymbol a/\boldsymbol b<\frac32$. At $J=c_1(S)$ these four are strictly semistable and carry weight $\frac12$.
\end{itemize}
For the orbit $(1,1,1,1)$, the residue minus the contributions of its 14 isolated points is the contribution of the $\IP^1$. With
$g(w)=(1-yw)/(1-w)$ and normal bundle $\oplus_i\mathcal O(d_i)\otimes w_i$, localization gives
\begin{equation}\label{P1contr}
\prod_{i}g(w_i)\Big[(1+y)+(1-y)^2\sum_i\frac{d_i\,w_i}{(1-w_i)(1-yw_i)}\Big]~.
\end{equation}
We fit the difference, at generic $(y_1,y_2,y)$, with the coefficient of $\prod_ig(w_i)$ left free, of the form
$a_0+a_1y$. The fit has a unique solution, with $a_0=a_1=1$, i.e., $\chi_y(\IP^1)$. The degrees of $(s^{-1},t,s,st)$ are
$(0,0,0,0)$ for $\boldsymbol a/\boldsymbol b>\frac32$, $(-1,1,-1,1)$ for $\boldsymbol a/\boldsymbol b<\frac32$, and their average
$(-\frac12,\frac12,-\frac12,\frac12)$ at $J=c_1(S)$. Along a generic one-parameter subgroup, the $\IP^1$ contributes
$y^{3}+y^{4}$, and with the isolated points, the Betti numbers are $1,3,7,7,3,1$. At $c_2=1$ the same construction gives the
tables of~\cite{vanBree2023} for $(F,1)$ and $(F+Z,1)$, two and one isolated points. There $\IF_1$ is tabulated only at minimal
$c_2$, which is consistent with the non-isolated locus we find at $c_2=2$ for $c_1=F$.

{\footnotesize\renewcommand{\arraystretch}{1.12}\setlength{\tabcolsep}{6pt}
\begin{longtable}{r l l l l c}
\caption{Torus-fixed points of $\mathcal M_{\IF_1}(2,F+C_+,2)$ at $J=-K$.}\label{tab:F1c11}\\
\toprule
& $F|_{X_1}$ & $F|_{X_2}$ & $F|_{X_3}$ & $F|_{X_4}$ & vB\\
& \multicolumn{4}{l}{\quad $T_F\mathcal M$; Ind; hull $(v_1,v_2,v_3,v_4)$; point-like instanton} &\\
\midrule\endfirsthead
\multicolumn{6}{l}{Table~\thetable\ (continued)}\\
\toprule
& $F|_{X_1}$ & $F|_{X_2}$ & $F|_{X_3}$ & $F|_{X_4}$ & vB\\
\midrule\endhead
1 & $s^{2}+s$ & $s^{2}t+s$ & $s^{2}+st$ & $s^{2}+1$ & 1\\
& \multicolumn{4}{l}{\quad $s+t^{-1}$; \ Ind $0$; \ (1,0,2,1); \ --} &\\[2pt]
2 & $st^{-1}+1$ & $s+1$ & $s+1$ & $s+s^{-1}t^{-1}$ & 2\\
& \multicolumn{4}{l}{\quad $st+t$; \ Ind $2$; \ (1,1,1,0); \ --} &\\[2pt]
3 & $s^{2}+1$ & $s^{2}t+1$ & $st+s$ & $s+1$ & 3\\
& \multicolumn{4}{l}{\quad $s^{-1}+s^{-1}t^{-1}$; \ Ind $-2$; \ (2,0,1,1); \ --} &\\[2pt]
\bottomrule
\end{longtable}}

\subsection{Tables}

The fixed points of Appendices~\ref{sec:F0fixed} and~\ref{sec:F1fixed}, built from the flux orbits and checked orbit by orbit
against the residues, in the format of~\cite{vanBree2023}. The columns are the K-theory classes at the fixed points $X_1,\dots,X_4$ there,
i.e., patches $1,4,3,2$ in~\cite{Khlaif:2026rnb}, with $(y_1,y_2)=(s,t)$. The second line of each entry gives the tangent space~\eqref{TFM}, the
Bia{\l}ynicki--Birula index along $(s,t)=(2,\pi)$, the Klyachko data $v$ of the hull with its coinciding filtration points, and
the point-like instanton: its fixed point and its pair of Young diagrams, colored as in~\eqref{Qtwo}. Where~\cite{vanBree2023} has the
entry, the class is twisted by the line bundle that matches it, and the last column of Table~\ref{tab:F0c10} gives the row
there. There are no tables for $\IF_1$ at $c_2=2$ in~\cite{vanBree2023}, so
Tables~\ref{tab:F1c10} and~\ref{tab:F1c01} have no such column, and $c_1$ is normalized to $f_3w_3+f_4w_4$. A star marks strictly
semistable sheaves at $J=c_1(S)$, which carry weight $\frac12$, and a circle marks points on the $\IP^1$ of fixed points, whose
$T_F\mathcal M$ contains the trivial weight $\mathbf 1$.

{\scriptsize\renewcommand{\arraystretch}{1.12}\setlength{\tabcolsep}{3.5pt}
\begin{longtable}{r l l l l c}
\caption{Torus-fixed points of $\mathcal M_{\IF_0}(2,F,2)$ at $J=-K$ (the chamber of $H=3F+5Z$ in~\cite{vanBree2023}).}\label{tab:F0c10}\\
\toprule
& $F|_{X_1}$ & $F|_{X_2}$ & $F|_{X_3}$ & $F|_{X_4}$ & vB\\
& \multicolumn{4}{l}{\quad $T_F\mathcal M$; Ind; hull $(v_1,v_2,v_3,v_4)$; point-like instanton} &\\
\midrule\endfirsthead
\multicolumn{6}{l}{Table~\thetable\ (continued)}\\
\toprule
& $F|_{X_1}$ & $F|_{X_2}$ & $F|_{X_3}$ & $F|_{X_4}$ & vB\\
\midrule\endhead
1 & $s^{-1}t^{2}+1$ & $t^{2}+s^{-1}$ & $t^{2}+1$ & $t^{2}+1$ & 1\\
& \multicolumn{4}{l}{\quad $st+s+t+st^{-1}+t^{-1}$; \ Ind $1$; \ (1,2,0,2); \ --} &\\[2pt]
2 & $t^{2}+1$ & $t^{2}+1$ & $t^{2}+s$ & $st^{2}+1$ & 2\\
& \multicolumn{4}{l}{\quad $t+s^{-1}t+t^{-1}+s^{-1}+s^{-1}t^{-1}$; \ Ind $-1$; \ (0,2,1,2); \ --} &\\[2pt]
3 & $-st+s+t+s^{-1}t$ & $t+s^{-1}$ & $t+1$ & $t+1$ & 3\\
& \multicolumn{4}{l}{\quad $s^{2}+2s+t+s^{-1}t$; \ Ind $5$; \ (1,1,0,1); \ $X_{1}$: $(\emptyset,\square)$} &\\[2pt]
4 & $-t^{2}+t+s^{-1}t^{2}+1$ & $t+s^{-1}$ & $t+1$ & $t+1$ & 4\\
& \multicolumn{4}{l}{\quad $t^{2}+2s+t+st^{-1}$; \ Ind $3$; \ (1,1,0,1); \ $X_{1}$: $(\square,\emptyset)$} &\\[2pt]
5 & $1+s^{-1}t$ & $st-s+1+s^{-1}$ & $t+1$ & $t+1$ & 5\\
& \multicolumn{4}{l}{\quad $s^{2}+2s+t^{-1}+s^{-1}t^{-1}$; \ Ind $1$; \ (1,1,0,1); \ $X_{2}$: $(\square,\emptyset)$} &\\[2pt]
6 & $1+s^{-1}t$ & $t+1-t^{-1}+s^{-1}t^{-1}$ & $t+1$ & $t+1$ & 6\\
& \multicolumn{4}{l}{\quad $st+2s+t^{-1}+t^{-2}$; \ Ind $1$; \ (1,1,0,1); \ $X_{2}$: $(\emptyset,\square)$} &\\[2pt]
7 & $1+s^{-1}t$ & $t+s^{-1}$ & $t+t^{-1}+s^{-1}-s^{-1}t^{-1}$ & $t+1$ & 7\\
& \multicolumn{4}{l}{\quad $s+t+t^{-1}+s^{-1}+s^{-1}t^{-2}$; \ Ind $-1$; \ (1,1,0,1); \ $X_{3}$: $(\square,\emptyset)$} &\\[2pt]
8 & $1+s^{-1}t$ & $t+s^{-1}$ & $2+s^{-1}t-s^{-1}$ & $t+1$ & 8\\
& \multicolumn{4}{l}{\quad $s+2t^{-1}+2s^{-1}$; \ Ind $-3$; \ (1,1,0,1); \ $X_{3}$: $(\emptyset,\square)$} &\\[2pt]
9 & $1+s^{-1}t$ & $t+s^{-1}$ & $t+1$ & $2t-s^{-1}t+s^{-1}$ & 9\\
& \multicolumn{4}{l}{\quad $s+2t+2s^{-1}$; \ Ind $1$; \ (1,1,0,1); \ $X_{4}$: $(\square,\emptyset)$} &\\[2pt]
10 & $1+s^{-1}t$ & $t+s^{-1}$ & $t+1$ & $t^{2}-s^{-1}t^{2}+1+s^{-1}t$ & 10\\
& \multicolumn{4}{l}{\quad $s+t+s^{-1}t^{2}+t^{-1}+s^{-1}$; \ Ind $1$; \ (1,1,0,1); \ $X_{4}$: $(\emptyset,\square)$} &\\[2pt]
11 & $-st+s+2t$ & $t+1$ & $s+t$ & $st+1$ & 11\\
& \multicolumn{4}{l}{\quad $2s+2t+s^{-1}$; \ Ind $3$; \ (0,1,1,1); \ $X_{1}$: $(\emptyset,\square)$} &\\[2pt]
12 & $-st^{2}+st+t^{2}+1$ & $t+1$ & $s+t$ & $st+1$ & 12\\
& \multicolumn{4}{l}{\quad $st^{2}+s+t+t^{-1}+s^{-1}$; \ Ind $1$; \ (0,1,1,1); \ $X_{1}$: $(\square,\emptyset)$} &\\[2pt]
13 & $t+1$ & $s+t-st^{-1}+t^{-1}$ & $s+t$ & $st+1$ & 13\\
& \multicolumn{4}{l}{\quad $s+t+st^{-2}+t^{-1}+s^{-1}$; \ Ind $-1$; \ (0,1,1,1); \ $X_{2}$: $(\emptyset,\square)$} &\\[2pt]
14 & $t+1$ & $st-s+2$ & $s+t$ & $st+1$ & 14\\
& \multicolumn{4}{l}{\quad $2s+2t^{-1}+s^{-1}$; \ Ind $-1$; \ (0,1,1,1); \ $X_{2}$: $(\square,\emptyset)$} &\\[2pt]
15 & $t+1$ & $t+1$ & $t+st^{-1}+1-t^{-1}$ & $st+1$ & 15\\
& \multicolumn{4}{l}{\quad $s^{-1}t+t^{-1}+2s^{-1}+t^{-2}$; \ Ind $-3$; \ (0,1,1,1); \ $X_{3}$: $(\square,\emptyset)$} &\\[2pt]
16 & $t+1$ & $t+1$ & $s+1+s^{-1}t-s^{-1}$ & $st+1$ & 16\\
& \multicolumn{4}{l}{\quad $st^{-1}+t^{-1}+2s^{-1}+s^{-2}$; \ Ind $-5$; \ (0,1,1,1); \ $X_{3}$: $(\emptyset,\square)$} &\\[2pt]
17 & $t+1$ & $t+1$ & $s+t$ & $st+t-s^{-1}t+s^{-1}$ & 17\\
& \multicolumn{4}{l}{\quad $st+t+2s^{-1}+s^{-2}$; \ Ind $-1$; \ (0,1,1,1); \ $X_{4}$: $(\square,\emptyset)$} &\\[2pt]
18 & $t+1$ & $t+1$ & $s+t$ & $st^{2}-t^{2}+t+1$ & 18\\
& \multicolumn{4}{l}{\quad $t^{2}+t+2s^{-1}+s^{-1}t^{-1}$; \ Ind $-1$; \ (0,1,1,1); \ $X_{4}$: $(\emptyset,\square)$} &\\[2pt]
19 & $s+t$ & $s+t$ & $s^{2}+t$ & $s^{2}t+1$ & 19\\
& \multicolumn{4}{l}{\quad $st+s+t+s^{-1}+s^{-2}$; \ Ind $1$; \ (1,1,2,1) $P_{1}=P_{4}$; \ --} &\\[2pt]
20 & $s+s^{-1}t$ & $st+s^{-1}$ & $st+1$ & $st+1$ & 20\\
& \multicolumn{4}{l}{\quad $s^{2}+s+t+s^{-1}t+s^{-1}$; \ Ind $3$; \ (2,1,1,1) $P_{3}=P_{4}$; \ --} &\\[2pt]
21 & $s+s^{-1}t$ & $st+s^{-1}$ & $s+t$ & $s+t$ & 21\\
& \multicolumn{4}{l}{\quad $s^{2}+s+t^{-1}+s^{-1}+s^{-1}t^{-1}$; \ Ind $-1$; \ (2,1,1,1) $P_{2}=P_{3}$; \ --} &\\[2pt]
22 & $st+1$ & $st+1$ & $s^{2}+t$ & $s^{2}t+1$ & 22\\
& \multicolumn{4}{l}{\quad $s+st^{-1}+t^{-1}+s^{-1}+s^{-2}$; \ Ind $-3$; \ (1,1,2,1) $P_{1}=P_{2}$; \ --} &\\[2pt]
\bottomrule
\end{longtable}}
{\scriptsize\renewcommand{\arraystretch}{1.12}\setlength{\tabcolsep}{3.5pt}
\begin{longtable}{r l l l l}
\caption{Torus-fixed points of $\mathcal M_{\IF_1}(2,F,2)$ at $J=-K$.}\label{tab:F1c10}\\
\toprule
& $F|_{X_1}$ & $F|_{X_2}$ & $F|_{X_3}$ & $F|_{X_4}$\\
& \multicolumn{4}{l}{\quad $T_F\mathcal M$; Ind; hull $(v_1,v_2,v_3,v_4)$; point-like instanton}\\
\midrule\endfirsthead
\multicolumn{5}{l}{Table~\thetable\ (continued)}\\
\toprule
& $F|_{X_1}$ & $F|_{X_2}$ & $F|_{X_3}$ & $F|_{X_4}$\\
\midrule\endhead
1 & $-s+st^{-1}+1+s^{-1}$ & $1+s^{-1}t^{-1}$ & $s^{-1}+s^{-1}t^{-1}$ & $s^{-1}+s^{-1}t^{-1}$\\
& \multicolumn{4}{l}{\quad $s^{2}+2s+t+s^{-1}t$; \ Ind $5$; \ (1,1,1,1) $P_{2}=P_{3}$; \ $X_{1}$: $(\emptyset,\square)$}\\[2pt]
2$^{\ast}$ & $s^{-1}t^{-1}+s^{-2}t^{-1}$ & $s^{-1}+s^{-2}t^{-2}$ & $s^{-2}+s^{-2}t^{-2}$ & $s^{-1}t^{-1}+s^{-3}t^{-1}$\\
& \multicolumn{4}{l}{\quad $st+s+t+s^{-1}t+t^{-1}$; \ Ind $3$; \ (1,0,2,2); \ --}\\[2pt]
3 & $-t+1+s^{-1}t+t^{-1}$ & $1+s^{-1}t^{-1}$ & $s^{-1}+s^{-1}t^{-1}$ & $s^{-1}+s^{-1}t^{-1}$\\
& \multicolumn{4}{l}{\quad $t^{2}+2s+t+st^{-1}$; \ Ind $3$; \ (1,1,1,1) $P_{2}=P_{3}$; \ $X_{1}$: $(\square,\emptyset)$}\\[2pt]
4$^{\ast}$ & $st^{-1}+s^{-1}$ & $s+s^{-1}t^{-1}$ & $1+s^{-1}t^{-1}$ & $1+s^{-1}t^{-1}$\\
& \multicolumn{4}{l}{\quad $s^{2}+s+t+s^{-1}t+s^{-1}$; \ Ind $3$; \ (2,1,0,1); \ --}\\[2pt]
5$^{\ast}$ & $s^{-1}+s^{-1}t^{-1}$ & $s^{-1}+s^{-1}t^{-1}$ & $s^{-1}t^{-1}+s^{-2}$ & $1+s^{-3}t^{-1}$\\
& \multicolumn{4}{l}{\quad $s^{2}t+st+s+s^{-1}+s^{-2}$; \ Ind $1$; \ (0,1,2,1); \ --}\\[2pt]
6 & $-st+s+t+s^{-1}t^{-1}$ & $1+s^{-1}t^{-1}$ & $s^{-1}+s^{-1}t^{-1}$ & $1+s^{-2}t^{-1}$\\
& \multicolumn{4}{l}{\quad $s^{2}t^{2}+s+t+s^{-1}+s^{-1}t^{-1}$; \ Ind $1$; \ (1,1,1,1) $P_{1}=P_{2}$; \ $X_{1}$: $(\emptyset,\square)$}\\[2pt]
7 & $t^{-1}+s^{-1}$ & $1+t^{-1}-t^{-2}+s^{-1}t^{-2}$ & $s^{-1}+s^{-1}t^{-1}$ & $s^{-1}+s^{-1}t^{-1}$\\
& \multicolumn{4}{l}{\quad $st+2s+t^{-1}+t^{-2}$; \ Ind $1$; \ (1,1,1,1) $P_{2}=P_{3}$; \ $X_{2}$: $(\emptyset,\square)$}\\[2pt]
8 & $t^{-1}+s^{-1}$ & $s-st^{-1}+t^{-1}+s^{-1}t^{-1}$ & $s^{-1}+s^{-1}t^{-1}$ & $s^{-1}+s^{-1}t^{-1}$\\
& \multicolumn{4}{l}{\quad $s^{2}+2s+t^{-1}+s^{-1}t^{-1}$; \ Ind $1$; \ (1,1,1,1) $P_{2}=P_{3}$; \ $X_{2}$: $(\square,\emptyset)$}\\[2pt]
9 & $t^{-1}+s^{-1}$ & $1+s^{-1}t^{-1}$ & $s^{-1}+s^{-1}t^{-1}$ & $t-s^{-1}t+s^{-1}t^{-1}+s^{-2}$\\
& \multicolumn{4}{l}{\quad $st+t^{2}+s+t^{-1}+s^{-1}$; \ Ind $1$; \ (1,1,1,1) $P_{2}=P_{3}$; \ $X_{4}$: $(\emptyset,\square)$}\\[2pt]
10 & $s^{-2}+s^{-1}t^{-2}$ & $s^{-1}+s^{-2}t^{-2}$ & $s^{-2}+s^{-2}t^{-2}$ & $s^{-2}+s^{-2}t^{-2}$\\
& \multicolumn{4}{l}{\quad $st+s+t+st^{-1}+t^{-1}$; \ Ind $1$; \ (1,2,2,2) $P_{2}=P_{3}$; \ --}\\[2pt]
11$^{\ast}$ & $t^{-1}+s^{-2}t^{-1}$ & $1+s^{-2}t^{-2}$ & $s^{-1}+s^{-2}t^{-2}$ & $s^{-1}t^{-1}+s^{-2}t^{-1}$\\
& \multicolumn{4}{l}{\quad $s^{2}t+st+t+s^{-1}+s^{-1}t^{-1}$; \ Ind $1$; \ (2,0,1,2); \ --}\\[2pt]
12 & $1+s^{-1}t^{-1}$ & $1+t^{-1}-t^{-2}+s^{-1}t^{-2}$ & $s^{-1}+s^{-1}t^{-1}$ & $1+s^{-2}t^{-1}$\\
& \multicolumn{4}{l}{\quad $st+s+t^{-1}+s^{-1}+t^{-2}$; \ Ind $-1$; \ (1,1,1,1) $P_{1}=P_{2}$; \ $X_{2}$: $(\emptyset,\square)$}\\[2pt]
13 & $1+s^{-1}t^{-1}$ & $s-st^{-1}+t^{-1}+s^{-1}t^{-1}$ & $s^{-1}+s^{-1}t^{-1}$ & $1+s^{-2}t^{-1}$\\
& \multicolumn{4}{l}{\quad $s^{2}+s+t^{-1}+s^{-1}+s^{-1}t^{-1}$; \ Ind $-1$; \ (1,1,1,1) $P_{1}=P_{2}$; \ $X_{2}$: $(\square,\emptyset)$}\\[2pt]
14 & $1+s^{-1}t^{-1}$ & $1+s^{-1}t^{-1}$ & $s^{-1}+s^{-1}t^{-1}$ & $st-t+s^{-1}+s^{-2}t^{-1}$\\
& \multicolumn{4}{l}{\quad $s^{2}t^{2}+st+2s^{-1}+s^{-2}t^{-1}$; \ Ind $-1$; \ (1,1,1,1) $P_{1}=P_{2}$; \ $X_{4}$: $(\emptyset,\square)$}\\[2pt]
15 & $1+s^{-1}t^{-1}$ & $1+s^{-1}t^{-1}$ & $s^{-1}+s^{-1}t^{-1}$ & $1+s^{-1}-s^{-2}+s^{-3}t^{-1}$\\
& \multicolumn{4}{l}{\quad $s^{2}t+st+2s^{-1}+s^{-2}$; \ Ind $-1$; \ (1,1,1,1) $P_{1}=P_{2}$; \ $X_{4}$: $(\square,\emptyset)$}\\[2pt]
16 & $t^{-1}+s^{-1}$ & $1+s^{-1}t^{-1}$ & $s^{-1}+s^{-2}t^{-1}+s^{-2}t^{-2}-s^{-3}t^{-2}$ & $s^{-1}+s^{-1}t^{-1}$\\
& \multicolumn{4}{l}{\quad $s+t+s^{-1}+s^{-1}t^{-1}+s^{-2}t^{-2}$; \ Ind $-1$; \ (1,1,1,1) $P_{2}=P_{3}$; \ $X_{3}$: $(\square,\emptyset)$}\\[2pt]
17 & $t^{-1}+s^{-2}$ & $1+s^{-2}t^{-1}$ & $s^{-1}t^{-1}+s^{-2}$ & $s^{-1}t^{-1}+s^{-2}$\\
& \multicolumn{4}{l}{\quad $s^{2}+s+t^{-1}+s^{-1}+s^{-1}t^{-1}$; \ Ind $-1$; \ (2,1,2,1) $P_{2}=P_{3}$; \ --}\\[2pt]
18 & $1+s^{-2}t^{-2}$ & $1+s^{-2}t^{-2}$ & $s^{-1}+s^{-2}t^{-2}$ & $1+s^{-3}t^{-2}$\\
& \multicolumn{4}{l}{\quad $st+t+s^{-1}+s^{-1}t^{-1}+s^{-2}t^{-1}$; \ Ind $-1$; \ (2,2,1,2) $P_{1}=P_{2}$; \ --}\\[2pt]
19 & $1+s^{-1}t^{-1}$ & $1+s^{-1}t^{-1}$ & $s^{-1}+s^{-2}t^{-1}+s^{-2}t^{-2}-s^{-3}t^{-2}$ & $1+s^{-2}t^{-1}$\\
& \multicolumn{4}{l}{\quad $t+2s^{-1}+s^{-1}t^{-1}+s^{-2}t^{-2}$; \ Ind $-3$; \ (1,1,1,1) $P_{1}=P_{2}$; \ $X_{3}$: $(\square,\emptyset)$}\\[2pt]
20 & $t^{-1}+s^{-1}$ & $1+s^{-1}t^{-1}$ & $s^{-1}t^{-1}+s^{-2}+s^{-2}t^{-1}-s^{-3}t^{-1}$ & $s^{-1}+s^{-1}t^{-1}$\\
& \multicolumn{4}{l}{\quad $s+t^{-1}+s^{-1}+s^{-1}t^{-1}+s^{-2}$; \ Ind $-3$; \ (1,1,1,1) $P_{2}=P_{3}$; \ $X_{3}$: $(\emptyset,\square)$}\\[2pt]
21 & $1+s^{-2}t^{-1}$ & $1+s^{-2}t^{-1}$ & $s^{-1}t^{-1}+s^{-2}$ & $1+s^{-3}t^{-1}$\\
& \multicolumn{4}{l}{\quad $s+t^{-1}+s^{-1}+s^{-1}t^{-1}+s^{-2}$; \ Ind $-3$; \ (2,1,2,1) $P_{1}=P_{2}$; \ --}\\[2pt]
22 & $1+s^{-1}t^{-1}$ & $1+s^{-1}t^{-1}$ & $s^{-1}t^{-1}+s^{-2}+s^{-2}t^{-1}-s^{-3}t^{-1}$ & $1+s^{-2}t^{-1}$\\
& \multicolumn{4}{l}{\quad $t^{-1}+2s^{-1}+s^{-1}t^{-1}+s^{-2}$; \ Ind $-5$; \ (1,1,1,1) $P_{1}=P_{2}$; \ $X_{3}$: $(\emptyset,\square)$}\\[2pt]
23$^{\circ}$ & $t^{-1}+s^{-1}$ & $1+s^{-1}t^{-1}$ & $s^{-1}+s^{-1}t^{-1}$ & $1+s^{-2}t^{-1}$\\
& \multicolumn{4}{l}{\quad $\mathbf 1+st+s+t+s^{-1}$; \ on the $\IP^1$; \ (1,1,1,1) $P_{1}=P_{2}$; \ $X_{1}$: $(\square,\emptyset)$}\\[2pt]
24$^{\ast\circ}$ & $t^{-1}+s^{-1}$ & $1+s^{-1}t^{-1}$ & $s^{-1}+s^{-1}t^{-1}$ & $1+s^{-2}t^{-1}$\\
& \multicolumn{4}{l}{\quad $\mathbf 1+st+s+t+s^{-1}$; \ on the $\IP^1$; \ (1,1,1,1) $P_{1}=P_{3}$; \ --}\\[2pt]
25$^{\circ}$ & $t^{-1}+s^{-1}$ & $1+s^{-1}t^{-1}$ & $s^{-1}+s^{-1}t^{-1}$ & $1+s^{-2}t^{-1}$\\
& \multicolumn{4}{l}{\quad $\mathbf 1+st+s+t+s^{-1}$; \ on the $\IP^1$; \ (1,1,1,1) $P_{2}=P_{3}$; \ $X_{4}$: $(\square,\emptyset)$}\\[2pt]
26$^{\ast\circ}$ & $t^{-1}+s^{-1}$ & $1+s^{-1}t^{-1}$ & $s^{-1}+s^{-1}t^{-1}$ & $1+s^{-2}t^{-1}$\\
& \multicolumn{4}{l}{\quad $\mathbf 1+st+s+t+s^{-1}$; \ on the $\IP^1$; \ (1,1,1,1) $P_{2}=P_{4}$; \ --}\\[2pt]
$\IP^1$ & $t^{-1}+s^{-1}$ & $1+s^{-1}t^{-1}$ & $s^{-1}+s^{-1}t^{-1}$ & $1+s^{-2}t^{-1}$\\
& \multicolumn{4}{l}{\quad $\mathbf 1+st+s+t+s^{-1}$; \ Ind$(N)=2$; \ (1,1,1,1), four distinct points; \ --}\\[2pt]
\bottomrule
\end{longtable}}
{\scriptsize\renewcommand{\arraystretch}{1.12}\setlength{\tabcolsep}{3.5pt}
\begin{longtable}{r l l l l}
\caption{Torus-fixed points of $\mathcal M_{\IF_1}(2,C_+,2)$ at $J=-K$.}\label{tab:F1c01}\\
\toprule
& $F|_{X_1}$ & $F|_{X_2}$ & $F|_{X_3}$ & $F|_{X_4}$\\
& \multicolumn{4}{l}{\quad $T_F\mathcal M$; Ind; hull $(v_1,v_2,v_3,v_4)$; point-like instanton}\\
\midrule\endfirsthead
\multicolumn{5}{l}{Table~\thetable\ (continued)}\\
\toprule
& $F|_{X_1}$ & $F|_{X_2}$ & $F|_{X_3}$ & $F|_{X_4}$\\
\midrule\endhead
1 & $-t+2+s^{-1}t$ & $1+s^{-1}t^{-1}$ & $s^{-1}+s^{-1}t^{-1}$ & $1+s^{-1}$\\
& \multicolumn{4}{l}{\quad $2s+2t$; \ Ind $4$; \ (1,0,1,1); \ $X_{1}$: $(\square,\emptyset)$}\\[2pt]
2 & $1+s^{-1}$ & $1+s^{-1}t^{-1}$ & $s^{-1}+s^{-1}t^{-1}$ & $t+1-s^{-1}t+s^{-2}$\\
& \multicolumn{4}{l}{\quad $st+s+s^{-1}t+s^{-1}$; \ Ind $2$; \ (1,0,1,1); \ $X_{4}$: $(\square,\emptyset)$}\\[2pt]
3 & $-st+s+t+s^{-1}$ & $1+s^{-1}t^{-1}$ & $s^{-1}+s^{-1}t^{-1}$ & $1+s^{-1}$\\
& \multicolumn{4}{l}{\quad $s^{2}t+s+t+s^{-1}$; \ Ind $2$; \ (1,0,1,1); \ $X_{1}$: $(\emptyset,\square)$}\\[2pt]
4 & $s^{-1}t^{-1}+s^{-2}$ & $s^{-1}+s^{-2}t^{-2}$ & $s^{-2}+s^{-2}t^{-2}$ & $s^{-1}t^{-1}+s^{-2}$\\
& \multicolumn{4}{l}{\quad $st+s+t+t^{-1}$; \ Ind $2$; \ (1,1,2,2) $P_{2}=P_{3}$; \ --}\\[2pt]
5 & $1+s^{-1}$ & $1+t^{-1}-t^{-2}+s^{-1}t^{-2}$ & $s^{-1}+s^{-1}t^{-1}$ & $1+s^{-1}$\\
& \multicolumn{4}{l}{\quad $st+s+t^{-1}+t^{-2}$; \ Ind $0$; \ (1,0,1,1); \ $X_{2}$: $(\emptyset,\square)$}\\[2pt]
6 & $1+s^{-1}$ & $s-st^{-1}+t^{-1}+s^{-1}t^{-1}$ & $s^{-1}+s^{-1}t^{-1}$ & $1+s^{-1}$\\
& \multicolumn{4}{l}{\quad $s^{2}+s+t^{-1}+s^{-1}t^{-1}$; \ Ind $0$; \ (1,0,1,1); \ $X_{2}$: $(\square,\emptyset)$}\\[2pt]
7 & $1+s^{-1}$ & $1+s^{-1}t^{-1}$ & $s^{-1}+s^{-1}t^{-1}$ & $st-t+2s^{-1}$\\
& \multicolumn{4}{l}{\quad $2st+2s^{-1}$; \ Ind $0$; \ (1,0,1,1); \ $X_{4}$: $(\emptyset,\square)$}\\[2pt]
8 & $s^{-1}t+t^{-1}$ & $1+s^{-1}t^{-1}$ & $s^{-1}+s^{-1}t^{-1}$ & $t+s^{-1}t^{-1}$\\
& \multicolumn{4}{l}{\quad $t^{2}+s+st^{-1}+t^{-1}$; \ Ind $0$; \ (1,2,1,1) $P_{2}=P_{3}$; \ --}\\[2pt]
9 & $1+s^{-2}t^{-1}$ & $1+s^{-2}t^{-2}$ & $s^{-1}+s^{-2}t^{-2}$ & $1+s^{-2}t^{-1}$\\
& \multicolumn{4}{l}{\quad $st+t+s^{-1}+s^{-1}t^{-1}$; \ Ind $0$; \ (2,1,1,2) $P_{1}=P_{2}$; \ --}\\[2pt]
10 & $1+s^{-1}$ & $1+s^{-1}t^{-1}$ & $s^{-1}+s^{-2}t^{-1}+s^{-2}t^{-2}-s^{-3}t^{-2}$ & $1+s^{-1}$\\
& \multicolumn{4}{l}{\quad $t+s^{-1}+s^{-1}t^{-1}+s^{-2}t^{-2}$; \ Ind $-2$; \ (1,0,1,1); \ $X_{3}$: $(\square,\emptyset)$}\\[2pt]
11 & $t+s^{-1}t^{-1}$ & $1+s^{-1}t^{-1}$ & $s^{-1}+s^{-1}t^{-1}$ & $st+s^{-2}t^{-1}$\\
& \multicolumn{4}{l}{\quad $s^{2}t^{2}+s^{-1}+s^{-1}t^{-1}+s^{-2}t^{-1}$; \ Ind $-2$; \ (1,2,1,1) $P_{1}=P_{2}$; \ --}\\[2pt]
12 & $1+s^{-2}$ & $1+s^{-2}t^{-1}$ & $s^{-1}t^{-1}+s^{-2}$ & $1+s^{-2}$\\
& \multicolumn{4}{l}{\quad $s+t^{-1}+s^{-1}+s^{-1}t^{-1}$; \ Ind $-2$; \ (2,0,2,1); \ --}\\[2pt]
13 & $1+s^{-1}$ & $1+s^{-1}t^{-1}$ & $s^{-1}t^{-1}+s^{-2}+s^{-2}t^{-1}-s^{-3}t^{-1}$ & $1+s^{-1}$\\
& \multicolumn{4}{l}{\quad $t^{-1}+s^{-1}+s^{-1}t^{-1}+s^{-2}$; \ Ind $-4$; \ (1,0,1,1); \ $X_{3}$: $(\emptyset,\square)$}\\[2pt]
\bottomrule
\end{longtable}}

\section{Torus-fixed points at rank 3 on \texorpdfstring{$\IP^2$}{P2}}\label{app:r3fixed}\label{sec:r3fixed}

 We now repeat the analysis of Appendix~\ref{app:P2fixed} for $U(3)$. We reproduce the table of~\cite{vanBree2023} for $(r,c_1,c_2)=(3,1,2)$ and predict the fixed points
of $\mathcal M^J_{\IP^2}(3,1,3)$.

\paragraph{Orbit sums.} As at rank 2, the residues are summed over the orbit of the Klyachko data $(v,w)$, here under the
per-ray color permutations that generalize the sign flips of Subsection~\ref{sec:s7}. At rank 2 on $\IP^2$, the duality~\cite[Equation~(4.39)]{Khlaif:2026rnb}
makes all elements of an orbit proportional to a single residue, which is then the sum of the $\chi_y$-contributions of the fixed
sheaves with a given reflexive hull (Appendix~\ref{app:P2fixed}). At rank 3, as on $\IF_0$ and $\IF_1$ at rank 2, there is no such reduction. For
$(v,w)=((1,1,1),(0,1,1))$ at $\sfq^2$, for instance, 18 Weyl classes of configurations contribute, with pieces that are not
products over tangent weights. Only the orbit sum $S_{v,w}(y)=[\sfq^{c_2}]\sum_{\rm orbit}(\text{JK residues})/(6(1-y)^2)$ is. In every case $S_{v,w}$ is a polynomial in $y$ of degree $\dim\mathcal M$, i.e., 2 at
$c_2=2$ and 8 at $c_2=3$. When an orbit carries a single isolated fixed point,
$S_{v,w}=\prod_{w'\in W}(1-yw')/(1-w')$. Its zeros $y=1/w'$ then give the tangent weights $W$ directly, and we identify them with
monomials $s^at^b$.

\paragraph{Klyachko classes.} A rank 3 equivariant reflexive sheaf is given by a flag $p_\ell\subset q_\ell\subset\IC^3$ for each ray,
with jumps $v_\ell$ (line) and $w_\ell$ (plane). At the fixed point $X_\ell$, the fiber $\IC^3$ has a basis $(e_0,e_1,e_2)$ adapted to the flag of ray $\ell$: $e_0$ spans the
line $p_\ell$, $e_1$ completes it to the plane $q_\ell$, and $e_2$ completes it to $\IC^3$. We call $i=0,1,2$ the \emph{level} of
$e_i$ (line, plane, rest), with weight exponent $d_\ell(i)=-(v_\ell+w_\ell,\,w_\ell,\,0)_i$. Two flags in $\IC^3$ always admit a
common adapted basis, so the same three vectors are adapted to the flag of ray $\ell+1$, at levels $\pi_\ell(0),\pi_\ell(1),\pi_\ell(2)$.
The permutation $\pi_\ell\in S_3$ is the relative position of the two flags. Thus
\begin{equation}\label{kly3}
F|_{X_\ell}=\Lambda_\ell\sum_{i=0}^2y_{1,\ell}^{\,d_\ell(i)}\,y_{2,\ell}^{\,d_{\ell+1}(\pi_\ell(i))}~,\qquad
\Lambda_\ell=y_{1,\ell}^{A_\ell}y_{2,\ell}^{A_{\ell+1}}~,\quad 3\textstyle\sum_\ell A_\ell=\sum_\ell(v_\ell+2w_\ell)-1~.
\end{equation}
We write $\pi_\ell$ as the string $\pi_\ell(0)\pi_\ell(1)\pi_\ell(2)$. For flags in general position, $p_\ell\notin q_{\ell+1}$ and
$p_{\ell+1}\notin q_\ell$, the common adapted basis consists of $p_\ell$, $q_\ell\cap q_{\ell+1}$ and $p_{\ell+1}$ (viewed as lines in
$\IC^3$). They have levels $(0,1,2)$ for the flag of ray $\ell$ and $(2,1,0)$ for the flag of ray $\ell+1$, so $\pi_\ell=210$. The other
two positions that occur below are degenerations of this one. In $120$, the point of ray $\ell$ lies on the line of ray $\ell+1$,
$p_\ell\in q_{\ell+1}$, so $p_\ell$ has level 1 for ray $\ell+1$. In $201$, $p_{\ell+1}\in q_\ell$, so $p_{\ell+1}$ has level 1 for
ray $\ell$. In both cases the adapted basis is $p_\ell$, $p_{\ell+1}$ and a generic third vector. The overall sign of
the levels makes $\det F$ of degree $-1$ in the convention $\chi_T(F)=\sum_\ell F|_{X_\ell}/((1-x_{1,\ell})(1-x_{2,\ell}))$, as in van
Bree's tables and in~\eqref{klyhull}. With the opposite sign one gets $\bar F$. The residue cannot tell the two apart, since
$T_F\mathcal M$ is invariant under $F\mapsto\bar F$.

For each orbit we scan the $6^3$ choices of $(\pi_1,\pi_2,\pi_3)$ and keep the classes for which~\eqref{TFM} is a
character with non-negative multiplicities, no trivial weight and rank $\dim\mathcal M$. Point-like instantons are added as at
rank 2: $F'|_{X_\ell}=F|_{X_\ell}-y_{1,\ell}y_{2,\ell}\,c\,(1-x_{1,\ell})(1-x_{2,\ell})$, with $c$ one of the three characters of
$F|_{X_\ell}$.

\paragraph{$(r,c_1,c_2)=(3,1,2)$.} The three orbits with $v=(1,1,1)$ and $w=(0,1,1)$, $(1,0,1)$, $(1,1,0)$ contribute
(Kool's types 13--15). Each $S_{v,w}$ is a single product, with weights $\{s,st^{-1}\}$, $\{t,s^{-1}t\}$ and $\{s^{-1},t^{-1}\}$. Each
orbit admits exactly one valid Klyachko class, and its $T_F\mathcal M$ is the $W$ read off from the residue. Only now comparing with~\cite[Appendix~A]{vanBree2023}, we find that the three classes coincide with
its entries up to the characters $s^{-2}t$, $s^{-1}$ and $s^{-1}t$. In its normalization:
\begingroup
\renewcommand{\arraystretch}{1.3}
\small
\begin{longtable}{c c l l l l c}
\toprule
 & $(v,w)$ & $F|_{X_1}$ & $F|_{X_2}$ & $F|_{X_3}$ & $T_F\mathcal M$ (residue) & Ind\\
\midrule
\endhead
$F_{1}$ & $(1,1,1)$, $(1,1,0)$ & $st^{-1}+1+s^{-1}t$ & $t+st^{-1}+1$ & $s+1+s^{-1}t$ & $t^{-1}+s^{-1}$ & $-2$\\
$F_{2}$ & $(1,1,1)$, $(0,1,1)$ & $1+s^{-1}t+t^{-1}$ & $t+1+t^{-1}$ & $t+1+s^{-1}$ & $s+st^{-1}$ & $0$\\
$F_{3}$ & $(1,1,1)$, $(1,0,1)$ & $st^{-1}+1+s^{-1}$ & $s+1+t^{-1}$ & $s+1+s^{-1}$ & $t+s^{-1}t$ & $2$\\
\bottomrule
\end{longtable}
\endgroup
This is the table of~\cite{vanBree2023}, entry by entry. The indices give $\tilde y^{-2}+1+\tilde y^2$, i.e., $1+y+y^2$, the $\sfq^2$ term of
Subsection~\ref{sec:r3loc}.

\paragraph{$(3,1,3)$: prediction.} The 15 Kool orbits with $c_2\le3$ all contribute at $\sfq^3$, each with $S_{v,w}$ of degree 8.
\begin{itemize}
\item \emph{Nine orbits} (types 10--12 and 13--15 at $c_2=3$): $S_{v,w}$ is a single product. Each orbit has exactly one valid
Klyachko class, with $T_F\mathcal M=W$: nine locally free fixed points.
\item \emph{Three orbits} $(v,w)=((2,1,1),(1,1,1))$ and permutations: the 8 zeros of $S_{v,w}$ are again monomials, but
$S_{v,w}=2\prod_{w'\in W}(1-yw')/(1-w')$. Exactly two Klyachko classes are valid. They differ in the relative position at one cone,
and both have $T_F\mathcal M=W$. So these are two isolated fixed points with the same tangent space, the two incidence types 4--9 of
Kool at $c_2=3$. The generic incidence type 1, a one-parameter family with Euler number $-1$, and type 3 of the same $(v,w)$ only
enter at $c_2=4$.
\item \emph{The three orbits of $(3,1,2)$}: $S_{v,w}$ is the sum of the nine one-instanton dressings of the corresponding bundle.
All nine are valid, and they add up to $S_{v,w}$ exactly. Term by term, $T_{F'}\mathcal M-T_F\mathcal M$ is the U(3) Nekrasov weight set of
one box in the color carrying $c$, at patch $\ell$, with Cartan variables $x_a=c_a^{-1}$: the dual-point rule of rank 2. The
alternative dressing $Q_\ell=c$ with $x_a=c_a$ also reproduces the orbit sum. It is the analogue of convention (b) in~\eqref{Qtwo}.
\end{itemize}
Altogether $\mathcal M^J_{\IP^2}(3,1,3)$ has $9+2\cdot3+27=42$ torus-fixed points, all isolated. There is no positive-dimensional fixed
locus at $c_2=3$. The indices give $1,2,5,8,10,8,5,2,1$, the refined invariant of Subsection~\ref{sec:r3loc}. The predicted classes are
listed in Table~\ref{tab:r3}. Non-isolated fixed loci should first appear at $c_2=4$, through Kool's type 1. They would show up as
orbit sums whose zeros are not all monomials.

\paragraph{The 42 fixed points.} Table~\ref{tab:r3} lists the 42 fixed points predicted above, normalized by the twist $\mathcal O(kD_1)$, i.e., $A=(k,0,0)$ in~\eqref{kly3} with
$k=\frac13(\sum_\ell(v_\ell+2w_\ell)-1)$. In this normalization, the $F_1,F_2,F_3$ of $(3,1,2)$ in~\cite{vanBree2023} are the classes of the orbits
$(1,1,0)$, $(0,1,1)$, $(1,0,1)$ (with $v=(1,1,1)$) times $s^{-1}t$, $s^{-2}t$, $s^{-1}$. The first 15 rows are locally free. They are
labeled by $(v,w)$ and the relative positions $\pi_1,\pi_2,\pi_3$ of the flags at consecutive rays, in the notation
of~\eqref{kly3}: the string $\pi_\ell(0)\pi_\ell(1)\pi_\ell(2)$ gives the levels at ray $\ell+1$ (0 = line, 1 = plane, 2 = rest) of
the vectors spanning the line, completing the plane and completing $\IC^3$ at ray $\ell$. Thus, $210$ is general position, $120$
means $p_\ell\in q_{\ell+1}$, and $201$ means $p_{\ell+1}\in q_\ell$. The last 27 are one-instanton dressings of the three $c_2=2$ bundles, labeled by the bundle's $(v,w)$, the patch $\ell$
and the character $c$ of $F|_{X_\ell}$ carrying the box. ${\rm Ind}$ is computed along $t=s^\alpha$, $\alpha=\log\pi/\log2$.
{\footnotesize
\setlength\tabcolsep{3pt}
\renewcommand{\arraystretch}{1.25}
\begin{longtable}{>{\raggedright\arraybackslash}p{0.7cm} >{\raggedright\arraybackslash}p{2.9cm}
>{\raggedright\arraybackslash}p{3.6cm} >{\raggedright\arraybackslash}p{3.6cm} >{\raggedright\arraybackslash}p{3.6cm} r}
\caption{The 42 torus-fixed points of $\mathcal M^J_{\IP^2}(3,1,3)$ predicted from the residues, in the normalization described in
the text. $G_1,\dots,G_{15}$ are locally free; $G_{16},\dots,G_{42}$ are one-instanton dressings of the three bundles with $c_2=2$.}\label{tab:r3}\\
\toprule
 & data & $F|_{X_1}$ & $F|_{X_2}$ & $F|_{X_3}$ & Ind\\
\midrule
\endfirsthead
\toprule
 & data & $F|_{X_1}$ & $F|_{X_2}$ & $F|_{X_3}$ & Ind\\
\midrule
\endhead
\bottomrule
\endfoot
$G_{1}$ & $(0,1,1)$, $(2,1,1)$; $120,210,201$ & $s^{3}t^{-2}+s+st^{-1}$ & $s^{2}+s^{2}t^{-1}+s^{2}t^{-2}$ & $s^{3}t^{-1}+s+st^{-1}$ & $0$\\
$G_{2}$ & $(1,0,1)$, $(1,2,1)$; $201,120,210$ & $s^{3}t^{-2}+s+s^{2}t^{-2}$ & $s^{2}+s^{3}t^{-2}+s^{2}t^{-2}$ & $s^{3}t^{-1}+s^{2}t^{-1}+st^{-1}$ & $-2$\\
$G_{3}$ & $(1,1,0)$, $(1,1,2)$; $210,201,120$ & $s^{3}t^{-2}+s^{2}t^{-1}+s$ & $s^{3}t^{-1}+s^{2}+s^{2}t^{-2}$ & $s^{3}t^{-1}+s^{2}+st^{-1}$ & $4$\\
$G_{4}$ & $(1,1,2)$, $(0,2,1)$; $201,210,120$ & $s^{2}+s^{3}t^{-2}+s^{3}t^{-3}$ & $s^{3}+s^{3}t^{-2}+s^{3}t^{-3}$ & $s^{3}+s^{3}t^{-2}+s^{2}t^{-2}$ & $0$\\
$G_{5}$ & $(1,1,2)$, $(1,1,1)$; $120,210,210$ & $s^{2}+s^{3}t^{-2}+st^{-1}$ & $s^{3}+s^{2}t^{-1}+s^{2}t^{-2}$ & $s^{3}+s^{2}t^{-1}+st^{-1}$ & $2$\\
$G_{6}$ & $(1,1,2)$, $(1,1,1)$; $201,210,210$ & $s^{3}t^{-1}+s+s^{2}t^{-2}$ & $s^{3}+s^{2}t^{-1}+s^{2}t^{-2}$ & $s^{3}+s^{2}t^{-1}+st^{-1}$ & $2$\\
$G_{7}$ & $(1,1,2)$, $(2,0,1)$; $120,201,210$ & $s^{3}t^{-1}+s+1$ & $s^{3}+s+st^{-1}$ & $s^{3}+s+1$ & $4$\\
$G_{8}$ & $(1,2,1)$, $(0,1,2)$; $201,210,120$ & $s^{3}t^{-1}+s^{2}+s^{3}t^{-3}$ & $s^{3}+s^{3}t^{-1}+s^{3}t^{-3}$ & $s^{3}+s^{3}t^{-1}+s^{2}t^{-2}$ & $0$\\
$G_{9}$ & $(1,2,1)$, $(1,1,1)$; $210,210,120$ & $s^{2}t^{-1}+s+s^{3}t^{-3}$ & $s^{2}+s^{2}t^{-1}+s^{3}t^{-3}$ & $s^{2}+s^{3}t^{-2}+st^{-1}$ & $-2$\\
$G_{10}$ & $(1,2,1)$, $(1,1,1)$; $210,210,201$ & $s^{2}t^{-1}+s+s^{3}t^{-3}$ & $s^{2}+s^{2}t^{-1}+s^{3}t^{-3}$ & $s^{3}t^{-1}+s+s^{2}t^{-2}$ & $-2$\\
$G_{11}$ & $(1,2,1)$, $(2,1,0)$; $210,120,201$ & $s^{3}t^{-3}+st^{-1}+1$ & $s+s^{3}t^{-3}+st^{-1}$ & $s^{3}t^{-2}+st^{-1}+1$ & $-6$\\
$G_{12}$ & $(2,1,1)$, $(1,0,2)$; $120,201,210$ & $s^{3}t^{-1}+s^{2}+1$ & $s^{3}+s^{2}+st^{-1}$ & $s^{3}+s^{2}+1$ & $2$\\
$G_{13}$ & $(2,1,1)$, $(1,1,1)$; $210,120,210$ & $s^{3}t^{-2}+s^{2}t^{-1}+1$ & $s^{2}+s^{3}t^{-2}+st^{-1}$ & $s^{3}t^{-1}+s^{2}t^{-1}+1$ & $0$\\
$G_{14}$ & $(2,1,1)$, $(1,1,1)$; $210,201,210$ & $s^{3}t^{-2}+s^{2}t^{-1}+1$ & $s^{3}t^{-1}+s+s^{2}t^{-2}$ & $s^{3}t^{-1}+s^{2}t^{-1}+1$ & $0$\\
$G_{15}$ & $(2,1,1)$, $(1,2,0)$; $210,120,201$ & $s^{3}t^{-3}+s^{2}t^{-2}+1$ & $s+s^{3}t^{-3}+s^{2}t^{-2}$ & $s^{3}t^{-2}+s^{2}t^{-2}+1$ & $-4$\\
\midrule
$G_{16}$ & $(1,1,1)$, $(0,1,1)$; $\ell=1$, $c=s$ & $s^{2}+st+s^{2}t^{-1}+s^{2}t^{-2}-s^{2}t$ & $s^{2}+s^{2}t^{-1}+s^{2}t^{-2}$ & $s^{2}+s^{2}t^{-1}+st^{-1}$ & $2$\\
$G_{17}$ & $(1,1,1)$, $(0,1,1)$; $\ell=1$, $c=s^{2}t^{-2}$ & $s^{3}t^{-2}+2s^{2}t^{-1}+s-s^{3}t^{-1}$ & $s^{2}+s^{2}t^{-1}+s^{2}t^{-2}$ & $s^{2}+s^{2}t^{-1}+st^{-1}$ & $6$\\
$G_{18}$ & $(1,1,1)$, $(0,1,1)$; $\ell=1$, $c=s^{2}t^{-1}$ & $s^{3}t^{-1}+s^{2}+s+s^{2}t^{-2}-s^{3}$ & $s^{2}+s^{2}t^{-1}+s^{2}t^{-2}$ & $s^{2}+s^{2}t^{-1}+st^{-1}$ & $4$\\
$G_{19}$ & $(1,1,1)$, $(0,1,1)$; $\ell=2$, $c=s^{2}t^{-2}$ & $s^{2}t^{-1}+s+s^{2}t^{-2}$ & $s^{2}+s^{2}t^{-1}+st^{-1}+st^{-2}-t^{-1}$ & $s^{2}+s^{2}t^{-1}+st^{-1}$ & $0$\\
$G_{20}$ & $(1,1,1)$, $(0,1,1)$; $\ell=2$, $c=s^{2}t^{-1}$ & $s^{2}t^{-1}+s+s^{2}t^{-2}$ & $s^{2}+s+s^{2}t^{-2}+st^{-1}-1$ & $s^{2}+s^{2}t^{-1}+st^{-1}$ & $0$\\
$G_{21}$ & $(1,1,1)$, $(0,1,1)$; $\ell=2$, $c=s^{2}$ & $s^{2}t^{-1}+s+s^{2}t^{-2}$ & $st+s^{2}t^{-1}+s+s^{2}t^{-2}-t$ & $s^{2}+s^{2}t^{-1}+st^{-1}$ & $0$\\
$G_{22}$ & $(1,1,1)$, $(0,1,1)$; $\ell=3$, $c=s^{2}$ & $s^{2}t^{-1}+s+s^{2}t^{-2}$ & $s^{2}+s^{2}t^{-1}+s^{2}t^{-2}$ & $s^{3}t^{-1}+2s^{2}t^{-1}+st^{-1}-s^{3}t^{-2}$ & $-4$\\
$G_{23}$ & $(1,1,1)$, $(0,1,1)$; $\ell=3$, $c=s^{2}t^{-1}$ & $s^{2}t^{-1}+s+s^{2}t^{-2}$ & $s^{2}+s^{2}t^{-1}+s^{2}t^{-2}$ & $s^{2}+s^{3}t^{-2}+s^{2}t^{-2}+st^{-1}-s^{3}t^{-3}$ & $-4$\\
$G_{24}$ & $(1,1,1)$, $(0,1,1)$; $\ell=3$, $c=st^{-1}$ & $s^{2}t^{-1}+s+s^{2}t^{-2}$ & $s^{2}+s^{2}t^{-1}+s^{2}t^{-2}$ & $s^{2}+s^{2}t^{-1}+s^{2}t^{-2}+st^{-2}-s^{2}t^{-3}$ & $-2$\\
$G_{25}$ & $(1,1,1)$, $(1,0,1)$; $\ell=1$, $c=1$ & $s^{2}t^{-1}+2s+t-st$ & $s^{2}+s+st^{-1}$ & $s^{2}+s+1$ & $8$\\
$G_{26}$ & $(1,1,1)$, $(1,0,1)$; $\ell=1$, $c=s$ & $s^{2}+st+s^{2}t^{-1}+1-s^{2}t$ & $s^{2}+s+st^{-1}$ & $s^{2}+s+1$ & $4$\\
$G_{27}$ & $(1,1,1)$, $(1,0,1)$; $\ell=1$, $c=s^{2}t^{-1}$ & $s^{3}t^{-1}+s^{2}+s+1-s^{3}$ & $s^{2}+s+st^{-1}$ & $s^{2}+s+1$ & $6$\\
$G_{28}$ & $(1,1,1)$, $(1,0,1)$; $\ell=2$, $c=st^{-1}$ & $s^{2}t^{-1}+s+1$ & $s^{2}+s+1+t^{-1}-s^{-1}$ & $s^{2}+s+1$ & $2$\\
$G_{29}$ & $(1,1,1)$, $(1,0,1)$; $\ell=2$, $c=s^{2}$ & $s^{2}t^{-1}+s+1$ & $st+2s+st^{-1}-t$ & $s^{2}+s+1$ & $2$\\
$G_{30}$ & $(1,1,1)$, $(1,0,1)$; $\ell=2$, $c=s$ & $s^{2}t^{-1}+s+1$ & $s^{2}+t+st^{-1}+1-s^{-1}t$ & $s^{2}+s+1$ & $2$\\
$G_{31}$ & $(1,1,1)$, $(1,0,1)$; $\ell=3$, $c=s^{2}$ & $s^{2}t^{-1}+s+1$ & $s^{2}+s+st^{-1}$ & $s^{3}t^{-1}+s^{2}t^{-1}+s+1-s^{3}t^{-2}$ & $-4$\\
$G_{32}$ & $(1,1,1)$, $(1,0,1)$; $\ell=3$, $c=s$ & $s^{2}t^{-1}+s+1$ & $s^{2}+s+st^{-1}$ & $s^{2}+s^{2}t^{-1}+st^{-1}+1-s^{2}t^{-2}$ & $-2$\\
$G_{33}$ & $(1,1,1)$, $(1,0,1)$; $\ell=3$, $c=1$ & $s^{2}t^{-1}+s+1$ & $s^{2}+s+st^{-1}$ & $s^{2}+s+st^{-1}+t^{-1}-st^{-2}$ & $0$\\
$G_{34}$ & $(1,1,1)$, $(1,1,0)$; $\ell=1$, $c=1$ & $s+t+s^{2}t^{-2}+st^{-1}-st$ & $s+s^{2}t^{-2}+st^{-1}$ & $s^{2}t^{-1}+st^{-1}+1$ & $0$\\
$G_{35}$ & $(1,1,1)$, $(1,1,0)$; $\ell=1$, $c=st^{-1}$ & $s^{2}t^{-1}+s+s^{2}t^{-2}+1-s^{2}$ & $s+s^{2}t^{-2}+st^{-1}$ & $s^{2}t^{-1}+st^{-1}+1$ & $2$\\
$G_{36}$ & $(1,1,1)$, $(1,1,0)$; $\ell=1$, $c=s^{2}t^{-2}$ & $s^{3}t^{-2}+s^{2}t^{-1}+st^{-1}+1-s^{3}t^{-1}$ & $s+s^{2}t^{-2}+st^{-1}$ & $s^{2}t^{-1}+st^{-1}+1$ & $4$\\
$G_{37}$ & $(1,1,1)$, $(1,1,0)$; $\ell=2$, $c=s^{2}t^{-2}$ & $s^{2}t^{-2}+st^{-1}+1$ & $s+2st^{-1}+st^{-2}-t^{-1}$ & $s^{2}t^{-1}+st^{-1}+1$ & $-2$\\
$G_{38}$ & $(1,1,1)$, $(1,1,0)$; $\ell=2$, $c=st^{-1}$ & $s^{2}t^{-2}+st^{-1}+1$ & $s+s^{2}t^{-2}+1+t^{-1}-s^{-1}$ & $s^{2}t^{-1}+st^{-1}+1$ & $-2$\\
$G_{39}$ & $(1,1,1)$, $(1,1,0)$; $\ell=2$, $c=s$ & $s^{2}t^{-2}+st^{-1}+1$ & $t+s^{2}t^{-2}+st^{-1}+1-s^{-1}t$ & $s^{2}t^{-1}+st^{-1}+1$ & $-2$\\
$G_{40}$ & $(1,1,1)$, $(1,1,0)$; $\ell=3$, $c=s^{2}t^{-1}$ & $s^{2}t^{-2}+st^{-1}+1$ & $s+s^{2}t^{-2}+st^{-1}$ & $s^{3}t^{-2}+s^{2}t^{-2}+st^{-1}+1-s^{3}t^{-3}$ & $-8$\\
$G_{41}$ & $(1,1,1)$, $(1,1,0)$; $\ell=3$, $c=1$ & $s^{2}t^{-2}+st^{-1}+1$ & $s+s^{2}t^{-2}+st^{-1}$ & $s^{2}t^{-1}+2st^{-1}+t^{-1}-st^{-2}$ & $-6$\\
$G_{42}$ & $(1,1,1)$, $(1,1,0)$; $\ell=3$, $c=st^{-1}$ & $s^{2}t^{-2}+st^{-1}+1$ & $s+s^{2}t^{-2}+st^{-1}$ & $s^{2}t^{-1}+s^{2}t^{-2}+1+st^{-2}-s^{2}t^{-3}$ & $-4$\\
\end{longtable}
}

\frenchspacing 
\bibliographystyle{rvw} 
\bibliography{Ktheory}

@article{Flume:2002az,
    author = "Flume, R. and Poghossian, R.",
    title = "{An Algorithm for the microscopic evaluation of the coefficients of the Seiberg-Witten prepotential}",
    eprint = "hep-th/0208176",
    archivePrefix = "arXiv",
    doi = "10.1142/S0217751X03013685",
    journal = "Int. J. Mod. Phys. A",
    volume = "18",
    pages = "2541",
    year = "2003"
}

@article{Alday_2010,
    title         = {Liouville Correlation Functions from Four-Dimensional Gauge Theories},
    volume        = {91},
    ISSN          = {1573-0530},
    url           = {http://dx.doi.org/10.1007/s11005-010-0369-5},
    DOI           = {10.1007/s11005-010-0369-5},
    number        = {2},
    journal       = {Lett. Math. Phys.},
    publisher     = {Springer Science and Business Media LLC},
    author        = {Alday, Luis F. and Gaiotto, Davide and Tachikawa, Yuji},
    year          = {2010},
    month         = Jan,
    pages         = {167--197},
    eprint        = {0906.3219},
    archivePrefix = {arXiv},
    primaryClass  = {hep-th}
}

@article{AwataYamada2010,
    author        = {Hidetoshi Awata and Yasuhiko Yamada},
    title         = {Five-dimensional AGT Conjecture and the Deformed Virasoro Algebra},
    journal       = {JHEP},
    volume        = {01},
    pages         = {125},
    year          = {2010},
    doi           = {10.1007/JHEP01(2010)125},
    eprint        = {0910.4431},
    archivePrefix = {arXiv},
    primaryClass  = {hep-th}
}

@article{Bruzzo:2002xf,
  author = {Bruzzo, Ugo and Fucito, Francesco and Morales, Jose F. and Tanzini, Alessandro},
  title = {Multi-Instanton Calculus and Equivariant Cohomology},
  journal = {JHEP},
  volume = {05},
  pages = {054},
  year = {2003},
  doi = {10.1088/1126-6708/2003/05/054},
  eprint = {hep-th/0211108},
  archivePrefix = {arXiv},
  primaryClass = {hep-th},
  reportNumber = {ROM2F-2002-27, SISSA-75-2002-FM, PAR-LPTHE-02-54}
}

@article{Bojko:2022kpw,
    author = "Bojko, Arkadij and Lim, Woonam and Moreira, Miguel",
    title = "{Virasoro constraints for moduli of sheaves and vertex algebras}",
    eprint = "2210.05266",
    archivePrefix = "arXiv",
    primaryClass = "math.AG",
    doi = "10.1007/s00222-024-01245-5",
    journal = "Invent. Math.",
    volume = "236",
    number = "1",
    pages = "387--476",
    year = "2024"
}

@article{Bawane:2014uka,
    author = "Bawane, Aditya and Bonelli, Giulio and Ronzani, Massimiliano and Tanzini, Alessandro",
    title = "{$\mathcal{N}=2$ supersymmetric gauge theories on $S^2\times S^2$ and Liouville Gravity}",
    eprint = "1411.2762",
    archivePrefix = "arXiv",
    primaryClass = "hep-th",
    reportNumber = "SISSA-59-2014-FISI-MATE",
    doi = "10.1007/JHEP07(2015)054",
    journal = "JHEP",
    volume = "07",
    pages = "054",
    year = "2015"
}

@article{Bonelli:2020xps,
    author = "Bonelli, Giulio and Fucito, Francesco and Morales, Jose Francisco and Ronzani, Massimiliano and Sysoeva, Ekaterina and Tanzini, Alessandro",
    title = "{Gauge theories on compact toric manifolds}",
    eprint = "2007.15468",
    archivePrefix = "arXiv",
    primaryClass = "hep-th",
    doi = "10.1007/s11005-021-01419-9",
    journal = "Lett. Math. Phys.",
    volume = "111",
    number = "3",
    pages = "77",
    year = "2021"
}

@article{Bershtein:2016mxz,
    author = "Bershtein, Mikhail and Bonelli, Giulio and Ronzani, Massimiliano and Tanzini, Alessandro",
    title = "{Gauge theories on compact toric surfaces, conformal field theories and equivariant Donaldson invariants}",
    eprint = "1606.07148",
    archivePrefix = "arXiv",
    primaryClass = "hep-th",
    reportNumber = "SISSA-34-2016-MATE-FISI",
    doi = "10.1016/j.geomphys.2017.01.012",
    journal = "J. Geom. Phys.",
    volume = "118",
    pages = "40--50",
    year = "2017"
}

@article{Bershtein:2015xfa,
    author = "Bershtein, Mikhail and Bonelli, Giulio and Ronzani, Massimiliano and Tanzini, Alessandro",
    title = "{Exact results for $ \mathcal{N} $ = 2 supersymmetric gauge theories on compact toric manifolds and equivariant Donaldson invariants}",
    eprint = "1509.00267",
    archivePrefix = "arXiv",
    primaryClass = "hep-th",
    reportNumber = "SISSA-27-2015-FISI-MATE",
    doi = "10.1007/JHEP07(2016)023",
    journal = "JHEP",
    volume = "07",
    pages = "023",
    year = "2016"
}

@Article{Kool2015,
    author        = "Kool, Martijn",
    title         = "Euler characteristics of moduli spaces of torsion free sheaves on toric surfaces",
    journal       = "Geom. Dedicata",
    year          = "2015",
    month         = "Jun",
    day           = "01",
    volume        = "176",
    number        = "1",
    pages         = "241--269",
    issn          = "1572-9168",
    doi           = "10.1007/s10711-014-9966-2",
    url           = "https://doi.org/10.1007/s10711-014-9966-2",
    eprint        = "0906.3393",
    archivePrefix = "arXiv",
    primaryClass  = "math.AG"
}

@article{vanBree2023,
    author        = {Dirk van Bree},
    title         = {Virasoro constraints for moduli spaces of sheaves on surfaces},
    journal       = {Forum Math. Sigma},
    volume        = {11},
    pages         = {e4},
    year          = {2023},
    doi           = {10.1017/fms.2022.107},
    eprint        = {2109.04889},
    archivePrefix = {arXiv},
    primaryClass  = {math.AG},
    url           = {https://arxiv.org/abs/2109.04889}
}

@article{kool2011fixed,
    title     = {Fixed point loci of moduli spaces of sheaves on toric varieties},
    author    = {Kool, Martijn},
    journal   = {Adv. Math.},
    volume    = {227},
    number    = {4},
    pages     = {1700--1755},
    year      = {2011},
    publisher = {Elsevier}
}

@article{Bringmann:2010sd,
    author = "Bringmann, Kathrin and Manschot, Jan",
    title = "{From sheaves on $\mathbb{P}^2$ to a generalization of the Rademacher expansion}",
    eprint = "1006.0915",
    archivePrefix = "arXiv",
    primaryClass = "math.NT",
    doi = "10.1353/ajm.2013.0031",
    journal = "Am. J. Math.",
    volume = "135",
    number = "4",
    pages = "1039--1065",
    year = "2013"
}

@article{Beaujard:2020sgs,
    author = "Beaujard, Guillaume and Manschot, Jan and Pioline, Boris",
    title = "{Vafa\textendash{}Witten Invariants from Exceptional Collections}",
    eprint = "2004.14466",
    archivePrefix = "arXiv",
    primaryClass = "hep-th",
    doi = "10.1007/s00220-021-04074-2",
    journal = "Commun. Math. Phys.",
    volume = "385",
    number = "1",
    pages = "101--226",
    year = "2021"
}

@article{ellingsrud1998wall,
    title         = {Wall-Crossing Formulas, the Bott Residue Formula and the Donaldson Invariants of Rational Surfaces},
    author        = {Ellingsrud, Geir and G{\"o}ttsche, Lothar},
    journal       = {Quart. J. Math. Oxford},
    volume        = {49},
    number        = {3},
    pages         = {307--329},
    year          = {1998},
    publisher     = {Oxford University Press},
    eprint        = {alg-geom/9506019},
    archivePrefix = {arXiv}
}

@article{Moore:1997pc,
    author = "Moore, Gregory W. and Witten, Edward",
    title = "{Integration over the $u$-plane in Donaldson theory}",
    eprint = "hep-th/9709193",
    archivePrefix = "arXiv",
    reportNumber = "IASSNS-HEP-97-97, YCTP-P9-97",
    doi = "10.4310/ATMP.1997.v1.n2.a7",
    journal = "Adv. Theor. Math. Phys.",
    volume = "1",
    pages = "298--387",
    year = "1997"
}

@article{Marino:1998bm,
    author        = "Mari{\~n}o, Marcos and Moore, Gregory W.",
    title         = "{The Donaldson-Witten function for gauge groups of rank larger than one}",
    eprint        = "hep-th/9802185",
    archivePrefix = "arXiv",
    reportNumber  = "YCTP-P3-98",
    doi           = "10.1007/s002200050494",
    journal       = "Commun. Math. Phys.",
    volume        = "199",
    pages         = "25--69",
    year          = "1998"
}

@article{gottsche2008instanton,
    title         = {Instanton counting and Donaldson invariants},
    author        = {G{\"o}ttsche, Lothar and Nakajima, Hiraku and Yoshioka, K{\=o}ta},
    journal       = {J. Differential Geom.},
    volume        = {80},
    number        = {3},
    pages         = {343--390},
    year          = {2008},
    publisher     = {Lehigh University},
    doi           = {10.4310/jdg/1226090481},
    eprint        = {math/0606180},
    archivePrefix = {arXiv}
}

@article{Manschot:2021qqe,
    author        = "Manschot, Jan and Moore, Gregory W.",
    title         = "{Topological correlators of $SU(2)$ $\mathcal{N}=2^*$ SYM on four-manifolds}",
    eprint        = "2104.06492",
    archivePrefix = "arXiv",
    primaryClass  = "hep-th",
    doi           = "10.4310/atmp.240914021307",
    journal       = "Adv. Theor. Math. Phys.",
    volume        = "28",
    number        = "2",
    pages         = "407--597",
    year          = "2024"
}

@article{Gottsche:2006bm,
    author = "G{\"o}ttsche, Lothar and Nakajima, Hiraku and Yoshioka, Kota",
    title = "{K-theoretic Donaldson invariants via instanton counting}",
    eprint = "math/0611945",
    archivePrefix = "arXiv",
    doi = "10.4310/PAMQ.2009.v5.n3.a5",
    journal = "Pure Appl. Math. Quart.",
    volume = "5",
    pages = "1029--1111",
    year = "2009"
}

@article{Witten:1988ze,
    author = "Witten, Edward",
    title = "{Topological Quantum Field Theory}",
    reportNumber = "IASSNS-HEP-87-72",
    doi = "10.1007/BF01223371",
    journal = "Commun. Math. Phys.",
    volume = "117",
    pages = "353",
    year = "1988"
}

@article{Witten:1994cg,
    author = "Witten, Edward",
    title = "{Monopoles and four manifolds}",
    eprint = "hep-th/9411102",
    archivePrefix = "arXiv",
    reportNumber = "IASSNS-HEP-94-96",
    doi = "10.4310/MRL.1994.v1.n6.a13",
    journal = "Math. Res. Lett.",
    volume = "1",
    pages = "769--796",
    year = "1994"
}

@article{Nekrasov:2002qd,
    author = "Nekrasov, Nikita A.",
    title = "{Seiberg-Witten prepotential from instanton counting}",
    eprint = "hep-th/0206161",
    archivePrefix = "arXiv",
    reportNumber = "ITEP-TH-22-02, IHES-P-04-22",
    doi = "10.4310/ATMP.2003.v7.n5.a4",
    journal = "Adv. Theor. Math. Phys.",
    volume = "7",
    number = "5",
    pages = "831--864",
    year = "2003"
}

@article{klyachko1990equivariant,
    title     = {Equivariant bundles on toral varieties},
    author    = {Klyachko, Alexander A},
    journal   = {Math. USSR Izv.},
    volume    = {35},
    number    = {2},
    pages     = {337--375},
    year      = {1990},
    publisher = {IOP Publishing}
}

@article{Pestun:2007rz,
    author = "Pestun, Vasily",
    title = "{Localization of gauge theory on a four-sphere and supersymmetric Wilson loops}",
    eprint = "0712.2824",
    archivePrefix = "arXiv",
    primaryClass = "hep-th",
    reportNumber = "ITEP-TH-41-07, PUTP-2248",
    doi = "10.1007/s00220-012-1485-0",
    journal = "Commun. Math. Phys.",
    volume = "313",
    pages = "71--129",
    year = "2012"
}

@article{AtiyahBott1984,
  author  = {Atiyah, M. F. and Bott, R.},
  title   = {The Moment Map and Equivariant Cohomology},
  journal = {Topology},
  volume  = {23},
  number  = {1},
  pages   = {1--28},
  year    = {1984},
  doi     = {10.1016/0040-9383(84)90021-1}
}

@inproceedings{Nakajima:2003uh,
    author = "Nakajima, Hiraku and Yoshioka, Kota",
    title = "{Lectures on instanton counting}",
    booktitle = "{CRM Workshop on Algebraic Structures and Moduli Spaces}",
    eprint = "math/0311058",
    archivePrefix = "arXiv",
    month = "11",
    year = "2003"
}

@article{Poghossian:2008ge,
    author = "Poghossian, Rubik and Samsonyan, Marine",
    title = "{Instantons and the 5D U(1) gauge theory with extra adjoint}",
    eprint = "0804.3564",
    archivePrefix = "arXiv",
    primaryClass = "hep-th",
    doi = "10.1088/1751-8113/42/30/304024",
    journal = "J. Phys. A",
    volume = "42",
    pages = "304024",
    year = "2009"
}

@book{cox2024toric,
    title     = {Toric varieties},
    author    = {Cox, David A and Little, John B and Schenck, Henry K},
    volume    = {124},
    year      = {2011},
    publisher = {American Mathematical Society},
    series    = {Graduate Studies in Mathematics}
}

@article{Nakajima:2003pg,
    author        = "Nakajima, Hiraku and Yoshioka, Kota",
    title         = "{Instanton counting on blowup. I. 4-dimensional pure gauge theory}",
    eprint        = "math/0306198",
    archivePrefix = "arXiv",
    doi           = "10.1007/s00222-005-0444-1",
    journal       = "Invent. Math.",
    volume        = "162",
    pages         = "313--355",
    year          = "2005"
}

@article{Kim:2025fpz,
    author = "Kim, Heeyeon and Manschot, Jan and Moore, Gregory W. and Tao, Runkai and Zhang, Xinyu",
    title = "{Path Integral Derivations Of K-Theoretic Donaldson Invariants}",
    eprint = "2509.23042",
    archivePrefix = "arXiv",
    primaryClass = "hep-th",
    month = "9",
    year = "2025"
}

@article{Nakajima:2005fg,
    author        = {Nakajima, Hiraku and Yoshioka, Kota},
    date          = {2005/12/01},
    doi           = {10.1007/s00031-005-0406-0},
    id            = {Nakajima2005},
    isbn          = {1531-586X},
    journal       = {Transform. Groups},
    number        = {3},
    pages         = {489--519},
    title         = "{Instanton counting on blowup. II. K-theoretic partition function}",
    url           = {https://doi.org/10.1007/s00031-005-0406-0},
    volume        = {10},
    eprint        = "math/0505553",
    archivePrefix = "arXiv",
    month         = "5",
    year          = "2005"
}

@article{Sysoeva:2022syp,
    author = "Sysoeva, Ekaterina and Bykov, Aleksei",
    title = "{Recurrence relation for instanton partition function in SU(N) gauge theory}",
    eprint = "2209.14949",
    archivePrefix = "arXiv",
    primaryClass = "hep-th",
    doi = "10.1007/JHEP03(2023)220",
    journal = "JHEP",
    volume = "03",
    pages = "220",
    year = "2023"
}

@article{Yoshioka1994,
    author   = {Yoshioka, Kota},
    journal  = {J. Reine Angew. Math.},
    pages    = {193--220},
    title    = "{The Betti numbers of the moduli space of stable sheaves of rank $2$ on $\mathbb{P}^2$}",
    url      = {http://eudml.org/doc/153642},
    volume   = {453},
    year     = {1994}
}

@article{Yoshioka1995,
    author   = {Yoshioka, Kota},
    journal  = {Math. Ann.},
    number   = {3},
    pages    = {519--540},
    title    = "{The Betti numbers of the moduli space of stable sheaves of rank $2$ on a ruled surface}",
    url      = {http://eudml.org/doc/165342},
    volume   = {302},
    year     = {1995},
    doi      = {10.1007/BF01444506}
}

@article{Vafa:1994tf,
    author = "Vafa, Cumrun and Witten, Edward",
    title = "{A Strong coupling test of S duality}",
    eprint = "hep-th/9408074",
    archivePrefix = "arXiv",
    reportNumber = "HUTP-94-A017, IASSNS-HEP-94-54",
    doi = "10.1016/0550-3213(94)90097-3",
    journal = "Nucl. Phys. B",
    volume = "431",
    pages = "3--77",
    year = "1994"
}

@article{Manschot:2011ym,
      author         = "Manschot, Jan",
      title          = "{BPS invariants of semi-stable sheaves on rational
                        surfaces}",
      journal        = "Lett. Math. Phys.",
      volume         = "103",
      year           = "2013",
      pages          = "895-918",
      doi            = "10.1007/s11005-013-0624-7",
      eprint         = "1109.4861",
      archivePrefix  = "arXiv",
      primaryClass   = "math-ph",
      SLACcitation   = "%%CITATION = ARXIV:1109.4861;%%"
}

@Article{Manschot:2016gsx,
    author        = "Manschot, Jan
and Mozgovoy, Sergey",
    title         = "Intersection cohomology of moduli spaces of sheaves on surfaces",
    journal       = "Selecta Math. (N.S.)",
    year          = 2018,
    volume        = 24,
    number        = 5,
    pages         = "3889--3926",
    issn          = "1420-9020",
    doi           = "10.1007/s00029-018-0431-1",
    url           = "https://doi.org/10.1007/s00029-018-0431-1",
    eprint        = "1612.07620",
    archivePrefix = "arXiv",
    primaryClass  = "math.AG"
}

@article{Mozgovoy:2013zqx,
      author         = "Mozgovoy, Sergey",
      title          = "{Invariants of moduli spaces of stable sheaves on ruled
                        surfaces}",
      year           = "2013",
      eprint         = "1302.4134",
      archivePrefix  = "arXiv",
      primaryClass   = "math.AG",
      SLACcitation   = "%%CITATION = ARXIV:1302.4134;%%"
}

@article{Hosseini:2018uzp,
    author = "Hosseini, Seyed Morteza and Yaakov, Itamar and Zaffaroni, Alberto",
    title = "{Topologically twisted indices in five dimensions and holography}",
    eprint = "1808.06626",
    archivePrefix = "arXiv",
    primaryClass = "hep-th",
    reportNumber = "IPMU18-0133",
    doi = "10.1007/JHEP11(2018)119",
    journal = "JHEP",
    volume = "11",
    pages = "119",
    year = "2018"
}

@article{Nekrasov:1996cz,
    author = "Nekrasov, Nikita",
    title = "{Five dimensional gauge theories and relativistic integrable systems}",
    eprint = "hep-th/9609219",
    archivePrefix = "arXiv",
    reportNumber = "ITEP-TH-26-96, HUTP-96-A023",
    doi = "10.1016/S0550-3213(98)00436-2",
    journal = "Nucl. Phys. B",
    volume = "531",
    pages = "323--344",
    year = "1998"
}

@article{Thomas:2018lvm,
    author = "Thomas, Richard P.",
    title = "{Equivariant $K$-Theory and Refined Vafa{\textendash}Witten Invariants}",
    eprint = "1810.00078",
    archivePrefix = "arXiv",
    primaryClass = "math.AG",
    doi = "10.1007/s00220-020-03821-1",
    journal = "Commun. Math. Phys.",
    volume = "378",
    number = "2",
    pages = "1451--1500",
    year = "2020"
}

@article{Tanaka:2017bcw,
    author = "Tanaka, Yuuji and Thomas, Richard P.",
    title = "{Vafa{\textendash}Witten invariants for projective surfaces II: semistable case}",
    eprint = "1702.08488",
    archivePrefix = "arXiv",
    primaryClass = "math.AG",
    doi = "10.4310/PAMQ.2017.v13.n3.a6",
    journal = "Pure Appl. Math. Quart.",
    volume = "13",
    number = "3",
    pages = "517--562",
    year = "2017"
}

@article{Tanaka:2017jom,
    author = "Tanaka, Yuuji and Thomas, Richard P.",
    title = "{Vafa-Witten invariants for projective surfaces I: stable case}",
    eprint = "1702.08487",
    archivePrefix = "arXiv",
    primaryClass = "math.AG",
    doi = "10.1090/jag/738",
    journal = "J. Alg. Geom.",
    volume = "29",
    number = "4",
    pages = "603--668",
    year = "2020"
}

@article{Hollowood:2003vt,
    author = "Hollowood, Timothy J. and Kingaby, Tom",
    title = "{A Comment on the $\chi_y$ genus and supersymmetric quantum mechanics}",
    eprint = "hep-th/0303018",
    archivePrefix = "arXiv",
    doi = "10.1016/S0370-2693(03)00842-6",
    journal = "Phys. Lett. B",
    volume = "566",
    pages = "258--262",
    year = "2003"
}

@article{Gottsche:1996aoa,
    title         = "{Jacobi forms and the structure of Donaldson invariants for 4-manifolds with $b^+=1$}",
    author        = {G{\"o}ttsche, Lothar and Zagier, Don},
    year          = "1998",
    language      = "Undefined/Unknown",
    volume        = "4",
    pages         = "69--115",
    journal       = "Selecta Math.",
    issn          = "1022-1824",
    publisher     = "Springer International Publishing",
    eprint        = "alg-geom/9612020",
    archivePrefix = "arXiv",
    month         = "12",
    doi           = "10.1007/s000290050025"
}

@article{Dabholkar:2020fde,
    author = "Dabholkar, Atish and Putrov, Pavel and Witten, Edward",
    title = "{Duality and Mock Modularity}",
    eprint = "2004.14387",
    archivePrefix = "arXiv",
    primaryClass = "hep-th",
    doi = "10.21468/SciPostPhys.9.5.072",
    journal = "SciPost Phys.",
    volume = "9",
    number = "5",
    pages = "072",
    year = "2020"
}

@article{Alexandrov:2020bwg,
    author = "Alexandrov, Sergei",
    title = "{Vafa{\textendash}Witten invariants from modular anomaly}",
    eprint = "2005.03680",
    archivePrefix = "arXiv",
    primaryClass = "hep-th",
    reportNumber = "L2C:20-039",
    doi = "10.4310/CNTP.2021.v15.n1.a4",
    journal = "Commun. Num. Theor. Phys.",
    volume = "15",
    number = "1",
    pages = "149--219",
    year = "2021"
}

@article{Alexandrov:2020dyy,
    author = "Alexandrov, Sergei",
    title = "{Rank $N$ Vafa{\textendash}Witten invariants, modularity and blow-up}",
    eprint = "2006.10074",
    archivePrefix = "arXiv",
    primaryClass = "hep-th",
    doi = "10.4310/ATMP.2021.v25.n2.a1",
    journal = "Adv. Theor. Math. Phys.",
    volume = "25",
    number = "2",
    pages = "275--308",
    year = "2021"
}

@inproceedings{nekrasov2006localizing,
    title        = {Localizing gauge theories},
    author       = {Nekrasov, Nikita A},
    booktitle    = {XIVth International Congress on Mathematical Physics},
    pages        = {645--654},
    year         = {2006},
    organization = {World Scientific}
}

@article{Iqbal:2008ra,
    author = "Iqbal, Amer and Kozcaz, Can and Shabbir, Khurram",
    title = "{Refined Topological Vertex, Cylindric Partitions and the U(1) Adjoint Theory}",
    eprint = "0803.2260",
    archivePrefix = "arXiv",
    primaryClass = "hep-th",
    doi = "10.1016/j.nuclphysb.2010.06.010",
    journal = "Nucl. Phys. B",
    volume = "838",
    pages = "422--457",
    year = "2010"
}

@article{Alexandrov:2019rth,
    author = "Alexandrov, Sergei and Manschot, Jan and Pioline, Boris",
    title = "{S-duality and refined BPS indices}",
    eprint = "1910.03098",
    archivePrefix = "arXiv",
    primaryClass = "hep-th",
    reportNumber = "L2C:19-204",
    doi = "10.1007/s00220-020-03854-6",
    journal = "Commun. Math. Phys.",
    volume = "380",
    number = "2",
    pages = "755--810",
    year = "2020"
}

@misc{klyachko1991vector,
    title        = {Vector bundles and torsion free sheaves on the projective plane},
    author       = {Klyachko, Alexander A},
    year         = {1991},
    howpublished = {preprint}
}

@unpublished{BonelliToAppear,
  author = {Bonelli, Giulio and Bykov, Aleksei and Sysoeva, Ekaterina and Tanzini, Alessandro},
  note   = {in preparation},
  year   = {2026}
}

@article{Intriligator:1997pq,
    author = "Intriligator, Kenneth A. and Morrison, David R. and Seiberg, Nathan",
    title = "{Five-dimensional supersymmetric gauge theories and degenerations of Calabi-Yau spaces}",
    eprint = "hep-th/9702198",
    archivePrefix = "arXiv",
    reportNumber = "RU-96-99, IASSNS-HEP-96-112",
    doi = "10.1016/S0550-3213(97)00279-4",
    journal = "Nucl. Phys. B",
    volume = "497",
    pages = "56--100",
    year = "1997"
}

@article{Closset:2022vjj,
    author = "Closset, Cyril and Magureanu, Horia",
    title = "{Partition functions and fibering operators on the Coulomb branch of 5d SCFTs}",
    eprint = "2209.13564",
    archivePrefix = "arXiv",
    primaryClass = "hep-th",
    doi = "10.1007/JHEP01(2023)035",
    journal = "JHEP",
    volume = "01",
    pages = "035",
    year = "2023"
}

@article{Qiu:2016dyj,
    author = "Qiu, Jian and Zabzine, Maxim",
    title = "{Review of localization for 5d supersymmetric gauge theories}",
    eprint = "1608.02966",
    archivePrefix = "arXiv",
    primaryClass = "hep-th",
    reportNumber = "UUITP-09-16",
    doi = "10.1088/1751-8121/aa5ef0",
    journal = "J. Phys. A",
    volume = "50",
    number = "44",
    pages = "443014",
    year = "2017"
}

@article{Khlaif:2026rnb,
    author = "Khlaif, Osama and Pioline, Boris and Tanzini, Alessandro",
    title = "{Refined Vafa-Witten invariants for toric surfaces from supersymmetric localization in 5D gauge theory}",
    eprint = "2607.18410",
    archivePrefix = "arXiv",
    primaryClass = "hep-th",
    month = "7",
    year = "2026"
}

@article{Dennemann:2026idg,
    author = "Dennemann, Matthias and Manschot, Jan",
    title = "{Equivariant Localization for N=2 Theories with Hypermultiplets}",
    eprint = "2608.25000",
    archivePrefix = "arXiv",
    primaryClass = "hep-th",
    month = "8",
    year = "2026"
}

@article{Seiberg:1996bd,
    author = "Seiberg, Nathan",
    title = "{Five-dimensional SUSY field theories, nontrivial fixed points and string dynamics}",
    eprint = "hep-th/9608111",
    archivePrefix = "arXiv",
    reportNumber = "RU-96-69",
    doi = "10.1016/S0370-2693(96)01215-4",
    journal = "Phys. Lett. B",
    volume = "388",
    pages = "753--760",
    year = "1996"
}

@article{Kim:2012gu,
    author = "Kim, Hee-Cheol and Kim, Sung-Soo and Lee, Kimyeong",
    title = "{5-dim Superconformal Index with Enhanced En Global Symmetry}",
    eprint = "1206.6781",
    archivePrefix = "arXiv",
    primaryClass = "hep-th",
    reportNumber = "KIAS-P12033",
    doi = "10.1007/JHEP10(2012)142",
    journal = "JHEP",
    volume = "10",
    pages = "142",
    year = "2012"
}

@article{BialynickiBirula,
    author = "Bia{\l}ynicki-Birula, A.",
    title = "{Some theorems on actions of algebraic groups}",
    doi = "10.2307/1970915",
    journal = "Ann. of Math.",
    volume = "98",
    pages = "480--497",
    year = "1973"
}

@article{Benini:2013xpa,
    author = "Benini, F. and Eager, R. and Hori, K. and Tachikawa, Y.",
    title = "{Elliptic genera of 2d $\mathcal{N}=2$ gauge theories}",
    eprint = "1308.4896",
    archivePrefix = "arXiv",
    primaryClass = "hep-th",
    doi = "10.1007/s00220-014-2210-y",
    journal = "Commun. Math. Phys.",
    volume = "333",
    pages = "1241--1286",
    year = "2015"
}

@unpublished{FK,
    author = "Furrer, E. and Khlaif, O.",
    title = "{Refined Vafa--Witten invariants from the $U$-plane}",
    note = "to appear",
    year = "2026"
}

@article{Furrer:2026aea,
    author = "Furrer, E. and Singh, R. K.",
    title = "{$SU(N)$ QCD, four-manifolds and Segre numbers}",
    eprint = "2610.03874",
    archivePrefix = "arXiv",
    primaryClass = "hep-th",
    year = "2026"
}

@article{Hori:2014tda,
    author = "Hori, K. and Kim, H. and Yi, P.",
    title = "{Witten index and wall crossing}",
    eprint = "1407.2567",
    archivePrefix = "arXiv",
    primaryClass = "hep-th",
    doi = "10.1007/JHEP01(2015)124",
    journal = "JHEP",
    volume = "01",
    pages = "124",
    year = "2015"
}

@article{JK,
    author = "Jeffrey, L. C. and Kirwan, F. C.",
    title = "{Localization for nonabelian group actions}",
    doi = "10.1016/0040-9383(94)00028-J",
    journal = "Topology",
    volume = "34",
    pages = "291--327",
    year = "1995"
}

@article{Joyce:2008pc,
    author = "Joyce, D. and Song, Y.",
    title = "{A theory of generalized Donaldson--Thomas invariants}",
    eprint = "0810.5645",
    archivePrefix = "arXiv",
    primaryClass = "math.AG",
    doi = "10.1090/S0065-9266-2011-00630-1",
    journal = "Mem. Amer. Math. Soc.",
    volume = "217",
    year = "2012"
}

@book{LePotier,
    author = "Le Potier, J.",
    title = "{Lectures on vector bundles}",
    series = "Cambridge Studies in Advanced Mathematics",
    volume = "54",
    publisher = "Cambridge University Press",
    year = "1997"
}

@article{Manschot:2010nc,
    author = "Manschot, Jan",
    title = "{The Betti numbers of the moduli space of stable sheaves of rank 3 on $\mathbb{P}^2$}",
    eprint = "1009.1775",
    archivePrefix = "arXiv",
    primaryClass = "math-ph",
    doi = "10.1007/s11005-011-0490-0",
    journal = "Lett. Math. Phys.",
    volume = "98",
    pages = "65--78",
    year = "2011"
}

@article{Manschot:2014cca,
    author = "Manschot, Jan",
    title = "{Sheaves on $\mathbb{P}^2$ and generalized Appell functions}",
    eprint = "1407.7785",
    archivePrefix = "arXiv",
    primaryClass = "math.AG",
    doi = "10.4310/ATMP.2017.v21.n3.a3",
    journal = "Adv. Theor. Math. Phys.",
    volume = "21",
    pages = "655--681",
    year = "2017"
}

@article{Manschot:2010qz,
    author = "Manschot, Jan and Pioline, Boris and Sen, Ashoke",
    title = "{Wall crossing from Boltzmann black hole halos}",
    eprint = "1011.1258",
    archivePrefix = "arXiv",
    primaryClass = "hep-th",
    doi = "10.1007/JHEP07(2011)059",
    journal = "JHEP",
    volume = "07",
    pages = "059",
    year = "2011"
}

@article{Ohta:2014ria,
    author = "Ohta, K. and Sasai, Y.",
    title = "{Exact results in quiver quantum mechanics and BPS bound state counting}",
    eprint = "1408.0582",
    archivePrefix = "arXiv",
    primaryClass = "hep-th",
    doi = "10.1007/JHEP11(2014)123",
    journal = "JHEP",
    volume = "11",
    pages = "123",
    year = "2014"
}

\end{document}